\documentclass[pdflatex,sn-vancouver-num]{sn-jnl}

\usepackage[utf8]{inputenc}
\usepackage[T1]{fontenc}
\usepackage{lmodern}   
\usepackage[english]{babel}
\usepackage{graphicx}
\usepackage{multirow}
\usepackage{amsmath,amssymb,amsfonts}
\usepackage{mathrsfs}
\usepackage{xcolor}
\usepackage{textcomp}
\usepackage{manyfoot}
\usepackage{booktabs}
\usepackage{makecell}
\usepackage{array}
\usepackage{float}
\usepackage{placeins}
\usepackage{url}
\usepackage{longtable,pdflscape}

\renewcommand{\textperiodcentered}{.}
\DeclareUnicodeCharacter{00B7}{.}

\hypersetup{hidelinks,hypertexnames=false}

\makeatletter
\def\LT@makecaption#1#2#3{%
  \LT@mcol\LT@cols c{\hbox to\z@{\hss\parbox[t]\LTcapwidth{%
    \tablecaptionfont\raggedright#1{{\bfseries #2}\hskip2mm}#3\vphantom{y}\par
    \vskip4pt}\hss}}}
\makeatother


\begin{document}

\title[Education, Birth Spacing and Under-5 Mortality]{Maternal Education, Birth Spacing, and Under-5 Mortality in 77 Low- and Middle-Income Countries: A Joint Counterfactual Analysis of Attributable Burden}

\author[1]{\fnm{Md Muhtasim Munif} \sur{Fahim}}\email{fahim.stat.ru@gmail.com}
\author[2]{\fnm{M. Monimul} \sur{Huq}}\email{monimul@ru.ac.bd}
\author[2]{\fnm{M.} \sur{Sabiruzzaman}}\email{suza@ru.ac.bd}
\author*[1]{\fnm{Md Rezaul} \sur{Karim}}\email{mrkarim@ru.ac.bd}

\affil[1]{\orgdiv{Data Science Research Lab, Department of Statistics and Data Science}, \orgname{University of Rajshahi}, \orgaddress{\city{Rajshahi}, \postcode{6205}, \country{Bangladesh}}}
\affil[2]{\orgdiv{Department of Statistics and Data Science}, \orgname{University of Rajshahi}, \orgaddress{\city{Rajshahi}, \postcode{6205}, \country{Bangladesh}}}

\abstract{\textbf{Introduction:} Multi-country estimates of attributable under-5 mortality are usually made one risk factor at a time, while policy acts on several. We estimated the burden attributable to maternal education and birth spacing acting together, how it is patterned by household wealth, and how far it depends on conventional modelling choices.

\textbf{Methods:} We harmonised 215 Demographic and Health Surveys and Multiple Indicator Cluster Surveys from 79 low-income and middle-income countries, 2000--2024; 193 surveys from 77 countries had a household wealth index. The primary cohort was the 8,184,578 births with exact 60-month follow-up; a discrete-time survival analysis retained censored births. Survey-weighted models with survey fixed effects and country-clustered variance gave adjusted odds ratios. G-computation estimated population attributable fractions under policy-eligible shifts in education and birth spacing, jointly and separately (1,000 country bootstrap resamples), re-standardised to 2018--2024 exposures. We decomposed wealth-related inequality and benchmarked the conventional pooled approach.

\textbf{Results:} Secondary maternal education (adjusted odds ratio 0·67, 0·65--0·70) and intervals under 24 months (1·86, 1·76--1·97) carried the strongest associations. At 2018--2024 exposures the joint counterfactual gave 25·1\% (95\% confidence interval 22·4--27·3) of under-5 deaths, education 16·9\% and spacing 9·9\%, about 1·08 million per year; over 2000--2024 exposures, 30·5\% (27·5--32·1). Mortality was concentrated among poorer households (concentration index $-$0·134, $-$0·155 to $-$0·105), education contributing 46·1\% of that index. The conventional pooled approach gave 47·6\% against 32·2\% on the same surface, country and survey adjustment accounting for 11·6 of those 15·4 points.

\textbf{Conclusion:} A quarter to a third of under-5 deaths is attributable to two modifiable factors, substantial but short of half. These are conditional counterfactuals, not causal effects; maternal schooling acts on the next generation of births. Pooled models that cluster on country without adjusting for it likely overstate burden.}


\maketitle

\section{Introduction}\label{sec:intro}
Under-5 mortality has almost halved since 2000, yet more than four million children still die before their fifth birthday each year, nearly all in low-income and middle-income countries (LMICs).\cite{unigme,sharrow} Sustainable Development Goal (SDG) target 3·2 commits every country to no more than 25 deaths per 1,000 live births by 2030,\cite{sdg} and the slowest-progressing LMICs will miss it. Health and education budgets therefore need to know which determinants, if shifted, would prevent the most deaths.

Adjusted odds ratios alone do not answer this question. A determinant strongly associated with mortality contributes little to the overall burden if few children are exposed to it, whereas a common determinant with a moderate association can contribute much more. The protective association of maternal education is among the most replicated findings in demography,\cite{caldwell,cleland,gakidou} as is the excess risk following a short preceding birth interval.\cite{rutstein} Translating either into a burden estimate requires a counterfactual quantity: the mortality expected if the determinant's distribution were shifted.

Two gaps follow. The first concerns joint estimation: the literature is dominated by single-country analyses,\cite{anteneh} and multi-country attributable-burden work estimates risks one at a time, most directly across 48 LMICs.\cite{ahmed} Policy does not act one at a time, and single-factor fractions over-count when summed, because the same children are eligible for more than one shift. The decision-relevant quantity is the joint counterfactual: what is attributable when the leading determinants improve together, expressed as absolute deaths and resolved by country. The second concerns the modelling conventions behind such estimates, which are rarely examined. Pooled models routinely cluster standard errors on country. Clustering corrects the uncertainty but leaves the point estimate unadjusted for the country-level confounding that produced the clustering. How much that convention inflates an attributable fraction has not been quantified on a single cohort. Demographic and Health Survey (DHS) and Multiple Indicator Cluster Survey (MICS) data have been pooled before, both to model wealth-stratified child mortality at the population level\cite{chao} and, at the individual level, to accumulate birth histories across surveys for more precise mortality rates.\cite{schmidt} What has not been done is to pool them at the individual level for determinants, counterfactual burden, and wealth-related inequality together.

We asked three questions of one harmonised cohort, the 193 country-surveys in 77 LMICs with a household wealth index. How much under-5 mortality is attributable to maternal education and birth spacing improving together? Where is that burden concentrated, and how is it patterned by household wealth? How far does the answer depend on conventional modelling choices?

\section{Methods}\label{sec:methods}
\subsection{Study design and data sources}\label{sec:design}
We analysed nationally representative birth-history surveys fielded during 2000--2024, defining the cohort by survey year rather than birth year to preserve the sampling design. The DHS programme contributed 199 country-surveys covering 68 LMICs, harmonised from DHS Birth Recode files and IPUMS-DHS.\cite{dhs,corsi} UNICEF MICS contributed 16 country-surveys covering 11 further LMICs that DHS did not reach, and was used only for those countries, so no country contributes data from both programmes; the two programmes use comparable multistage probability designs and, for the birth-history module, comparable instruments,\cite{khanmics} and their under-5 estimates have been compared directly against demographic surveillance in sub-Saharan Africa.\cite{eilerts} The outcome was death before 60 completed months.

Because a child counts as surviving to five years only where five years are observed, the primary binary cohort was restricted, independently of outcome, to births with at least 60 months between birth and interview, counting a death when its reported age in months was below 60 and no later than the interview; the survival analysis instead used the full observed history, retaining censored births. Century-month codes were preserved, so follow-up and event times are month-resolved rather than imputed, although reported ages at death still heap on whole years (eMethods; eFigure~\ref{fig:ef_heaping}). eFigure~\ref{fig:ef_design} sets out the design in full. Estimating under-5 mortality directly from full birth histories, as we do here, is one of several established approaches, and the choice matters: methods differ in data source, bias adjustment, and how uncertainty is quantified.\cite{kefalemethods} Our quantities are individual-level determinants and counterfactuals within the surveyed cohort, not national period rates, and are not interchangeable with the modelled national estimates published by the United Nations Inter-agency Group for Child Mortality Estimation (UN IGME).\cite{sharrow}

Countries were grouped into five study geographic regions: sub-Saharan Africa, South and Southeast Asia, Latin America and the Caribbean, Europe and Central Asia, and the Middle East and North Africa. These are analytic groupings defined for this study and are not the official World Health Organization regional classification (eTable~\ref{tab:s_inventory}).

\subsection{Exposures and covariates}\label{sec:exposures}
Covariates followed the Mosley--Chen framework:\cite{mosley} child factors (sex, multiple birth, birth order, preceding interval) and maternal and household factors (maternal age, education, marital status, wealth quintile, urban residence), nine in total. Household wealth is the survey programmes' asset-based index, a principal-components summary of durable goods and dwelling characteristics standing in for the consumption data these surveys do not collect.\cite{filmer} We used the index each programme supplies rather than a harmonised re-estimate. Its quintiles rank households within their own survey, not on a common scale; because no country contributes to both programmes and every model carries survey fixed effects, only that within-survey ranking enters the models, as in earlier pooled analyses of child mortality by wealth.\cite{chao} The framework's healthcare factors were excluded: DHS and MICS record them only for a mother's most recent births, and conditioning on them would block part of the pathway the counterfactuals capture.

Five covariates are fixed at or before the index birth; the other four, maternal education, marital status, wealth quintile, and urban residence, are recorded at interview and used as proxies for their value at the birth. We therefore describe the covariate set as \emph{baseline} rather than pre-birth (eMethods; eTable~\ref{tab:s_provenance}).

\subsection{Target population and weighting}\label{sec:target}
Sampling weights were normalised to mean one within each survey, so a country enters the pooled estimand in proportion to the births it contributes. The 77 countries are not a probability sample of LMICs, and we label pooled quantities ``pooled included countries''. Re-weighting countries to their share of UN IGME 2024 live births bounds how far this matters (eTable~\ref{tab:s_sensitivity}).

\subsection{Statistical analysis}\label{sec:stats}
A survey-weighted logistic model estimated adjusted odds ratios. It carried a fixed effect for each country-survey and five-year birth-cohort indicators, as does the survival model behind the headline estimate; the survey effects absorb every between-country and between-survey difference in baseline mortality, so associations are within-survey contrasts. They do not remove individual-level, time-varying, or measurement-difference confounding. Missing values in education, birth interval, marital status, and residence were retained as explicit categories, so no birth was dropped for them. Wealth was missing mainly for whole survey rounds without an asset index, so the primary specification is complete-case on the wealth index, restricting the binary model to 77 of the 79 countries; three alternative treatments of missing wealth are sensitivity analyses (eTable~\ref{tab:s_sensitivity}). Uncertainty used a country-clustered robust (sandwich) variance estimator over those 77 clusters,\cite{liang} the level at which we intend the estimates to generalise. Regional models rest on as few as seven clusters and additionally carry a finite-sample correction to the cluster-robust variance (CR1) with $t_{G-1}$ critical values\cite{bell} and an enumerated wild cluster bootstrap\cite{cameron} (eMethods; eTable~\ref{tab:s_aor_regional}).

Population attributable fractions (PAFs) were estimated by g-computation\cite{greenland,hernan,snowden} under a deterministic \emph{policy-eligible} shift, each eligible birth being assigned the target category: the education shift moved only mothers with no or primary schooling to secondary, and the spacing shift moved only observed intervals shorter than 24 months, among non-first births, into the 24--47 month window, leaving higher education, adequate intervals, first births, and missing exposures factual (eMethods). Shifting only the eligible rather than eliminating exposure makes these generalised impact fractions rather than classical attributable fractions, a distinction that originates with the potential impact fraction\cite{morgenstern} and that the parametric g-formula estimates directly.\cite{saatchi} The 24-month threshold and the 24--47 month target window follow the interval categories under which the excess risk of short spacing has been characterised in these same survey programmes.\cite{kozuki} A joint counterfactual applied both shifts to the same births in a single pass, capturing non-additivity directly rather than by subtraction. The primary estimand was a discrete-time logistic model of the monthly hazard over months 0--59, with a separate baseline term for each month, fitted to the full observed birth history; a birth's 60-month risk is one minus the product of its monthly survival probabilities, and a PAF is one minus the ratio of counterfactual to factual standardised risk (eMethods). Censored births contribute person-months up to interview; every birth's 60-month risk is then predicted from its covariates, which are all fixed at baseline, assuming censoring is uninformative given them. The model was fitted to grouped person-months by full-batch quasi-Newton optimisation, PyTorch evaluating the exact likelihood, and accepted only when its largest scaled gradient was below $10^{-6}$. Exact-binary g-computation was its sensitivity analysis. Both used an uncapped country-cluster bootstrap with 1,000 resamples, drawing whole countries with all their surveys and refitting the model in each replicate; intervals are the 2·5th and 97·5th percentiles. Analyses used Python 3.13 with NumPy, pandas, SciPy, scikit-learn, Numba and PyTorch; exact versions are recorded in the code deposit.

Exposures are pooled over 2000--2024, but policy acts on today's population, so we re-standardised the fitted surface by importance weighting to the joint education-by-spacing exposure distribution of 2018--2024 births; only exposure prevalence changes, and no weight fell outside the exposure cells the cohort supports. This contemporary estimate is our primary policy figure. The joint fraction was then expressed as absolute deaths, anchored to recorded cohort deaths and, as a scenario translation, to UN IGME national totals.\cite{unigme}

Every attributable fraction in the main displays uses this survival surface. Country and regional fractions use each country's own observed exposures, because 34 of the 77 countries have no 2018--2024 births; pooled, they reproduce the 2000--2024 fraction (eMethods). The exact-binary sensitivity surface is used directly only for the benchmark below.

Wealth-related inequality used the concentration index of mortality on a survey-weighted fractional rank of the wealth quintile; because quintiles are defined within each survey, the rank is a household's relative position in its own survey. The index was decomposed by the Wagstaff method on a weighted linear probability model of mortality on the covariates other than wealth, which is the ranking variable, plus survey decade.\cite{wagstaff} A binary outcome cannot attain $\pm$1, so we report the Wagstaff-normalised\cite{wagstaffnorm} and Erreygers-corrected\cite{erreygers} indices alongside the standard one.

To quantify how far conventional modelling choices move the joint estimate, we fitted bridging surfaces on the same cohort, starting from common practice and reintroducing one correction at a time until it matched our specification. Each was refitted independently and carries no resampling uncertainty of its own; the sequence runs on the exact-binary surface, because the practice it benchmarks is a binary-outcome model, and so terminates at the exact-binary fraction (eMethods; eTable~\ref{tab:s_waterfall}), and computed each correction's Shapley value, its contribution averaged over every ordering (eTable~\ref{tab:s_shapley}).

\subsection{Estimand and causal interpretation}\label{sec:estimand}
These are covariate-replacement estimands. For education the contrast is controlled, not total: education sits upstream of wealth, fertility timing, parity, marital status, and residence, all held fixed. The wealth-adjusted and wealth-unadjusted fractions are therefore distinct conditional quantities, not bounds, because removing one mediator does not bracket a total effect while others remain adjusted. For spacing the estimate is a standardised risk under an interval-category replacement holding birth date, maternal age, and parity fixed, not an achievable schedule (eMethods; eFigure~\ref{fig:ef_dag}).

Three assumptions carry the interpretation, and each fails in a different way. Conditional exchangeability requires that, within the nine-covariate stratum, births to mothers at different schooling levels are comparable with respect to unmeasured determinants of survival. This is what residual confounding attacks, and the E-values reported below quantify how strong such a factor would have to be.\cite{vanderweele} Positivity requires that every covariate stratum contains births at the counterfactual exposure level. The policy-eligible construction largely enforces this by shifting only those births that could be shifted, and we check it directly (eMethods). Consistency requires that the modelled shift correspond to a well-defined intervention. This is weakest for education, where ``secondary schooling'' summarises a heterogeneous set of routes to that level. It is why we describe the quantity as a conditional counterfactual contingent on fully achieving the stated shift, rather than as the effect of any particular programme.

\subsection{Benchmarking the conventional pooled approach}\label{sec:benchmark}
Because the size of an attributable fraction depends on choices that are rarely stated, we estimated how much of a conventional multi-country figure is a property of the modelling rather than of the population. We began from a specification matching common practice in pooled survey analyses: all surveys stacked, standard errors clustered on country, no country or survey adjustment in the mean structure, and the counterfactual shift applied to the whole population rather than to policy-eligible births only. We then refitted the surface one correction at a time, in a fixed order, recording the joint fraction at each step. The bridging steps are nested and their contributions sum, which lets each modelling choice be priced separately (Figure~\ref{fig:ef_waterfall}).

The distinction that carries most of the difference is between clustering and adjusting. Clustering the variance widens intervals but leaves the point estimate a between-country contrast. Cross-country differences in exposure prevalence and baseline mortality then enter the fraction as though they were within-country risk.\cite{robinson} The two operations answer different questions, and the choice of whether and how to cluster is not a substitute for specifying the mean structure.\cite{abadie} Adjusting for country and survey moves the estimand to a within-country contrast, which is the quantity a national policymaker can act on. Both specifications are internally coherent.

\subsection{Reporting}\label{sec:guidelines}
The study is reported according to the Strengthening the Reporting of Observational Studies in Epidemiology statement\cite{strobe} and the Guidelines for Accurate and Transparent Health Estimates Reporting,\cite{gather} and completed checklists for both are submitted as separate files.

\subsection{Patient and public involvement}\label{sec:ppi}
No patients or members of the public were involved in setting the research question, designing the study, interpreting the results, or drafting this manuscript. This is a secondary analysis of de-identified survey microdata already collected and publicly released by the DHS Program and UNICEF MICS; the research question was developed from published multi-country burden estimates rather than from patient or public priorities, and the outcome measure is fixed by the surveys' own birth-history instruments. Findings are disseminated through open-access publication and the public release of the analysis code.

\section{Results}\label{sec:results}
\subsection{Study population and mortality trends}\label{sec:population}
The harmonised cohort comprised 8,184,578 births with exact follow-up of at least 60 months, from 215 country-surveys across 79 LMICs. The binary model, complete-case on wealth, was fitted to 7,652,332 of those births, with 679,059 deaths; the survival analysis, retaining births censored before 60 months, used 9,960,571 births with 801,959 deaths. Both draw on the 193 surveys in 77 countries with a household wealth index; the 22 survey rounds without one were excluded (eFigure~\ref{fig:ef_flow}; eTables~\ref{tab:s_inventory} and~\ref{tab:s_characteristics}). All 22 were DHS rounds fielded in 2000--2003, nine of them in sub-Saharan Africa, holding 532,246 exact-cohort births (6·5\%) and every round from Nicaragua and Viet Nam (eTable~\ref{tab:s_excluded}). Their under-5 risk, 136 per 1,000 against 89 in retained births, matched that of retained rounds fielded in 2000--2004 (138), and retaining them raised the exact-binary joint fraction by 1·2 points (eTable~\ref{tab:s_sensitivity}).

Overall under-5 risk in the exact cohort was 92·2 per 1,000 births. Among births recorded in surveys fielded in 2000--2009 it was 121·7 per 1,000 (104·1--140·0), falling to 82·4 (69·3--109·4) in 2010--2019 and 68·6 (57·0--80·1) in 2020--2024, a relative reduction of 43·6\%; the intervals, country-cluster percentile bootstraps over the countries surveyed in each period, overlap (eTable~\ref{tab:s_trends}). Country composition also changes, from 53 contributing countries in the first period to 28 in the last, so part of the apparent decline reflects which countries were surveyed when. The sub-Saharan Africa gap narrowed without closing (eFigure~\ref{fig:ef_burden_decline}).

\subsection{Adjusted determinants}\label{sec:determinants}
Maternal education showed the steepest protective gradient in the primary model. Against no education, secondary schooling was associated with lower under-5 mortality odds (adjusted odds ratio 0·67, 0·65--0·70) and higher education with the lowest (0·52, 0·48--0·56; Table~\ref{tab:t1_determinants}; eTable~\ref{tab:s_aor_full}; eFigure~\ref{fig:ef_determinants}). A preceding interval shorter than 24 months raised the odds by 86\% (1·86, 1·76--1·97), consistent in direction with the sibling-matched estimate from 47 surveys in these programmes.\cite{kozuki} An interval of 48 months or longer was protective (0·63, 0·60--0·68). Multiple birth carried the largest increase of any covariate (4·45, 3·80--5·22), in line with the threefold twin--singleton mortality ratio reported from 90 surveys in sub-Saharan Africa.\cite{monden} Maternal age under 20, high birth order, and a monotone wealth gradient were also independently associated with higher odds.

Refitting within each study region shows the education gradient travels: secondary schooling was protective in all five regions, from 0·53 (Europe and Central Asia) to 0·76 (Middle East and North Africa). Secondary education remained protective in every region under CR1 intervals and an enumerated wild cluster bootstrap, including the weakest case (Middle East and North Africa CR1 0·67--0·87), so the association is not an artefact of one setting or of an anti-conservative variance estimate (eTable~\ref{tab:s_aor_regional}).

\begin{landscape}
\begingroup\scriptsize
\setlength{\tabcolsep}{3pt}\renewcommand{\arraystretch}{1.15}
\setlength\LTleft{\fill}\setlength\LTright{\fill}
\setlength{\LTcapwidth}{\linewidth}
\begin{longtable}{@{}>{\raggedright\arraybackslash}p{4.6cm}>{\raggedleft\arraybackslash}p{2.25cm}>{\raggedleft\arraybackslash}p{2.25cm}>{\raggedleft\arraybackslash}p{2.25cm}>{\raggedleft\arraybackslash}p{2.25cm}>{\raggedleft\arraybackslash}p{2.25cm}>{\raggedleft\arraybackslash}p{2.25cm}@{}}
\caption{Adjusted associations between baseline characteristics and
under-5 mortality, pooled and by study geographic region, exact
$\geq$60-month follow-up cohort, 77 countries, 2000--2024.}
\label{tab:t1_determinants}\\
\toprule
Characteristic & Pooled & SSA & SSEA & LAC & ECA & MENA \\
\textit{\scriptsize Country clusters} & \textit{\scriptsize 77} & \textit{\scriptsize 38} & \textit{\scriptsize 16} & \textit{\scriptsize 8} & \textit{\scriptsize 8} & \textit{\scriptsize 7} \\
\midrule
\endfirsthead
\multicolumn{7}{@{}l}{\textit{(continued)}}\\
\toprule
Characteristic & Pooled & SSA & SSEA & LAC & ECA & MENA \\
\midrule
\endhead
\midrule
\multicolumn{7}{r}{\textit{continued on next page}}\\
\endfoot
\bottomrule
\multicolumn{7}{@{}p{19.1cm}@{}}{\scriptsize
Each column is an independent fit of the same survey-weighted logistic surface on
the exact $\geq$60-month follow-up cohort, with a fixed effect for each
country-survey, five-year birth-cohort indicators, and explicit missing-exposure
categories; the regional columns refit that surface
within each study geographic region, so pooled and regional estimates are
directly comparable. Study geographic regions are analytic groupings defined for
this study, not the World Health Organization regional classification.
All 95\% CIs use a country-clustered robust (sandwich) variance estimator; the
number of contributing country clusters is given beneath each column. With as few
as seven clusters the ordinary cluster-robust interval is anti-conservative, so
eTable~\ref{tab:s_aor_regional} additionally reports intervals with a
finite-sample correction to the cluster-robust variance (CR1) and $t_{G-1}$
critical values, and an enumerated score wild cluster bootstrap;
secondary education remains protective in every region under all three. Because
every fit carries survey fixed effects, estimates are within-survey contrasts: the
fixed effects absorb every between-country and between-survey difference in baseline
mortality, but do not remove individual-level or time-varying confounding.
Missing-category rows are estimated but omitted here for brevity and reported in
full in the appendix. Regions are ordered by burden.
aOR\,=\,adjusted odds ratio. CI\,=\,confidence interval. SSA\,=\,sub-Saharan
Africa. SSEA\,=\,South and Southeast Asia. LAC\,=\,Latin America and the
Caribbean. ECA\,=\,Europe and Central Asia. MENA\,=\,Middle East and North
Africa. LMIC\,=\,low-income and middle-income country. Data from 215 Demographic and Health Surveys and UNICEF Multiple Indicator Cluster Surveys, 79 low-income and middle-income countries, 2000--2024.}\\
\endlastfoot
\multicolumn{7}{@{}l}{\textbf{Child}}\\
\hspace{1em}\begin{minipage}[t]{4.2cm}\raggedright\hangindent=1em Male (vs female)\end{minipage} & 1\textperiodcentered 14 (1\textperiodcentered 10--1\textperiodcentered 18) & 1\textperiodcentered 16 (1\textperiodcentered 14--1\textperiodcentered 18) & 1\textperiodcentered 10 (1\textperiodcentered 05--1\textperiodcentered 15) & 1\textperiodcentered 17 (1\textperiodcentered 14--1\textperiodcentered 21) & 1\textperiodcentered 28 (1\textperiodcentered 20--1\textperiodcentered 36) & 1\textperiodcentered 13 (1\textperiodcentered 07--1\textperiodcentered 21) \\
\hspace{1em}\begin{minipage}[t]{4.2cm}\raggedright\hangindent=1em Multiple birth (vs singleton)\end{minipage} & 4\textperiodcentered 45 (3\textperiodcentered 80--5\textperiodcentered 22) & 3\textperiodcentered 67 (3\textperiodcentered 47--3\textperiodcentered 88) & 6\textperiodcentered 29 (5\textperiodcentered 63--7\textperiodcentered 03) & 4\textperiodcentered 81 (4\textperiodcentered 33--5\textperiodcentered 34) & 5\textperiodcentered 44 (4\textperiodcentered 71--6\textperiodcentered 27) & 5\textperiodcentered 65 (5\textperiodcentered 11--6\textperiodcentered 25) \\
\hspace{1em}\begin{minipage}[t]{4.2cm}\raggedright\hangindent=1em Birth order 2nd--3rd\end{minipage} & 0\textperiodcentered 80 (0\textperiodcentered 74--0\textperiodcentered 87) & 0\textperiodcentered 86 (0\textperiodcentered 83--0\textperiodcentered 89) & 0\textperiodcentered 73 (0\textperiodcentered 67--0\textperiodcentered 79) & 0\textperiodcentered 86 (0\textperiodcentered 82--0\textperiodcentered 91) & 0\textperiodcentered 89 (0\textperiodcentered 79--0\textperiodcentered 99) & 0\textperiodcentered 66 (0\textperiodcentered 59--0\textperiodcentered 73) \\
\hspace{1em}\begin{minipage}[t]{4.2cm}\raggedright\hangindent=1em Birth order 4th--5th\end{minipage} & 0\textperiodcentered 93 (0\textperiodcentered 88--0\textperiodcentered 98) & 0\textperiodcentered 95 (0\textperiodcentered 90--1\textperiodcentered 00) & 0\textperiodcentered 88 (0\textperiodcentered 81--0\textperiodcentered 95) & 1\textperiodcentered 01 (0\textperiodcentered 94--1\textperiodcentered 09) & 1\textperiodcentered 27 (1\textperiodcentered 08--1\textperiodcentered 48) & 0\textperiodcentered 77 (0\textperiodcentered 63--0\textperiodcentered 94) \\
\hspace{1em}\begin{minipage}[t]{4.2cm}\raggedright\hangindent=1em Birth order 6th or higher\end{minipage} & 1\textperiodcentered 08 (1\textperiodcentered 00--1\textperiodcentered 16) & 1\textperiodcentered 11 (1\textperiodcentered 02--1\textperiodcentered 21) & 1\textperiodcentered 08 (0\textperiodcentered 97--1\textperiodcentered 19) & 1\textperiodcentered 10 (0\textperiodcentered 95--1\textperiodcentered 27) & 1\textperiodcentered 85 (1\textperiodcentered 54--2\textperiodcentered 24) & 0\textperiodcentered 85 (0\textperiodcentered 68--1\textperiodcentered 07) \\
\multicolumn{7}{@{}l}{\hspace{1em}\textit{\scriptsize Reference: female sex; singleton; first birth}}\\
\multicolumn{7}{@{}l}{\textbf{Birth spacing}}\\
\hspace{1em}\begin{minipage}[t]{4.2cm}\raggedright\hangindent=1em Preceding interval $<$24 months\end{minipage} & 1\textperiodcentered 86 (1\textperiodcentered 76--1\textperiodcentered 97) & 1\textperiodcentered 75 (1\textperiodcentered 68--1\textperiodcentered 82) & 2\textperiodcentered 03 (1\textperiodcentered 94--2\textperiodcentered 11) & 1\textperiodcentered 83 (1\textperiodcentered 71--1\textperiodcentered 96) & 1\textperiodcentered 74 (1\textperiodcentered 61--1\textperiodcentered 89) & 2\textperiodcentered 27 (1\textperiodcentered 91--2\textperiodcentered 71) \\
\hspace{1em}\begin{minipage}[t]{4.2cm}\raggedright\hangindent=1em Preceding interval $\geq$48 months\end{minipage} & 0\textperiodcentered 63 (0\textperiodcentered 60--0\textperiodcentered 68) & 0\textperiodcentered 62 (0\textperiodcentered 58--0\textperiodcentered 66) & 0\textperiodcentered 62 (0\textperiodcentered 55--0\textperiodcentered 70) & 0\textperiodcentered 79 (0\textperiodcentered 70--0\textperiodcentered 88) & 0\textperiodcentered 84 (0\textperiodcentered 71--1\textperiodcentered 00) & 0\textperiodcentered 73 (0\textperiodcentered 59--0\textperiodcentered 90) \\
\hspace{1em}\begin{minipage}[t]{4.2cm}\raggedright\hangindent=1em Interval missing (non-first birth)\end{minipage} & 1\textperiodcentered 82 (1\textperiodcentered 73--1\textperiodcentered 91) & 1\textperiodcentered 71 (1\textperiodcentered 63--1\textperiodcentered 80) & 1\textperiodcentered 69 (1\textperiodcentered 60--1\textperiodcentered 79) & 2\textperiodcentered 04 (1\textperiodcentered 70--2\textperiodcentered 46) & 1\textperiodcentered 40 (0\textperiodcentered 72--2\textperiodcentered 75) & 1\textperiodcentered 67 (1\textperiodcentered 32--2\textperiodcentered 12) \\
\multicolumn{7}{@{}l}{\hspace{1em}\textit{\scriptsize Reference: preceding interval 24--47 months}}\\
\multicolumn{7}{@{}l}{\textbf{Maternal}}\\
\hspace{1em}\begin{minipage}[t]{4.2cm}\raggedright\hangindent=1em Mother aged $<$20 years\end{minipage} & 1\textperiodcentered 35 (1\textperiodcentered 33--1\textperiodcentered 38) & 1\textperiodcentered 36 (1\textperiodcentered 33--1\textperiodcentered 39) & 1\textperiodcentered 33 (1\textperiodcentered 30--1\textperiodcentered 37) & 1\textperiodcentered 36 (1\textperiodcentered 29--1\textperiodcentered 43) & 1\textperiodcentered 27 (1\textperiodcentered 20--1\textperiodcentered 34) & 1\textperiodcentered 38 (1\textperiodcentered 30--1\textperiodcentered 46) \\
\hspace{1em}\begin{minipage}[t]{4.2cm}\raggedright\hangindent=1em Mother aged $\geq$35 years\end{minipage} & 1\textperiodcentered 04 (1\textperiodcentered 01--1\textperiodcentered 08) & 1\textperiodcentered 00 (0\textperiodcentered 98--1\textperiodcentered 03) & 1\textperiodcentered 12 (1\textperiodcentered 05--1\textperiodcentered 19) & 1\textperiodcentered 06 (0\textperiodcentered 94--1\textperiodcentered 20) & 1\textperiodcentered 24 (0\textperiodcentered 97--1\textperiodcentered 60) & 1\textperiodcentered 28 (1\textperiodcentered 05--1\textperiodcentered 57) \\
\hspace{1em}\begin{minipage}[t]{4.2cm}\raggedright\hangindent=1em Primary education\end{minipage} & 0\textperiodcentered 87 (0\textperiodcentered 84--0\textperiodcentered 90) & 0\textperiodcentered 87 (0\textperiodcentered 80--0\textperiodcentered 94) & 0\textperiodcentered 87 (0\textperiodcentered 85--0\textperiodcentered 88) & 0\textperiodcentered 84 (0\textperiodcentered 80--0\textperiodcentered 87) & 0\textperiodcentered 69 (0\textperiodcentered 49--0\textperiodcentered 98) & 0\textperiodcentered 97 (0\textperiodcentered 91--1\textperiodcentered 03) \\
\hspace{1em}\begin{minipage}[t]{4.2cm}\raggedright\hangindent=1em Secondary education\end{minipage} & 0\textperiodcentered 67 (0\textperiodcentered 65--0\textperiodcentered 70) & 0\textperiodcentered 71 (0\textperiodcentered 65--0\textperiodcentered 76) & 0\textperiodcentered 67 (0\textperiodcentered 65--0\textperiodcentered 70) & 0\textperiodcentered 61 (0\textperiodcentered 57--0\textperiodcentered 65) & 0\textperiodcentered 53 (0\textperiodcentered 49--0\textperiodcentered 56) & 0\textperiodcentered 76 (0\textperiodcentered 69--0\textperiodcentered 84) \\
\hspace{1em}\begin{minipage}[t]{4.2cm}\raggedright\hangindent=1em Higher education\end{minipage} & 0\textperiodcentered 52 (0\textperiodcentered 48--0\textperiodcentered 56) & 0\textperiodcentered 52 (0\textperiodcentered 46--0\textperiodcentered 59) & 0\textperiodcentered 52 (0\textperiodcentered 49--0\textperiodcentered 55) & 0\textperiodcentered 50 (0\textperiodcentered 38--0\textperiodcentered 66) & 0\textperiodcentered 47 (0\textperiodcentered 41--0\textperiodcentered 54) & 0\textperiodcentered 63 (0\textperiodcentered 52--0\textperiodcentered 77) \\
\hspace{1em}\begin{minipage}[t]{4.2cm}\raggedright\hangindent=1em Currently married\end{minipage} & 0\textperiodcentered 97 (0\textperiodcentered 95--0\textperiodcentered 99) & 0\textperiodcentered 94 (0\textperiodcentered 91--0\textperiodcentered 98) & 1\textperiodcentered 01 (0\textperiodcentered 98--1\textperiodcentered 05) & 1\textperiodcentered 00 (0\textperiodcentered 96--1\textperiodcentered 04) & 0\textperiodcentered 87 (0\textperiodcentered 75--1\textperiodcentered 01) & 0\textperiodcentered 99 (0\textperiodcentered 94--1\textperiodcentered 03) \\
\multicolumn{7}{@{}l}{\hspace{1em}\textit{\scriptsize Reference: mother aged 20--34 years; no education; not currently married}}\\
\multicolumn{7}{@{}l}{\textbf{Socioeconomic}}\\
\hspace{1em}\begin{minipage}[t]{4.2cm}\raggedright\hangindent=1em Urban residence\end{minipage} & 0\textperiodcentered 95 (0\textperiodcentered 92--0\textperiodcentered 97) & 0\textperiodcentered 92 (0\textperiodcentered 88--0\textperiodcentered 97) & 0\textperiodcentered 95 (0\textperiodcentered 93--0\textperiodcentered 96) & 1\textperiodcentered 04 (0\textperiodcentered 96--1\textperiodcentered 13) & 0\textperiodcentered 97 (0\textperiodcentered 89--1\textperiodcentered 04) & 0\textperiodcentered 96 (0\textperiodcentered 91--1\textperiodcentered 01) \\
\hspace{1em}\begin{minipage}[t]{4.2cm}\raggedright\hangindent=1em Wealth quintile 2\end{minipage} & 0\textperiodcentered 88 (0\textperiodcentered 83--0\textperiodcentered 93) & 0\textperiodcentered 94 (0\textperiodcentered 92--0\textperiodcentered 97) & 0\textperiodcentered 81 (0\textperiodcentered 79--0\textperiodcentered 84) & 0\textperiodcentered 89 (0\textperiodcentered 85--0\textperiodcentered 92) & 0\textperiodcentered 81 (0\textperiodcentered 73--0\textperiodcentered 90) & 0\textperiodcentered 84 (0\textperiodcentered 80--0\textperiodcentered 88) \\
\hspace{1em}\begin{minipage}[t]{4.2cm}\raggedright\hangindent=1em Wealth quintile 3\end{minipage} & 0\textperiodcentered 77 (0\textperiodcentered 71--0\textperiodcentered 84) & 0\textperiodcentered 85 (0\textperiodcentered 79--0\textperiodcentered 90) & 0\textperiodcentered 69 (0\textperiodcentered 64--0\textperiodcentered 74) & 0\textperiodcentered 76 (0\textperiodcentered 72--0\textperiodcentered 82) & 0\textperiodcentered 85 (0\textperiodcentered 80--0\textperiodcentered 90) & 0\textperiodcentered 73 (0\textperiodcentered 68--0\textperiodcentered 79) \\
\hspace{1em}\begin{minipage}[t]{4.2cm}\raggedright\hangindent=1em Wealth quintile 4\end{minipage} & 0\textperiodcentered 68 (0\textperiodcentered 61--0\textperiodcentered 76) & 0\textperiodcentered 77 (0\textperiodcentered 70--0\textperiodcentered 84) & 0\textperiodcentered 58 (0\textperiodcentered 54--0\textperiodcentered 63) & 0\textperiodcentered 64 (0\textperiodcentered 56--0\textperiodcentered 73) & 0\textperiodcentered 68 (0\textperiodcentered 64--0\textperiodcentered 73) & 0\textperiodcentered 63 (0\textperiodcentered 56--0\textperiodcentered 71) \\
\hspace{1em}\begin{minipage}[t]{4.2cm}\raggedright\hangindent=1em Wealth quintile 5 (richest)\end{minipage} & 0\textperiodcentered 54 (0\textperiodcentered 49--0\textperiodcentered 60) & 0\textperiodcentered 61 (0\textperiodcentered 57--0\textperiodcentered 66) & 0\textperiodcentered 47 (0\textperiodcentered 43--0\textperiodcentered 51) & 0\textperiodcentered 49 (0\textperiodcentered 41--0\textperiodcentered 58) & 0\textperiodcentered 57 (0\textperiodcentered 52--0\textperiodcentered 63) & 0\textperiodcentered 52 (0\textperiodcentered 44--0\textperiodcentered 61) \\
\multicolumn{7}{@{}l}{\hspace{1em}\textit{\scriptsize Reference: rural residence; wealth quintile 1 (poorest)}}\\
\end{longtable}
\endgroup
\end{landscape}

\subsection{Joint counterfactual burden}\label{sec:burden}
Exposures improved across the observation window, so we report the joint counterfactual at two standardisations; the policy-relevant one is the exposure distribution of 2018--2024 births. There the joint shift corresponded to 25·1\% (95\% confidence interval 22·4--27·3) of under-5 deaths under the primary survival estimand (eTable~\ref{tab:s_recentdecade_survival}), and 26·4\% (24·0--28·2) under the exact-binary sensitivity analysis (eTable~\ref{tab:s_recentdecade}). Averaged over 2000--2024 exposures the same counterfactual gives 30·5\% (27·5--32·1) and 32·2\% (29·8--33·6) (eTable~\ref{tab:s_pafs}). The joint fraction moved by at most 1·2 points, to 23·9\% and 26·1\%, when education and spacing were allowed to interact or their effects to vary with child age (eTable~\ref{tab:s_extensions}).

\begin{figure}[!htbp]
\centering
\includegraphics[width=\textwidth]{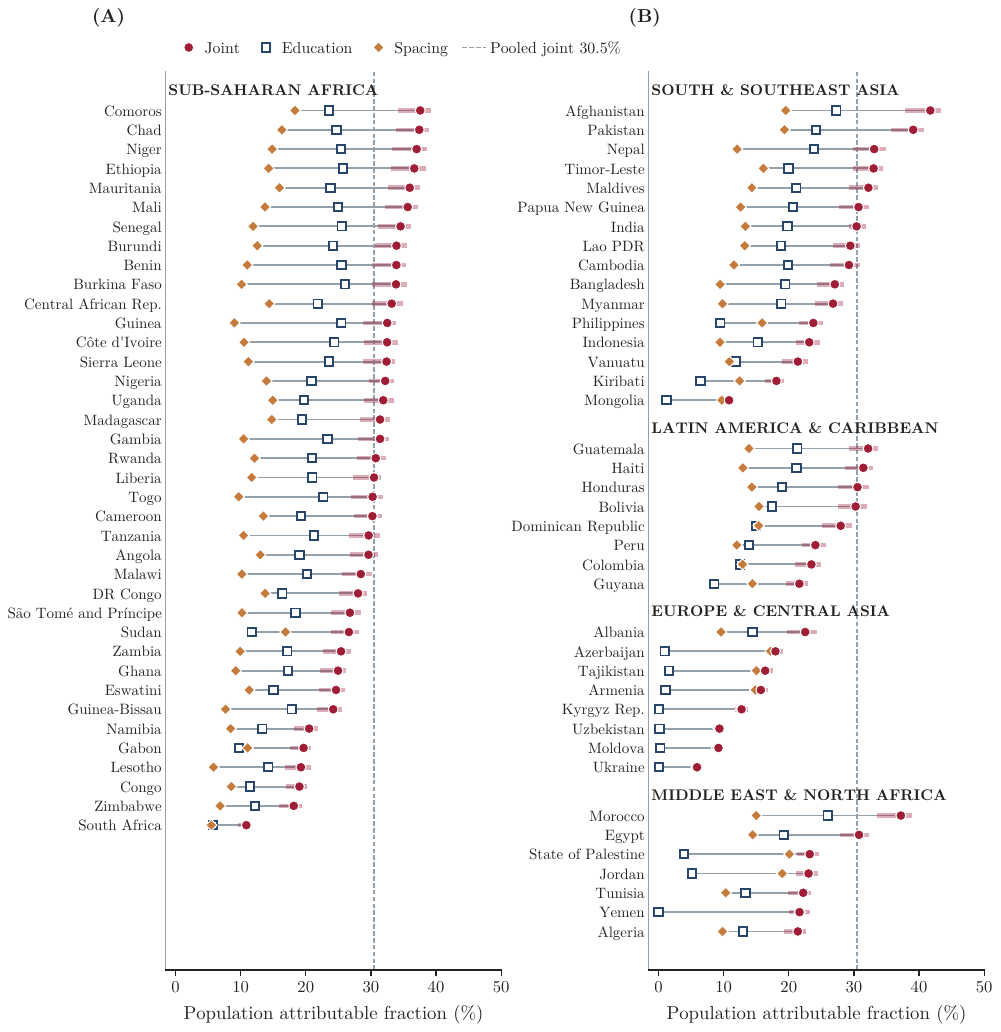}
\caption{\textbf{Country ranking of population attributable fractions for the policy-eligible education, birth-spacing, and joint counterfactuals in 77 countries.}
All values are from the primary discrete-time survival model, the model behind the headline estimate, with each country evaluated at its own observed exposure distribution (eTable~\ref{tab:t2_master_country}). The 25\textperiodcentered 1\% headline additionally re-standardises the pooled fraction to 2018--2024 exposures, which is not possible country by country because 34 of the 77 countries have no 2018--2024 births. Countries are grouped by study region, sub-Saharan Africa in panel A and the other four regions in panel B, and ordered by the joint fraction. For each country a grey line joins the education, spacing, and joint fractions; the maroon band is the 95\% confidence interval of the joint fraction from 1,000 country-cluster bootstrap refits, which reflects uncertainty in the pooled model at that country's exposure profile rather than an independent national estimate. The dashed line is the pooled joint fraction on the same basis (30\textperiodcentered 5\%), the birth-weighted pool of the country values. The joint fraction lies below the sum of the two single-lever fractions because the same births are eligible for both shifts. Study regions are analytic groupings, not the World Health Organization classification. Data from 215 Demographic and Health Surveys and UNICEF Multiple Indicator Cluster Surveys, 79 low-income and middle-income countries, 2000--2024.}
\label{fig:paf}
\end{figure}

The joint fraction decomposes into two single-lever targets: at contemporary exposures education was the larger at 16·9\% (14·2--19·5) and spacing second at 9·9\% (8·0--11·1); at long-window exposures the two are 20·1\% (17·3--21·8) and 12·8\% (11·5--14·1). It sits below their arithmetic sum, as eligibility overlaps. The joint shift ranged from 5·9\% to 41·7\% across countries (Figure~\ref{fig:paf}; eFigures~\ref{fig:ef_country_paf} and~\ref{fig:worldmaps}; eTable~\ref{tab:s_regional_paf}). The education fraction is controlled and wealth-adjusted: removing the wealth adjustment raises it to 28·5\% at long-window exposures (eTable~\ref{tab:s_mediation}).

Applied to UN IGME national totals as an order-of-magnitude scenario, the contemporary fraction corresponds to approximately 1·08 million deaths per year (0·96--1·17 million; Table~\ref{tab:t2_avertable}; eTable~\ref{tab:s_igme}), against 1·31 million (1·18--1·37 million) at long-window exposures. The two estimands are reconciled against the same UN IGME annualisation basis in eTable~\ref{tab:s_burden_reconciled}. Against the SDG 3·2 target of 25 per 1,000, 23 of the 77 countries had already reached it and a further 11 would cross below under the joint counterfactual, leaving 43 above under either estimand (eTable~\ref{tab:s_sdg}); this is an illustrative scenario, not a forecast.

\begingroup\footnotesize
\setlength{\tabcolsep}{4pt}\renewcommand{\arraystretch}{1.15}
\begin{table}[htbp]\centering
\caption{Potentially avertable under-5 deaths under the joint maternal-education
and birth-spacing counterfactual.}\label{tab:t2_avertable}
\noindent\begin{tabular}{@{}>{\raggedright\arraybackslash}p{4.7cm}>{\raggedleft\arraybackslash}p{2.6cm}>{\raggedleft\arraybackslash}p{2.75cm}>{\raggedleft\arraybackslash}p{2.2cm}@{}}
\toprule
 & \shortstack[c]{Joint PAF\\(\%, 95\% CI)} & \shortstack[c]{Potentially avertable\\deaths per year} & \shortstack[c]{UN-IGME 2024\\U5 deaths} \\
\midrule
\multicolumn{4}{@{}>{\raggedright\arraybackslash}p{13.0cm}@{}}{\textbf{Pooled included countries --- contemporary (2018--2024 exposure distribution)}}\\
\hspace{1em}Survival estimand (primary) & 25\textperiodcentered 1 (22\textperiodcentered 4 to 27\textperiodcentered 3) & 1{,}080{,}000 & 4{,}280{,}000 \\
\hspace{1em}Exact-binary estimand (sensitivity) & 26\textperiodcentered 4 (24\textperiodcentered 0 to 28\textperiodcentered 2) & .. & 4{,}280{,}000 \\
\multicolumn{4}{@{}>{\raggedright\arraybackslash}p{13.0cm}@{}}{\textbf{Pooled included countries --- long-window (2000--2024 exposure distribution)}}\\
\hspace{1em}Survival estimand (primary) & 30\textperiodcentered 5 (27\textperiodcentered 5 to 32\textperiodcentered 1) & 1{,}310{,}000 & 4{,}280{,}000 \\
\hspace{1em}Exact-binary estimand (sensitivity) & 32\textperiodcentered 2 (29\textperiodcentered 8 to 33\textperiodcentered 6) & 1{,}410{,}000 & 4{,}280{,}000 \\
\midrule
\multicolumn{4}{@{}>{\raggedright\arraybackslash}p{13.0cm}@{}}{\textbf{Highest-burden countries (top 15 by avertable deaths; survival, own observed exposures)}}\\
Nigeria & 32\textperiodcentered 2 (29\textperiodcentered 6 to 33\textperiodcentered 5) & 275{,}000 & 856{,}000 \\
India & 30\textperiodcentered 4 (29\textperiodcentered 3 to 31\textperiodcentered 9) & 187{,}000 & 615{,}000 \\
Pakistan & 39\textperiodcentered 1 (35\textperiodcentered 7 to 40\textperiodcentered 8) & 149{,}000 & 382{,}000 \\
Democratic Republic of the Congo & 28\textperiodcentered 0 (25\textperiodcentered 2 to 29\textperiodcentered 4) & 108{,}000 & 385{,}000 \\
Ethiopia & 36\textperiodcentered 7 (33\textperiodcentered 1 to 38\textperiodcentered 5) & 66{,}400 & 181{,}000 \\
Niger & 37\textperiodcentered 0 (33\textperiodcentered 3 to 38\textperiodcentered 6) & 43{,}800 & 118{,}000 \\
Afghanistan & 41\textperiodcentered 7 (37\textperiodcentered 9 to 43\textperiodcentered 3) & 32{,}500 & 77{,}800 \\
Chad & 37\textperiodcentered 4 (33\textperiodcentered 9 to 38\textperiodcentered 9) & 29{,}500 & 79{,}000 \\
Bangladesh & 27\textperiodcentered 1 (24\textperiodcentered 4 to 28\textperiodcentered 6) & 28{,}500 & 105{,}000 \\
Sudan & 26\textperiodcentered 6 (23\textperiodcentered 9 to 28\textperiodcentered 2) & 27{,}100 & 102{,}000 \\
Uganda & 31\textperiodcentered 9 (28\textperiodcentered 9 to 33\textperiodcentered 5) & 26{,}300 & 82{,}600 \\
Tanzania & 29\textperiodcentered 7 (26\textperiodcentered 7 to 31\textperiodcentered 4) & 25{,}600 & 86{,}300 \\
Mali & 35\textperiodcentered 7 (32\textperiodcentered 1 to 37\textperiodcentered 2) & 24{,}300 & 68{,}300 \\
Côte d'Ivoire & 32\textperiodcentered 5 (29\textperiodcentered 0 to 34\textperiodcentered 1) & 20{,}700 & 63{,}800 \\
Angola & 29\textperiodcentered 6 (26\textperiodcentered 8 to 31\textperiodcentered 1) & 19{,}800 & 67{,}000 \\
\midrule
\textit{Top 15 as a share of all 77 countries} & & 79\textperiodcentered 4\% & \\
\bottomrule
\end{tabular}
\begin{minipage}{\linewidth}\vspace{2pt}\footnotesize
The joint counterfactual raises mothers with less than secondary schooling to
secondary and shifts preceding birth intervals shorter than 24 months into the
24--47 month window, in one g-computation pass; only policy-eligible births are
shifted, so mothers already educated to secondary level, adequate or long intervals,
first births, and missing exposures remain factual. Estimates are conditional
counterfactual quantities contingent on fully achieving both shifts, not projected
programme effects, and the education shift acts over years to a generation rather
than within a programme year. The \emph{contemporary} rows re-standardise the
fitted surface to the exposure distribution of 2018--2024 births and are the
appropriate figures for present-day policy; the \emph{long-window} rows average
exposures over 2000--2024 and are higher because schooling and birth spacing both
improved across that window. Discrete-time survival is the primary estimand and
exact-binary g-computation the sensitivity analysis. Avertable deaths in the survival
rows apply the pooled fraction to the 4,282,677 UN IGME 2024 under-5 deaths in the 77
countries; the exact-binary long-window figure instead sums each country's fraction
times its own deaths, which weights high-burden countries by their deaths, so its
implied total differs; the contemporary exact-binary surface was not decomposed by
country (..). Country values come from the same survival surface as the pooled
rows, each evaluated at that country's own observed exposure distribution rather
than re-standardised to 2018--2024, because 34 of the 77 countries have no
2018--2024 births; intervals are 95\% country-cluster refit bootstrap
percentiles. They are an illustrative decomposition of one pooled model, not
independent national estimates; they are rounded to three significant figures and
are ordered by absolute burden. All 77 countries with estimable counterfactuals are
listed in eTable~\ref{tab:t2_master_country}. Pooled estimates represent
births in the included surveys, which are not a probability sample of all
low-income and middle-income countries.
PAF\,=\,population attributable fraction. CI\,=\,confidence interval.
UN-IGME\,=\,United Nations Inter-agency Group for Child Mortality Estimation.
Data from 215 Demographic and Health Surveys and UNICEF Multiple Indicator Cluster Surveys, 79 low-income and middle-income countries, 2000--2024.
\end{minipage}
\end{table}
\endgroup

\subsection{Wealth-related inequality}\label{sec:inequality}
Under-5 mortality was concentrated among poorer households, with a concentration index of $-$0·134 (95\% confidence interval $-$0·155 to $-$0·105), visible as a poorest-to-richest, urban--rural, and maternal-education gap (eFigure~\ref{fig:ef_inequality}; eTable~\ref{tab:t3_master_equity}). The outcome is binary with a survey-weighted mean risk of 8·9\% in this complete-wealth cohort (the 92·2 per 1,000 above covers all 79 countries' exact-cohort births), so the standard index is bounded at $\pm$0·911 rather than $\pm$1; the Wagstaff-normalised index is $-$0·147 ($-$0·168 to $-$0·117) and the Erreygers-corrected index $-$0·048 ($-$0·059 to $-$0·040), so the conclusion does not depend on the normalisation.

Wagstaff decomposition attributed the largest explained share to maternal education (46·1\%, 39·8--53·1; Table~\ref{tab:t3_inequality}; eTable~\ref{tab:s_decomp}), then urban--rural residence (23·1\%, 17·8--34·2), leaving an 18·9\% residual (eFigure~\ref{fig:ef_inequality}). These shares are a descriptive accounting on one linear model, not causal pathways; a negative share marks a determinant that slightly attenuates the gradient. Mortality was concentrated among poorer households in 75 of 77 countries, but the steepness varied sharply: steep in Nigeria (index $-$0·189, poorest-to-richest ratio 3·03) and only weakly wealth-patterned in Niger, where mortality was uniformly high ($-$0·042, ratio 1·35; eTable~\ref{tab:t3_master_equity}). The decline in mortality was not matched by any narrowing of this gradient.

\FloatBarrier
\FloatBarrier

\begingroup\footnotesize
\setlength{\tabcolsep}{4pt}\renewcommand{\arraystretch}{1.15}
\begin{table}[htbp]\centering
\caption{Decomposition of wealth-related inequality in
under-5 mortality, exact $\geq$60-month follow-up cohort.}
\label{tab:t3_inequality}
\begin{tabular}{@{}>{\raggedright\arraybackslash}p{4.9cm}>{\raggedleft\arraybackslash}p{3.0cm}>{\raggedleft\arraybackslash}p{4.3cm}@{}}
\toprule
Determinant & Contribution & Share of total (\%, 95\% CI) \\
\midrule
Education & $-$0\textperiodcentered 0619 & 46\textperiodcentered 1 (39\textperiodcentered 8 to 53\textperiodcentered 1) \\
Residence & $-$0\textperiodcentered 0310 & 23\textperiodcentered 1 (17\textperiodcentered 8 to 34\textperiodcentered 2) \\
Residual & $-$0\textperiodcentered 0253 & 18\textperiodcentered 9 \\
Birth interval & $-$0\textperiodcentered 0101 & 7\textperiodcentered 5 (6\textperiodcentered 2 to 10\textperiodcentered 3) \\
Birth order & $-$0\textperiodcentered 0043 & 3\textperiodcentered 2 (1\textperiodcentered 0 to 4\textperiodcentered 5) \\
Maternal age & $-$0\textperiodcentered 0030 & 2\textperiodcentered 2 (1\textperiodcentered 4 to 3\textperiodcentered 0) \\
Child sex & 0\textperiodcentered 0001 & $-$0\textperiodcentered 1 ($-$0\textperiodcentered 2 to 0\textperiodcentered 1) \\
Marital status & 0\textperiodcentered 0001 & $-$0\textperiodcentered 1 ($-$0\textperiodcentered 5 to 0\textperiodcentered 2) \\
Decade trend & 0\textperiodcentered 0003 & $-$0\textperiodcentered 3 ($-$0\textperiodcentered 6 to 0\textperiodcentered 2) \\
Birth type & 0\textperiodcentered 0008 & $-$0\textperiodcentered 6 ($-$0\textperiodcentered 8 to $-$0\textperiodcentered 3) \\
\midrule
\textbf{Total concentration index} & \textbf{$-$0\textperiodcentered 1343} ($-$0\textperiodcentered 1546 to $-$0\textperiodcentered 1053) & \textbf{100\textperiodcentered 0} \\
\hspace{1em}\textit{Wagstaff-normalised} & $-$0\textperiodcentered 1474 ($-$0\textperiodcentered 1683 to $-$0\textperiodcentered 1173) & \\
\hspace{1em}\textit{Erreygers-corrected} & $-$0\textperiodcentered 0479 ($-$0\textperiodcentered 0590 to $-$0\textperiodcentered 0402) & \\
\bottomrule
\end{tabular}
\begin{minipage}{\linewidth}\vspace{2pt}\footnotesize
Wagstaff-type decomposition of the wealth-related concentration index of under-5
mortality on the exact follow-up cohort, with explicit missing-exposure categories
and complete-wealth ranking. Contributions are computed from a weighted linear
probability model of mortality on the determinants, including survey decade
(2000--2009, 2010--2019, 2020--2024; ``Decade trend''), with the wealth quintile as the
ranking variable and excluded from the predictor set; the shares are a descriptive
accounting on this model, not causal pathways, and a negative share marks a
determinant that attenuates the gradient; contributions sum exactly to
the total index, and the residual is the remainder not explained by the measured
determinants and so carries no bootstrap interval. The primary index is the standard
(unnormalised) concentration index. For a binary outcome its attainable range is
bounded by the outcome mean rather than by $\pm$1: at a mean mortality risk of
8\textperiodcentered 9\% the index can fall only
between $-$0\textperiodcentered 911 and 0\textperiodcentered 911. The Wagstaff-normalised index (dividing by
one minus the mean) and the Erreygers-corrected index (which additionally satisfies
mirror symmetry between mortality and survival) are therefore reported alongside it.
Negative values throughout denote mortality concentrated among poorer households.
Shares are each determinant's contribution as a percentage of the total index; 95\%
CIs are country-cluster percentile bootstraps. CI\,=\,confidence interval.
Data from 215 Demographic and Health Surveys and UNICEF Multiple Indicator Cluster Surveys, 79 low-income and middle-income countries, 2000--2024.
\end{minipage}
\end{table}
\endgroup

\subsection{Comparison with the conventional pooled approach}\label{sec:decomposition}
\begin{figure}[!htbp]
\centering
\includegraphics[width=0.95\textwidth]{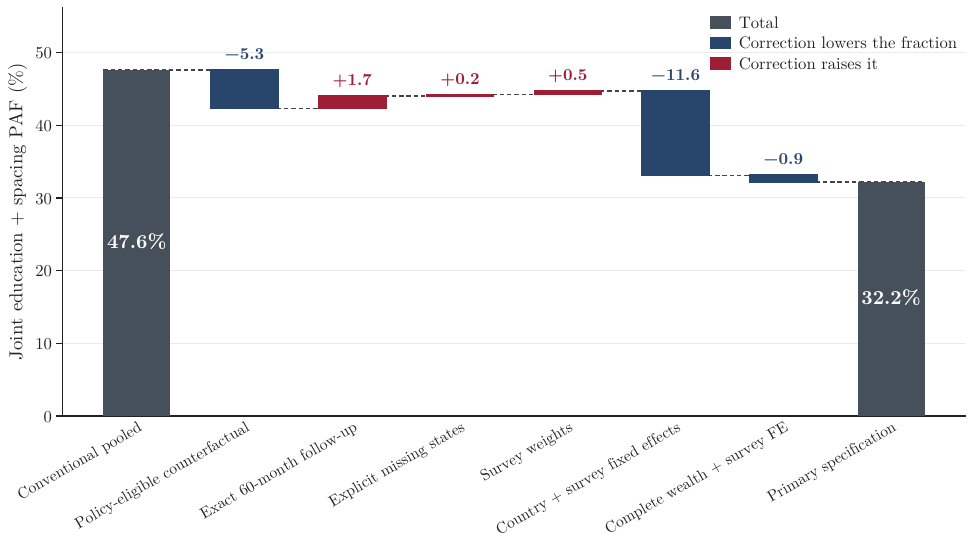}
\caption{\textbf{Why the conventional pooled estimate of the joint attributable fraction is nearly one and a half times the primary estimate.} Estimand-shift decomposition of the joint population attributable fraction. The left-most bar is the conventional pooled approach applied to this cohort, which differs from the primary specification in six modelling choices: country-clustered standard errors without a country or survey adjustment term, a whole-population counterfactual shift, the legacy imputed follow-up definition, collapsed missing-exposure categories, unweighted estimation, and the full rather than the complete-wealth cohort. Each is corrected in turn until the specification matches the primary one (right-most bar). Adjustment for country and survey is the dominant single correction; the counterfactual definition, a policy-eligible rather than whole-population shift, is the second largest in this order. Contributions depend on the order in which the corrections are made; eTable~\ref{tab:s_shapley} gives values averaged over every ordering. Three corrections (exact follow-up, explicit missing-exposure states, and survey weighting) move the estimate upward rather than downward, so the net revision is not simply a shrinking exercise. The sequence is run on the exact-binary surface, because the conventional practice it benchmarks is a binary-outcome model, and so terminates at the exact-binary fraction of 32\textperiodcentered 2\% rather than at the survival-primary 30\textperiodcentered 5\%. Each bar is an independent full-data point estimate; the sequence attributes a point-estimate gap to specific modelling choices and carries no resampling uncertainty of its own. PAF\,=\,population attributable fraction; FE\,=\,fixed effects. Data from 215 Demographic and Health Surveys and UNICEF Multiple Indicator Cluster Surveys, 79 low-income and middle-income countries, 2000--2024.}
\label{fig:ef_waterfall}
\end{figure}

Applying the conventional pooled approach to this same cohort reproduces a joint fraction of 47·6\%, nearly one and a half times the corrected estimate of 32·2\%. It differs from ours in six modelling choices, itemised in the Figure~\ref{fig:ef_waterfall} caption; correcting each in turn shows where the excess arises.

The dominant correction is adjustment for country and survey, which lowers the fraction by 11·6 percentage points. It remains the largest in every ordering of the six corrections (Shapley value 10·4 points, range 8·5--11·5; eTable~\ref{tab:s_shapley}). Maternal schooling is lower and under-5 mortality higher in poorer countries, so clustering standard errors on country without adjusting for it absorbs a between-country ecological association into what is then reported as an individual-level effect. In this order the counterfactual definition is the second largest correction, at 5·3 points, although its contribution depends on the order because it interacts with the handling of missing exposures: shifting the whole population credits the counterfactual with changes no policy could deliver, and shifting only the policy-eligible does not. In this order three further corrections moved the estimate upward rather than down, and a final restriction to the complete-wealth cohort with survey fixed effects reached the primary exact-binary fraction of 32·2\%. The revision is therefore not one-directional, and we regard the fully corrected figure as better identified.

\FloatBarrier

\section{Discussion}\label{sec:discussion}
The principal finding is the joint counterfactual. Existing multi-country work estimates risks one at a time and so over-counts when fractions are summed;\cite{ahmed} at long-window exposures the joint shift produced a fraction 2·5 percentage points below the naive sum of the two single-lever fractions (30·47\% against 32·95\%, before rounding). At contemporary exposures the model attributes a quarter of under-5 deaths to the two levers together, and across countries that burden is concentrated: 15 countries carry 79\% of it. These are conditional counterfactuals, characterising an opportunity rather than a forecast.

Across the three analyses one determinant ranks first. Maternal education has the steepest adjusted gradient, the largest single contribution to the counterfactual burden, and the largest explained share of wealth-related inequality; birth spacing is a complementary and more directly actionable target. Our education estimate is not comparable with the best-known prior counterfactual: Gakidou and colleagues attributed 51·2\% of the global decline in under-5 deaths between 1970 and 2009 to rising women's schooling, using an ecological first-differences model of country-year panels.\cite{gakidou} That is a share of a historical decline, estimated between countries; ours is a share of current deaths, estimated within them, under a shift applied only to the policy-eligible. Much of the distance between them is what the estimand-shift decomposition measures.

Education's fraction is a controlled contrast, not the mortality that universal secondary schooling would itself prevent. Education is upstream, propagating through fertility timing, autonomy, household resources, and care-seeking,\cite{cleland} and our model holds several of those pathways fixed. Quantities that do target the total effect are correspondingly larger. A global meta-analysis of 300 studies across 92 countries put the reduction in under-5 mortality at 31·0\% for mothers completing twelve years of schooling against none.\cite{balaj} Quasi-experimental estimates exploiting universal-primary-education reforms report 10--17\% lower odds of death per additional maternal school year.\cite{andriano} Our smaller figure is what remains once wealth, fertility timing, parity, union status, and residence are held fixed. The gap between the two is the mediated portion, not a disagreement. Its consistency across the three estimands nonetheless supports treating SDG 4 (quality education) and SDG 3·2 as a linked agenda.\cite{sdg}
Birth spacing is more proximate. It is consistent with maternal nutritional depletion, sibling competition, and breastfeeding curtailed by an overlapping pregnancy, the mechanisms for which the evidence is strongest,\cite{condemech,victorabf} and short intervals carry excess risk for the mother as well as the child.\cite{condeagudelo,condematernal} Estimates from these same survey programmes, matching short-interval to reference-interval births of the same mother, give an odds ratio near 1·5 for under-5 death,\cite{kozuki} and within-family models across the same survey programmes find that the excess infant mortality after short intervals persists once unobserved maternal heterogeneity is controlled.\cite{molitoris} Unlike education, spacing is directly modifiable within the maternal and child health platform, where postpartum family planning can be integrated into antenatal, postnatal, and immunisation contacts.\cite{clelandppfp,bhutta} Even so it standardises risk under a category replacement, so realistic uptake will achieve less.

The decomposition carries an implication beyond this cohort. Country-clustered standard errors are routinely reported in multi-country survey analyses as though they were a country adjustment; they are not, and a pooled model that clusters without adjusting risks a similar inflation wherever exposure and outcome are both patterned by national income.

\subsection{Comparison with previous estimates}\label{sec:comparison}
Our joint fraction is not directly comparable with most published multi-country figures, and the reasons are informative rather than incidental. Analyses that estimate attributable fractions one risk factor at a time\cite{ahmed,kefale} and then present them together produce a set whose sum exceeds what any combined policy could deliver, because eligibility overlaps. Our joint estimate is 2·5 percentage points below the naive sum at long-window exposures for exactly that reason. Kefale and colleagues, working in 24 low-income and lower-middle-income countries across two survey windows, found that the contribution of individual determinants shifts over time.\cite{kefale} We agree, which is why we report a contemporary estimand alongside the pooled one rather than treating a 25-year average as current.

The inequality findings converge with prior work, and what this analysis adds is agreement across methods: three methodologically distinct approaches place maternal education first. Wealth-related inequality in under-5 mortality has been documented at national and regional scale.\cite{chao,sharrow} Decomposition analyses in overlapping country sets have repeatedly identified maternal education as the largest single contributor: by Fairlie decomposition on wealth,\cite{fagbamigbewealth} and in companion analyses of the sex\cite{fagbamigbesex} and rural--urban\cite{fagbamigbeurban} axes. Concentration-index work on child undernutrition finds gradients of comparable magnitude in the same direction.\cite{birhanu}

Our concentration index of $-$0·134, with education accounting for 46·1\% of it, is consistent with that body of work. It differs in method. We decompose a concentration index on a weighted linear probability model, rather than a Fairlie decomposition of a group difference, and we report Wagstaff-normalised and Erreygers-corrected variants because a binary outcome cannot attain the index bounds.

\subsection{Strengths and limitations}\label{sec:limitations}
The study's strengths are its scale and regional coverage, including 11 countries reached only through MICS, its use of g-computation rather than prevalence-based formulae, and an explicit equity decomposition.\cite{victora}

The most consequential limitation is measurement timing. Four of the nine model variables, maternal education, marital status, household wealth, and urban residence, are recorded at interview rather than at the index birth, so schooling, assets, unions, or moves that changed afterwards are attributed to that birth. This can bias associations and counterfactuals either way, since an interview-time proxy shift is not a birth-time shift; we therefore label the covariate set baseline rather than pre-birth (eTable~\ref{tab:s_provenance}).

Selection into the birth-history sample is a second structural limitation. Births are reported by women alive, resident, and aged 15--49 at interview. Births to mothers who died, emigrated, or were absent are therefore systematically missing, and maternal death is itself associated with child death. Recall can also omit or displace early deaths,\cite{pullum} an error documented across survey programmes and instruments, and one that biases both fertility and mortality downward where it occurs.\cite{masquelier} Restricting the binary cohort to exact 60-month follow-up removes the misclassification of incompletely followed children as survivors but selects on time since birth, which the survival analysis checks by retaining censored births and agreeing within about two percentage points.

G-computation PAFs rest on measured-confounding assumptions and are not trial effect sizes; residual confounding cannot be excluded. E-values,\cite{vanderweele} computed on the odds-ratio scale as an approximation to the risk ratio for an outcome of about 9\%, were 2·34 for secondary education (2·23 at the confidence limit nearer the null) and 8·37 for multiple birth (7·06) (eTable~\ref{tab:s_evalues}), so an unmeasured confounder would need associations with both exposure and mortality stronger than most measured covariates to explain them away. Replacement fertility, a shorter interval after the preceding child's death, could inflate the apparent harm of short spacing; the harmonised histories do not link siblings, so this could not be tested. Nine specifications, spanning weighting, fixed-effects choice, three treatments of missing wealth, DHS-only, and complete-case, each moved the joint fraction by at most 1·24 percentage points, and an ablation grid moves it further with the ambition of the imagined shift than with the adjustment set (eTables~\ref{tab:s_sensitivity} and~\ref{tab:s_ablation}). Allowing education and spacing to interact moved the contemporary joint fraction by 1·2 points (eTable~\ref{tab:s_extensions}). The 1·08 million figure also carries UN IGME's own death-count uncertainty: combined with the PAF interval this widens to roughly 0·80--1·35 million (eTable~\ref{tab:s_igme_uncertainty}).

Three limitations bound the scope. The estimands share one cohort and covariate set, so their convergence is mutually reinforcing rather than independent, and the inequality decomposition leaves an 18·9\% residual. Pooled quantities describe births in the included surveys: 54 of the 79 countries contribute more than one round, so countries surveyed more often carry more weight, which is why the country is the unit of resampling and of the variance estimator. A DHS-only refit moves the joint fraction by 0·24 percentage points (eMethods).

\subsection{Policy implications}\label{sec:policy}
Three priorities follow. First, the modelled burden is largest when education and birth spacing are shifted together, which argues for considering the two levers jointly and prioritising geographically. They plausibly share delivery contact points, so closer coordination of health and education budgets is worth testing, although our data show where the burden lies, not whether any mechanism would work. Second, maternal schooling carries the largest single modifiable share of both recorded deaths and wealth-related inequality. Education spending may therefore warrant attention in child-survival planning, as an SDG 4 target with a plausible SDG 3·2 return. What expanding schooling would deliver differs from this contrast, and it arrives with the next generation of births. Third, of the two levers, birth spacing is the more directly actionable within existing maternal and child health platforms. It belongs as an indicator in postpartum care-quality dashboards, recognising that realistic uptake will achieve less than the modelled shift.

\backmatter

\bmhead{Supplementary information}
The supplementary appendix (eMethods, eTables and eFigures) follows the reference list in this file.

\section*{Declarations}

\bmhead{Ethics approval and consent to participate}
DHS and MICS surveys receive national ethical approval, DHS additionally holds ICF Institutional Review Board approval, and respondents provide informed consent. This secondary analysis of de-identified, publicly released data required no further approval.

\bmhead{Consent for publication}
Not applicable.

\bmhead{Availability of data and materials}
Individual-level DHS and MICS microdata cannot be redistributed under the providers' data-use terms, but are freely available to any researcher from the DHS Program (https://dhsprogram.com) and UNICEF MICS (https://mics.unicef.org) after registration. No such restriction applies to the materials generated by this study: the complete analysis code, the evidence registry mapping every reported number to its source file and script, and all derived aggregate tables are openly available in a public GitHub repository and archived on Zenodo (DOI: 10.5281/zenodo.24438690).

\bmhead{Competing interests}
The authors declare no competing interests.

\bmhead{Funding}
This study received no specific funding. The corresponding author had full access to all derived outputs and final responsibility for the decision to submit.

\bmhead{Authors' contributions}
Md Muhtasim Munif Fahim conceptualised the study, designed the analytical framework, developed the analysis software, conducted the formal analyses, curated the derived outputs, generated the figures and tables, and drafted the manuscript (Conceptualization, Methodology, Software, Formal analysis, Data curation, Investigation, Validation, Visualization, Writing -- original draft). M. Monimul Huq co-supervised the study and critically revised the manuscript for important intellectual content (Supervision, Writing -- review \& editing). M. Sabiruzzaman co-supervised the study and critically revised the manuscript for important intellectual content (Supervision, Writing -- review \& editing). Md Rezaul Karim supervised the study, contributed to its conceptualisation and to statistical interpretation, administered the project, critically revised the manuscript, and is the corresponding author (Supervision, Conceptualization, Methodology, Project administration, Writing -- review \& editing). All authors had access to the derived outputs and approved the final draft before submission. Md Rezaul Karim is the guarantor.

\bmhead{Acknowledgements}
We thank the DHS Program, IPUMS-DHS, national statistical offices, survey teams, and participating women and households whose data made this analysis possible.

\end{document}


\begin{titlepage}
\begin{center}
\vspace*{2cm}
{\Large \textbf{Supplementary Appendix}}\par
\vspace{0.8cm}
{\large Maternal Education, Birth Spacing, and Under-5 Mortality in 77 Low- and Middle-Income Countries}\par
\vspace{0.3cm}
{\large Supplement to a harmonised analysis of 215 Demographic and Health Surveys and UNICEF MICS across 79 countries, 2000--2024 (8\,184\,578 births with exact 60-month follow-up)}\par
\vspace{1.5cm}
{\large Md Muhtasim Munif Fahim$^{1}$, M. Monimul Huq$^{2}$, M. Sabiruzzaman$^{2}$, Md Rezaul Karim$^{1*}$}\par
\vspace{0.5cm}
{$^{1}$Data Science Research Lab, Department of Statistics and Data Science, University of Rajshahi, Rajshahi, 6205, Bangladesh.\par
$^{2}$Department of Statistics and Data Science, University of Rajshahi, Rajshahi, 6205, Bangladesh.}\par
\vspace{0.2cm}
{$^{*}$Corresponding author: Md Rezaul Karim; e-mail: mrkarim@ru.ac.bd}\par
\vfill
{This appendix accompanies the manuscript of the same title.}\par
\vspace{0.4cm}
{Data freeze: 12 April 2026 \quad Code and derived outputs: see the manuscript's data availability statement.}\par
\end{center}
\end{titlepage}

\tableofcontents
\listoftables
\listoffigures
\clearpage

\section*{Abbreviations}\addcontentsline{toc}{section}{Abbreviations}
\begin{tabular}{@{}ll@{}}
CI & confidence interval \\
CR0, CR1 & cluster-robust variance, without and with a finite-sample correction \\
DHS & Demographic and Health Surveys \\
ECA & Europe and Central Asia (study region) \\
FE & fixed effects \\
ISO3 & three-letter country code (ISO 3166-1 alpha-3) \\
LAC & Latin America and the Caribbean (study region) \\
LMICs & low-income and middle-income countries \\
MENA & Middle East and North Africa (study region) \\
MICS & Multiple Indicator Cluster Surveys (MICS5--MICS7: survey rounds 5 to 7) \\
PAF & population attributable fraction \\
SDG & Sustainable Development Goal \\
SE & standard error \\
SII & slope index of inequality \\
SSA & sub-Saharan Africa (study region) \\
SSEA & South and Southeast Asia (study region) \\
U5M, U5MR & under-5 mortality; under-5 mortality rate \\
UN IGME & United Nations Inter-agency Group for Child Mortality Estimation \\
UNICEF & United Nations Children's Fund \\
WHO & World Health Organization \\
\end{tabular}
\clearpage

\setlength{\LTcapwidth}{\textwidth}

\section{Extended Methods}

\subsection{Analytical cohort and the exact follow-up requirement}\label{emeth:cohort}

The cohort was assembled from DHS Birth Recode files and UNICEF MICS birth
histories fielded during 2000--2024, harmonised through a single reproducible
pipeline. MICS contributed only the 11 countries the DHS programme did not reach
in the window, so no country contributes data from both programmes.

Three harmonisation limitations are MICS-specific. MICS5 encodes the preceding
birth interval in raw months whereas MICS6 and MICS7 use an ordinal category, which
is mapped to a common scale at harmonisation; MICS truncates birth order at 4 or
more, coarsening the parity contrast for those countries; and the Pacific island
surveys are individually small. The 11 MICS-only countries are also
disproportionately lower-mortality settings (61$\cdot$2 against 93$\cdot$2 under-5
deaths per 1,000 births in the exact cohort), so they enter the pooled surface at a
lower baseline risk. MICS contributes 16 of the 215 surveys and 322,573 births;
refitting on DHS surveys alone moves the joint attributable fraction from
32$\cdot$20\% to 32$\cdot$44\% (eTable~\ref{tab:s_sensitivity}), and because the
primary model carries a fixed effect for each country-survey, level differences between the
two programmes are absorbed rather than propagated into the pooled contrasts.

The outcome is death before 60 completed months. A child can be classified as
having survived to five years only where five years of follow-up are actually
observed; classifying incompletely followed children as survivors biases the
outcome downwards and, because follow-up length is correlated with the exposures
of interest, biases attributable fractions upwards. Harmonisation therefore
preserves exact century-month codes for birth, death, interview, and censoring, and
the primary binary cohort is restricted, \emph{independently of outcome}, to
births with at least 60 months of observed follow-up. The discrete-time survival
analysis instead uses each birth's full observed history and so retains births
censored before 60 months; it is the primary estimand precisely because it does not
require that restriction.

Operationally, a birth is eligible for the binary cohort when its interview century-month
code minus its birth century-month code is at least 60, both codes being valid positive
integers; eligibility never depends on whether the child died. A death counts as an under-5
event when its reported age at death in months is below 60 and no later than the interview.
A reported age at death later than the interview is treated as unknown, and such a birth
leaves both cohorts rather than being classified either way. Month resolution does not
remove reporting error: in these birth histories ages at death from 24 months are recorded
in whole years, and ages below 24 months heap on 12 months, with deaths reported at 12
months 5$\cdot$5 times the mean of those at 11 and 13 months
(eFigure~\ref{fig:ef_heaping}). The eligibility boundary itself shows no displacement:
births with exactly 60 months of follow-up number 1$\cdot$02 times the mean of those with 59
and 61.

\emph{Household wealth.} Each programme supplies a wealth index built within each survey by
principal components of household assets and dwelling characteristics, and its quintiles
(DHS variable \texttt{v190}, MICS \texttt{windex5}), following Filmer and Pritchett (2001). We used these as supplied and
did not re-estimate a harmonised index across programmes. The two indices use different asset
lists and are not on a common absolute scale, but the analysis never needs one: quintiles are
defined within each survey, every model carries a fixed effect for each country-survey, the
concentration index ranks households within their own survey, and no country contributes data
from both programmes. What enters every model is therefore a household's relative position
within its own survey, the same use of programme-supplied quintiles as earlier pooled DHS and
MICS estimates of child mortality by wealth (Chao and colleagues, 2018). The 22 rounds without a wealth index
are described in eTable~\ref{tab:s_excluded}.

\subsection{Exposure states and the counterfactual definition}\label{emeth:exposures}

Maternal education and the preceding birth interval enter as explicit categorical
states, with missingness retained as its own level rather than dropped or folded
into a reference category. The birth interval distinguishes first births (no
preceding interval exists), intervals shorter than 24 months, 24--47 months,
48 months or longer, and missing intervals among non-first births.

Counterfactual shifts are \emph{policy-eligible}: the education intervention moves
only mothers with no or primary schooling to secondary, and the spacing
intervention moves only observed intervals shorter than 24 months among non-first
births into the 24--47 month window. Mothers already at secondary or higher
education, already-adequate and long intervals, first births, and missing exposures
are left factual. A whole-population shift, the conventional formulation,
would credit the intervention with moving people who are already at target, and
overstates what any policy could attain.

\subsection{Estimation and uncertainty}\label{emeth:estimation}

The primary surface is a survey-weighted logistic model carrying a fixed effect for each
country-survey and five-year birth-cohort indicators. The fixed effects matter: maternal
schooling is lower and under-5 mortality higher in poorer countries, so a pooled model that
clusters standard errors on country \emph{without adjusting for it} absorbs a
between-country ecological association into what is reported as an individual-level
effect. Clustering is not adjustment. Because each country-survey has its own intercept,
and country-surveys nest within countries, the reported associations are within-survey
contrasts: the fixed effects absorb every between-country and between-survey difference in
baseline mortality, and do not remove individual-level or time-varying confounding. The
survival model carries the same terms, so the headline estimate is a within-survey contrast
too.

Population attributable fractions are estimated by g-computation on that surface, and the
primary estimand is the discrete-time survival model fitted to the full observed birth
history. It is a pooled logistic model for the monthly hazard $h_{im}$ of birth $i$ in month
$m$ of life, $\operatorname{logit} h_{im} = \alpha_m + x_i^{\top}\beta$, with a separate
baseline $\alpha_m$ for each of months 0--59 and the same covariates and fixed effects as the
binary surface; covariate effects are constant across child age. A birth's risk of death by
60 months is $r_i = 1 - \prod_{m=0}^{59} (1 - h_{im})$, and a population attributable fraction
is $1 - \bar r^{\,\mathrm{cf}} / \bar r$, where $\bar r$ and $\bar r^{\,\mathrm{cf}}$ are the
survey-weighted mean factual and counterfactual risks. The model is fitted to grouped
person-month sufficient statistics, which gives the same likelihood as the expanded
person-month data.

\emph{Censoring and standardisation.} A birth observed for fewer than 60 months contributes
the person-months it was at risk, up to the month of interview or of death, so it informs
the hazard only over months it was observed. The standardised risks are then averaged over
every birth in the survival cohort, censored or not: each birth's $r_i$ is computed from its
covariates and survey effect, never from its observed outcome, so a censored birth enters
the standardisation through its covariates. This assumes censoring is non-informative given
the covariates. Censoring here is administrative, fixed by the interview date, and the
five-year birth-cohort indicators absorb its dependence on calendar time. No covariate
varies with the child's age: all nine are fixed at baseline (Section~\ref{emeth:timing}), and
only the monthly baselines $\alpha_m$ change over months 0--59, so covariate effects are
constant over age. The age-band extension in eTable~\ref{tab:s_extensions} relaxes that.

\emph{Estimator.} Write $e_i$ and $s_i$ for birth $i$'s factual education and preceding-interval
categories, and $g_E$, $g_S$ for the policy-eligible shifts: $g_E$ sets no or primary
schooling to secondary and leaves other values unchanged, and $g_S$ sets an interval shorter
than 24 months to 24--47 months and leaves other values, first births and missing intervals
unchanged. The joint fraction is
\[
\mathrm{PAF}_{\mathrm{joint}} = 1 -
\frac{\sum_i w_i \, r_i\{g_E(e_i),\, g_S(s_i)\}}{\sum_i w_i \, r_i(e_i,\, s_i)},
\]
with $w_i$ the survey weight and both shifts applied to the same birth in one evaluation;
the single-lever fractions apply one shift and leave the other exposure factual. The shifts
are deterministic: every eligible birth is assigned the target category, rather than a
category drawn at random. For the contemporary estimand $w_i$ is multiplied by the
importance weight $\pi_{2018\text{--}2024}(e_i, s_i) / \pi(e_i, s_i)$, the share of births
in that education-by-interval cell among 2018--2024 births divided by its share in the
cohort. A country's fraction restricts both sums to its births.

\emph{Fitting.} The survival likelihood is evaluated on 1,171,974 distinct covariate patterns
by 60 months, a sufficient-statistic form identical to the person-month likelihood of the
9,960,571 births. Its 288 parameters are estimated by deterministic, full-batch
limited-memory quasi-Newton optimisation (the SciPy bounded routine); no stochastic gradient
method is used. PyTorch evaluates the likelihood and its
gradient in double precision on a graphics processor. A fit is accepted only when the
largest absolute gradient, on the preconditioned parameter scale, is below $10^{-6}$; this
gate applies to the point estimate and to every warm-started bootstrap replicate, and all
1,000 replicates met it. The grouped and expanded person-month likelihoods agree to
$10^{-12}$, and fits on a central processor and a graphics processor give coefficients and
standardised risks that agree to $10^{-9}$.

Uncertainty for both surfaces uses an uncapped country-cluster bootstrap with 1,000
resamples. In each replicate the 77 countries are drawn with replacement; a drawn country
contributes all of its surveys and births, with survey weights multiplied by the number of
times it was drawn; the model is refitted from a warm start and the attributable fractions
recomputed. Intervals are the 2$\cdot$5th and 97$\cdot$5th percentiles of the successful
replicates (percentile method, not bias-corrected and accelerated). For the contemporary
estimand the re-standardisation weights are recomputed inside each replicate. Earlier drafts
held the fitted surface fixed for that estimand, which omitted coefficient uncertainty;
eTable~\ref{tab:s_extensions} shows both, and the refitted intervals are the ones reported. Adjusted odds ratios use a
country-clustered robust (sandwich) variance estimator.

Country and regional fractions come from the same survival surface as the pooled
estimate, so every attributable fraction in the main displays shares one estimand. A
country's fraction is $1 - \bar r^{\,\mathrm{cf}}_c / \bar r_c$, the survey-weighted means
taken over that country's own births at its own observed exposures; a region pools its
countries in the same way, and the birth-weighted pool of all 77 countries is the pooled
2000--2024 fraction. Country values are not re-standardised to 2018--2024 exposures, as the
pooled policy figure is, because 34 of the 77 countries have no births in 2018--2024 and so
no contemporary exposure profile to standardise to. Their intervals come from the refitting
bootstrap above, with the same draws: in each replicate every drawn country is re-scored on
its own births with its own weights, and a country is scored only in replicates that drew
it, because its survey fixed effects are not identified otherwise (about 63\% of
replicates). They therefore describe uncertainty in the pooled surface evaluated at that
country's exposure profile, not an independent national estimate. The exact-binary
country fractions, which earlier drafts reported, are the sensitivity analysis.

The concentration index uses a survey-weighted grouped (midpoint) fractional rank of the
wealth quintile, computed on the pooled complete-wealth cohort. Each survey defines its own
quintiles, so the rank is a household's relative position within its own survey, not a
comparison of wealth across countries. The decomposition's weighted linear probability model
includes the determinants other than wealth plus survey decade (2000--2009, 2010--2019,
2020--2024), reported as ``Decade trend''. Its shares are a descriptive accounting on that
model, not causal pathways, and a negative share marks a determinant that attenuates the
gradient.

\subsection{Measurement timing of the covariate set}\label{emeth:timing}

Nine covariates enter the primary model and the counterfactuals. Five are fixed at
or before the index birth (child sex, multiple birth, birth order, preceding
interval, and maternal age at birth, the last reconstructed from century-month
codes). Four (maternal education, current marital status, household wealth
quintile, and urban residence) are recorded at the survey interview, because DHS
and MICS do not capture their value at each earlier birth, and are used as proxies
for the characteristic at the birth. We describe the covariate set as
\emph{baseline} rather than pre-birth for this reason, and eTable~\ref{tab:s_provenance}
gives each variable's source, timing, harmonisation rule, and missingness by
programme.

\subsection{Estimand definition and causal interpretation}\label{emeth:estimand}

The reported counterfactuals are \emph{covariate-replacement} estimands: the fitted
surface is evaluated with one covariate distribution replaced and the remaining
covariates held at their observed joint distribution. They are conditional,
model-based standardised contrasts under a measured-confounding assumption: what
the fitted surface implies if a specified covariate distribution were shifted, and
not estimates of what a programme launched today would deliver.

For maternal education the contrast is \emph{controlled}, not total. Education is
upstream of several variables carried in the same model (household wealth,
fertility timing, parity, marital status, and urban residence), so holding those
fixed blocks part of the pathway through which schooling plausibly acts. We
therefore report the wealth-adjusted and the wealth-unadjusted fraction as two
distinct conditional quantities rather than as bounds on a total effect, which they
are not: removing one mediator does not bracket a total effect while other mediators
and exposure--outcome confounders remain adjusted. Neither figure should be read as
the mortality that universal secondary schooling would itself prevent, and the
education shift acts on the births of a subsequent generation rather than within a
programme year.

\begin{figure}[!htbp]
\centering
\includegraphics[width=0.95\textwidth]{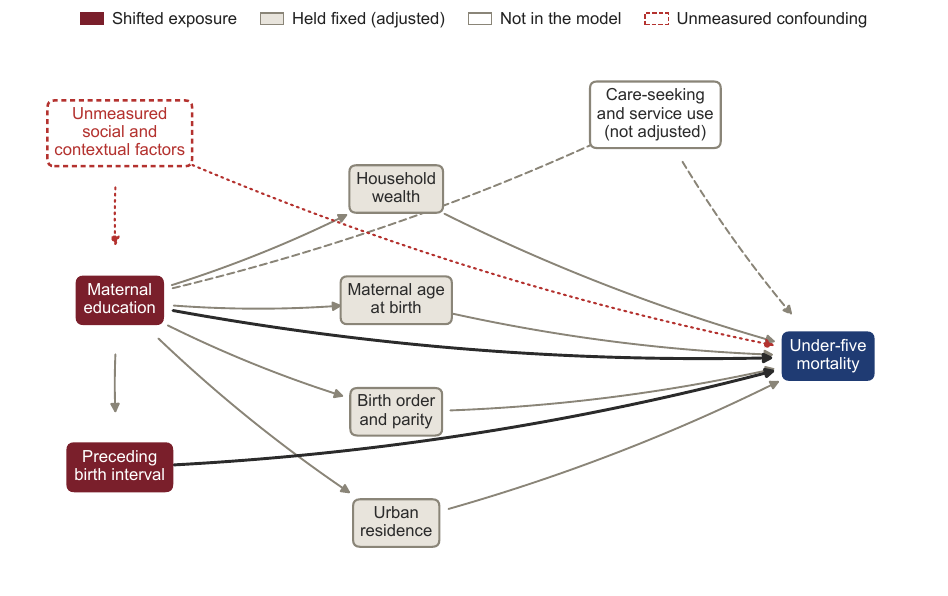}
\caption{Assumed causal structure for the two counterfactual estimands. Maternal education and the preceding birth interval are the shifted exposures. Household wealth, maternal age at birth, birth order, and urban residence are held fixed by the adjustment set, so the education fraction is a controlled contrast that blocks the pathways running through them, not a total effect; the wealth-unadjusted fraction opens one such pathway but leaves the others closed, which is why the two values are reported as distinct conditional estimands rather than as bounds. Care-seeking and service use are deliberately excluded from the model because they sit close to the outcome and are measured only for recent births. Identification additionally requires no unmeasured common cause of schooling and child survival, which the dashed red paths deny; the E-values in eTable~\ref{tab:s_evalues} quantify how strong such a factor would need to be. Data from 215 Demographic and Health Surveys and UNICEF Multiple Indicator Cluster Surveys, 79 low-income and middle-income countries, 2000--2024.}\label{fig:ef_dag}
\end{figure}

For birth spacing the intervention is better defined but still not a schedule a
programme could implement directly: lengthening an interval in reality would also
move the index child's birth date, the mother's age at that birth, the calendar
period, and subsequent fertility. Holding those fixed makes the estimate a
standardised risk under an interval-category replacement. Realistic postpartum
uptake will therefore achieve less than the modelled shift.

eFigure~\ref{fig:ef_dag} gives a directed acyclic graph setting out these
relationships and the assumptions each estimand requires.

\subsection{The conventional pooled comparator}\label{emeth:decomposition}

The bridging sequence that produces the main-text estimand-shift figure starts from
a surface reproducing common multi-country practice: a whole-population rather
than policy-eligible counterfactual shift, the legacy (imputed, not exact) follow-up
definition, collapsed rather than explicit missing-exposure categories, unweighted
analysis, and country-clustered standard errors without a country or survey
adjustment term. It then reintroduces one correction at a time until it matches the
primary specification (eTable~\ref{tab:s_waterfall} tabulates every step). Each
surface is refitted independently at full data; the sequence attributes a
point-estimate gap to specific modelling choices and carries no resampling
uncertainty of its own.

\clearpage
\section{Extended Tables}

{\scriptsize
\setlength{\tabcolsep}{3pt}
\begin{longtable}{lrrrrrr}
\caption{Survey inventory and exact-cohort contribution by country-survey. Data from 215 Demographic and Health Surveys and UNICEF Multiple Indicator Cluster Surveys, 79 low-income and middle-income countries, 2000--2024.}\label{tab:s_inventory}\\
\toprule
\textbf{Survey} & \textbf{Country} & \textbf{Region} & \textbf{Year} & \textbf{Births} & \textbf{Deaths} & \textbf{U5M/1000} \\
\midrule
\endfirsthead
\multicolumn{7}{l}{\textit{Table~\ref*{tab:s_inventory} (continued)}}\\
\toprule
\textbf{Survey} & \textbf{Country} & \textbf{Region} & \textbf{Year} & \textbf{Births} & \textbf{Deaths} & \textbf{U5M/1000} \\
\midrule
\endhead
\midrule
\multicolumn{7}{r}{\textit{Continued on next page}}\\
\endfoot
\bottomrule
\endlastfoot
ALBR51DT & Albania & ECA & 2009 & 11150 & 470 & 37·6 \\
ALBR71DT & Albania & ECA & 2017 & 13382 & 167 & 11·6 \\
AMBR42DT & Armenia & ECA & 2000 & 9560 & 596 & 61·2 \\
AMBR54DT & Armenia & ECA & 2005 & 8867 & 445 & 52·0 \\
AMBR61DT & Armenia & ECA & 2010 & 6951 & 261 & 37·7 \\
AMBR72DT & Armenia & ECA & 2016 & 7061 & 151 & 19·1 \\
AZBR52DT & Azerbaijan & ECA & 2006 & 11268 & 892 & 78·8 \\
KYBR61DT & Kyrgyz Republic & ECA & 2012 & 11817 & 531 & 45·1 \\
MBBR53DT & Moldova & ECA & 2005 & 8351 & 313 & 38·7 \\
TJBR61DT & Tajikistan & ECA & 2012 & 14925 & 1068 & 75·5 \\
TJBR72DT & Tajikistan & ECA & 2017 & 15841 & 785 & 54·1 \\
TJBR81DT & Tajikistan & ECA & 2023 & 15326 & 445 & 29·5 \\
UABR51DT & Ukraine & ECA & 2007 & 6786 & 149 & 21·9 \\
Uzbekistan MICS6 Datasets.zip & Uzbekistan & ECA & 2022 & 6807 & 280 & 42·6 \\
BOBR41DT & Bolivia & LAC & 2003 & 34668 & 4632 & 135·8 \\
BOBR51DT & Bolivia & LAC & 2008 & 31750 & 3576 & 117·5 \\
COBR41DT & Colombia & LAC & 2000 & 16597 & 733 & 44·4 \\
COBR53DT & Colombia & LAC & 2005 & 56657 & 2314 & 38·0 \\
COBR61DT & Colombia & LAC & 2010 & 73643 & 2496 & 31·1 \\
COBR72DT & Colombia & LAC & 2015 & 50946 & 1464 & 25·0 \\
DRBR4BDT & Dominican Republic & LAC & 2002 & 42305 & 2786 & 63·2 \\
DRBR52DT & Dominican Republic & LAC & 2007 & 46888 & 2451 & 50·8 \\
DRBR61DT & Dominican Republic & LAC & 2013 & 14453 & 727 & 48·4 \\
GUBR71DT & Guatemala & LAC & 2015 & 42958 & 2378 & 55·6 \\
GYBR5IDT & Guyana & LAC & 2009 & 8751 & 427 & 47·1 \\
HNBR52DT & Honduras & LAC & 2006 & 39293 & 2361 & 56·4 \\
HNBR62DT & Honduras & LAC & 2012 & 38375 & 1694 & 41·5 \\
HTBR42DT & Haiti & LAC & 2000 & 19752 & 3287 & 171·6 \\
HTBR52DT & Haiti & LAC & 2006 & 18815 & 2443 & 137·4 \\
HTBR61DT & Haiti & LAC & 2012 & 21766 & 2451 & 116·9 \\
HTBR71DT & Haiti & LAC & 2017 & 21337 & 2014 & 94·2 \\
NCBR41DT & Nicaragua & LAC & 2001 & 27171 & 2135 & 78·1 \\
PEBR41DT & Peru & LAC & 2000 & 51756 & 5471 & 95·8 \\
PEBR5ADT & Peru & LAC & 2008 & 72031 & 5682 & 69·8 \\
PEBR5IDT & Peru & LAC & 2009 & 39795 & 2657 & 58·7 \\
PEBR61DT & Peru & LAC & 2010 & 37499 & 2456 & 60·1 \\
PEBR6ADT & Peru & LAC & 2011 & 37048 & 2387 & 55·9 \\
PEBR6IDT & Peru & LAC & 2012 & 37641 & 2221 & 52·8 \\
Algeria MICS6 Datasets.zip & Algeria & MENA & 2019 & 38960 & 924 & 23·2 \\
EGBR42DT & Egypt & MENA & 2000 & 43313 & 5356 & 124·1 \\
EGBR4ADT & Egypt & MENA & 2003 & 23637 & 2522 & 97·6 \\
EGBR51DT & Egypt & MENA & 2005 & 47604 & 4699 & 92·1 \\
EGBR5ADT & Egypt & MENA & 2008 & 37747 & 2527 & 62·2 \\
EGBR61DT & Egypt & MENA & 2014 & 43418 & 2101 & 48·9 \\
JOBR42DT & Jordan & MENA & 2002 & 19223 & 838 & 39·3 \\
JOBR51DT & Jordan & MENA & 2007 & 33034 & 1045 & 27·7 \\
JOBR61DT & Jordan & MENA & 2009 & 28549 & 1053 & 34·6 \\
JOBR6CDT & Jordan & MENA & 2012 & 31915 & 997 & 30·0 \\
JOBR74DT & Jordan & MENA & 2017 & 36459 & 668 & 18·0 \\
JOBR81DT & Jordan & MENA & 2023 & 33941 & 431 & 13·4 \\
MABR43DT & Morocco & MENA & 2003 & 26314 & 2507 & 92·7 \\
State of Palestine 2014 MICS\_Datasets.zip & State of Palestine & MENA & 2014 & 23948 & 663 & 27·6 \\
State of Palestine MICS6 SPSS Datasets.zip & State of Palestine & MENA & 2020 & 19116 & 451 & 24·4 \\
Tunisia MICS6 Datasets.zip & Tunisia & MENA & 2018 & 10630 & 187 & 17·6 \\
Tunisia MICS6 2023 Datasets.zip & Tunisia & MENA & 2023 & 7495 & 134 & 16·5 \\
YEBR61DT & Yemen & MENA & 2013 & 48509 & 4149 & 87·7 \\
AOBR71DT & Angola & SSA & 2015 & 27759 & 3409 & 136·2 \\
AOBR81DT & Angola & SSA & 2023 & 26414 & 1590 & 63·8 \\
BFBR43DT & Burkina Faso & SSA & 2003 & 30875 & 6209 & 204·9 \\
BFBR62DT & Burkina Faso & SSA & 2010 & 41133 & 7293 & 177·5 \\
BFBR81DT & Burkina Faso & SSA & 2021 & 36503 & 3342 & 89·4 \\
BJBR41DT & Benin & SSA & 2001 & 14049 & 2640 & 188·3 \\
BJBR51DT & Benin & SSA & 2006 & 41157 & 6614 & 159·3 \\
BJBR61DT & Benin & SSA & 2012 & 33744 & 2985 & 85·9 \\
BJBR71DT & Benin & SSA & 2017 & 32360 & 3845 & 117·7 \\
BUBR61DT & Burundi & SSA & 2010 & 16778 & 2787 & 175·9 \\
BUBR71DT & Burundi & SSA & 2016 & 32318 & 3748 & 124·5 \\
Central African Republic MICS6 Datasets.zip & Central African Republic & SSA & 2019 & 17688 & 1915 & 112·9 \\
CDBR51DT & DR Congo & SSA & 2007 & 20554 & 3471 & 162·7 \\
CDBR61DT & DR Congo & SSA & 2013 & 40560 & 5723 & 139·7 \\
CDBR81DT & DR Congo & SSA & 2023 & 56840 & 5081 & 83·4 \\
CGBR51DT & Congo & SSA & 2005 & 11852 & 1293 & 114·2 \\
CGBR61DT & Congo & SSA & 2011 & 22619 & 2444 & 96·9 \\
CIBR62DT & Cote d'Ivoire & SSA & 2012 & 20435 & 2896 & 130·3 \\
CIBR81DT & Cote d'Ivoire & SSA & 2021 & 29408 & 3107 & 94·5 \\
CMBR44DT & Cameroon & SSA & 2004 & 21330 & 3079 & 148·0 \\
CMBR61DT & Cameroon & SSA & 2011 & 30580 & 4096 & 138·1 \\
CMBR71DT & Cameroon & SSA & 2018 & 24299 & 2538 & 107·2 \\
ETBR41DT & Ethiopia & SSA & 2000 & 33301 & 7218 & 217·4 \\
ETBR51DT & Ethiopia & SSA & 2005 & 30020 & 4991 & 167·5 \\
ETBR61DT & Ethiopia & SSA & 2011 & 33886 & 5639 & 162·6 \\
ETBR71DT & Ethiopia & SSA & 2016 & 30821 & 3732 & 118·4 \\
ETBR81DT & Ethiopia & SSA & 2019 & 17288 & 1816 & 105·4 \\
GABR41DT & Gabon & SSA & 2000 & 12473 & 1232 & 100·2 \\
GABR61DT & Gabon & SSA & 2012 & 17042 & 1229 & 65·8 \\
GABR71DT & Gabon & SSA & 2021 & 16894 & 800 & 44·6 \\
GHBR4BDT & Ghana & SSA & 2003 & 11242 & 1499 & 122·1 \\
GHBR5ADT & Ghana & SSA & 2008 & 8896 & 1062 & 112·3 \\
GHBR72DT & Ghana & SSA & 2014 & 17234 & 1723 & 92·4 \\
GHBR8CDT & Ghana & SSA & 2022 & 25373 & 1691 & 62·8 \\
GMBR61DT & Gambia & SSA & 2013 & 18513 & 1626 & 84·7 \\
GMBR81DT & Gambia & SSA & 2020 & 23349 & 2008 & 81·3 \\
GNBR52DT & Guinea & SSA & 2005 & 20751 & 4696 & 229·0 \\
GNBR62DT & Guinea & SSA & 2012 & 20644 & 3409 & 163·8 \\
GNBR71DT & Guinea & SSA & 2018 & 20988 & 2517 & 118·5 \\
Guinea Bissau\_MICS5\_Datasets.zip & Guinea-Bissau & SSA & 2014 & 19928 & 2743 & 137·2 \\
Guinea Bissau MICS6 Datasets.zip & Guinea-Bissau & SSA & 2019 & 18670 & 1630 & 83·8 \\
KMBR61DT & Comoros & SSA & 2012 & 8347 & 455 & 55·6 \\
LBBR51DT & Liberia & SSA & 2007 & 16324 & 3213 & 207·9 \\
LBBR6ADT & Liberia & SSA & 2013 & 23198 & 4385 & 181·4 \\
LBBR7ADT & Liberia & SSA & 2019 & 19100 & 2867 & 143·4 \\
LSBR41DT & Lesotho & SSA & 2004 & 11011 & 1053 & 92·3 \\
LSBR61DT & Lesotho & SSA & 2009 & 10430 & 864 & 80·8 \\
LSBR71DT & Lesotho & SSA & 2014 & 8572 & 761 & 92·1 \\
LSBR81DT & Lesotho & SSA & 2024 & 7934 & 560 & 72·5 \\
MDBR42DT & Madagascar & SSA & 2004 & 15384 & 1742 & 128·7 \\
MDBR51DT & Madagascar & SSA & 2009 & 36016 & 3869 & 108·8 \\
MDBR81DT & Madagascar & SSA & 2021 & 35321 & 2748 & 78·3 \\
MLBR41DT & Mali & SSA & 2001 & 35310 & 9479 & 266·8 \\
MLBR53DT & Mali & SSA & 2006 & 37902 & 9095 & 250·7 \\
MLBR6ADT & Mali & SSA & 2012 & 23477 & 2909 & 124·1 \\
MLBR7ADT & Mali & SSA & 2018 & 23496 & 3238 & 143·9 \\
MLBR8ADT & Mali & SSA & 2024 & 37900 & 4707 & 135·5 \\
MRBR71DT & Mauritania & SSA & 2020 & 28284 & 1618 & 55·2 \\
MWBR41DT & Malawi & SSA & 2000 & 28494 & 6523 & 238·7 \\
MWBR4EDT & Malawi & SSA & 2004 & 24968 & 4923 & 194·2 \\
MWBR61DT & Malawi & SSA & 2010 & 52334 & 8793 & 173·6 \\
MWBR7ADT & Malawi & SSA & 2015 & 50926 & 5601 & 115·1 \\
MWBR81DT & Malawi & SSA & 2024 & 39267 & 2740 & 74·3 \\
NGBR4BDT & Nigeria & SSA & 2003 & 17009 & 3737 & 232·7 \\
NGBR53DT & Nigeria & SSA & 2008 & 76155 & 14915 & 193·3 \\
NGBR6ADT & Nigeria & SSA & 2013 & 87904 & 15639 & 178·4 \\
NGBR7BDT & Nigeria & SSA & 2018 & 93804 & 12841 & 141·2 \\
NGBR8BDT & Nigeria & SSA & 2024 & 77003 & 7833 & 108·6 \\
NIBR51DT & Niger & SSA & 2006 & 25185 & 5584 & 262·6 \\
NIBR61DT & Niger & SSA & 2012 & 31625 & 6022 & 212·3 \\
NMBR41DT & Namibia & SSA & 2000 & 10957 & 753 & 65·8 \\
NMBR51DT & Namibia & SSA & 2007 & 14354 & 1016 & 70·3 \\
NMBR61DT & Namibia & SSA & 2013 & 13044 & 770 & 61·6 \\
RWBR41DT & Rwanda & SSA & 2000 & 19680 & 3635 & 186·1 \\
RWBR53DT & Rwanda & SSA & 2005 & 21423 & 3990 & 190·0 \\
RWBR5ADT & Rwanda & SSA & 2008 & 12932 & 1959 & 157·9 \\
RWBR61DT & Rwanda & SSA & 2010 & 23637 & 3648 & 156·5 \\
RWBR70DT & Rwanda & SSA & 2015 & 22202 & 2867 & 132·6 \\
RWBR81DT & Rwanda & SSA & 2020 & 22787 & 2094 & 93·5 \\
Sudan\_MICS5\_Datasets.zip & Sudan & SSA & 2014 & 37551 & 3433 & 83·4 \\
SLBR51DT & Sierra Leone & SSA & 2008 & 15505 & 3061 & 205·1 \\
SLBR61DT & Sierra Leone & SSA & 2013 & 35454 & 7548 & 217·2 \\
SLBR7ADT & Sierra Leone & SSA & 2019 & 30702 & 4578 & 154·2 \\
SNBR4ADT & Senegal & SSA & 2005 & 28948 & 4512 & 150·1 \\
SNBR61DT & Senegal & SSA & 2011 & 30173 & 3945 & 119·0 \\
SNBR6DDT & Senegal & SSA & 2013 & 15701 & 1833 & 104·9 \\
SNBR7ADT & Senegal & SSA & 2015 & 16315 & 1885 & 101·7 \\
SNBR7ZDT & Senegal & SSA & 2017 & 30879 & 2950 & 86·9 \\
SNBR81DT & Senegal & SSA & 2018 & 17246 & 1538 & 81·4 \\
SNBR8BDT & Senegal & SSA & 2019 & 15492 & 1302 & 77·2 \\
SNBR8SDT & Senegal & SSA & 2023 & 29066 & 1857 & 55·8 \\
STBR51DT & Sao Tome and Principe & SSA & 2008 & 5689 & 492 & 89·5 \\
SZBR51DT & Eswatini & SSA & 2006 & 8598 & 700 & 78·8 \\
TDBR41DT & Chad & SSA & 2004 & 15813 & 3110 & 211·2 \\
TDBR71DT & Chad & SSA & 2015 & 50366 & 7499 & 163·4 \\
TGBR61DT & Togo & SSA & 2014 & 19285 & 2340 & 112·9 \\
TZBR4IDT & Tanzania & SSA & 2004 & 21993 & 3331 & 155·0 \\
TZBR63DT & Tanzania & SSA & 2010 & 21754 & 2728 & 131·0 \\
TZBR7BDT & Tanzania & SSA & 2015 & 27025 & 2865 & 110·3 \\
TZBR82DT & Tanzania & SSA & 2022 & 29686 & 2080 & 70·6 \\
UGBR41DT & Uganda & SSA & 2001 & 16295 & 2675 & 169·8 \\
UGBR52DT & Uganda & SSA & 2006 & 21721 & 3772 & 171·0 \\
UGBR61DT & Uganda & SSA & 2011 & 20730 & 2864 & 139·2 \\
UGBR7BDT & Uganda & SSA & 2016 & 42464 & 4898 & 113·1 \\
ZABR71DT & South Africa & SSA & 2016 & 10621 & 621 & 54·5 \\
ZMBR42DT & Zambia & SSA & 2002 & 16928 & 2812 & 162·7 \\
ZMBR51DT & Zambia & SSA & 2007 & 14965 & 2269 & 154·0 \\
ZMBR61DT & Zambia & SSA & 2013 & 35750 & 4326 & 119·3 \\
ZMBR71DT & Zambia & SSA & 2018 & 28575 & 2642 & 91·3 \\
ZMBR81DT & Zambia & SSA & 2024 & 26998 & 1724 & 63·7 \\
ZWBR52DT & Zimbabwe & SSA & 2005 & 14242 & 901 & 61·3 \\
ZWBR62DT & Zimbabwe & SSA & 2010 & 13716 & 863 & 66·0 \\
ZWBR72DT & Zimbabwe & SSA & 2015 & 14713 & 1136 & 82·3 \\
AFBR71DT & Afghanistan & SSEA & 2015 & 92997 & 7802 & 87·4 \\
BDBR41DT & Bangladesh & SSEA & 2000 & 25093 & 3980 & 161·7 \\
BDBR4JDT & Bangladesh & SSEA & 2004 & 26697 & 3771 & 143·4 \\
BDBR51DT & Bangladesh & SSEA & 2007 & 24377 & 3065 & 127·1 \\
BDBR61DT & Bangladesh & SSEA & 2011 & 37091 & 3894 & 106·7 \\
BDBR72DT & Bangladesh & SSEA & 2014 & 35886 & 3309 & 91·8 \\
BDBR7RDT & Bangladesh & SSEA & 2017 & 39144 & 3269 & 83·3 \\
BDBR81DT & Bangladesh & SSEA & 2022 & 51603 & 3297 & 62·8 \\
IABR52DT & India & SSEA & 2006 & 205227 & 20192 & 115·2 \\
IABR74DT & India & SSEA & 2015 & 1055990 & 70454 & 65·3 \\
IABR7EDT & India & SSEA & 2019 & 1043217 & 55624 & 54·9 \\
IDBR42DT & Indonesia & SSEA & 2002 & 63585 & 5543 & 89·9 \\
IDBR51DT & Indonesia & SSEA & 2007 & 66081 & 5552 & 82·4 \\
IDBR63DT & Indonesia & SSEA & 2012 & 65629 & 4846 & 69·4 \\
IDBR71DT & Indonesia & SSEA & 2017 & 68417 & 4061 & 54·5 \\
KHBR42DT & Cambodia & SSEA & 2000 & 32156 & 4345 & 130·2 \\
KHBR51DT & Cambodia & SSEA & 2005 & 32167 & 4244 & 125·2 \\
KHBR61DT & Cambodia & SSEA & 2010 & 29279 & 3062 & 102·5 \\
KHBR73DT & Cambodia & SSEA & 2014 & 26125 & 2188 & 85·5 \\
KHBR82DT & Cambodia & SSEA & 2021 & 26318 & 1210 & 39·7 \\
Kiribati MICS6 Datasets.zip & Kiribati & SSEA & 2019 & 6225 & 320 & 49·3 \\
Lao PDR MICS6 SPSS Datasets.zip & Lao PDR & SSEA & 2017 & 42661 & 3585 & 82·3 \\
Lao PDR MICS6 2023 Datasets.zip & Lao PDR & SSEA & 2023 & 31683 & 1376 & 40·4 \\
MMBR71DT & Myanmar & SSEA & 2016 & 18174 & 1934 & 107·0 \\
Mongolia\_MICS5\_Datasets.zip & Mongolia & SSEA & 2013 & 18562 & 1197 & 63·3 \\
Mongolia MICS 2018 SPSS Datasets.zip & Mongolia & SSEA & 2018 & 17096 & 857 & 41·8 \\
MVBR52DT & Maldives & SSEA & 2009 & 16319 & 1123 & 61·4 \\
MVBR71DT & Maldives & SSEA & 2017 & 10837 & 371 & 30·6 \\
NPBR41DT & Nepal & SSEA & 2000 & 22024 & 3641 & 160·8 \\
NPBR51DT & Nepal & SSEA & 2006 & 20611 & 2704 & 130·2 \\
NPBR61DT & Nepal & SSEA & 2010 & 21309 & 2190 & 97·7 \\
NPBR7HDT & Nepal & SSEA & 2016 & 21034 & 1753 & 80·0 \\
NPBR82DT & Nepal & SSEA & 2021 & 22287 & 1514 & 61·8 \\
PGBR71DT & Papua New Guinea & SSEA & 2017 & 25111 & 1279 & 57·6 \\
PHBR41DT & Philippines & SSEA & 2003 & 23298 & 1329 & 55·6 \\
PHBR52DT & Philippines & SSEA & 2008 & 21946 & 1144 & 48·8 \\
PHBR61DT & Philippines & SSEA & 2013 & 24464 & 967 & 37·7 \\
PHBR71DT & Philippines & SSEA & 2017 & 36778 & 1198 & 29·5 \\
PHBR82DT & Philippines & SSEA & 2022 & 37243 & 1010 & 25·3 \\
PKBR53DT & Pakistan & SSEA & 2006 & 29872 & 3081 & 105·4 \\
PKBR61DT & Pakistan & SSEA & 2012 & 38475 & 3915 & 112·0 \\
PKBR71DT & Pakistan & SSEA & 2018 & 31049 & 2301 & 85·7 \\
TLBR61DT & Timor-Leste & SSEA & 2009 & 26192 & 3147 & 117·5 \\
TLBR71DT & Timor-Leste & SSEA & 2016 & 21502 & 1064 & 52·2 \\
VNBR41DT & Vietnam & SSEA & 2002 & 12172 & 635 & 52·3 \\
Vanuatu MICS6 Datasets.zip & Vanuatu & SSEA & 2023 & 5553 & 58 & 11·3 \\
\end{longtable}
}

{\scriptsize
\setlength{\tabcolsep}{2pt}
\begin{longtable}{L{2.2cm}R{1.15cm}R{1.15cm}R{1.15cm}R{1.15cm}R{1.15cm}R{1.15cm}R{1.15cm}R{1.15cm}R{1.15cm}R{1.15cm}}
\caption{Baseline characteristics of the exact $\geq$60-month follow-up cohort, by study geographic region. Data from 215 Demographic and Health Surveys and UNICEF Multiple Indicator Cluster Surveys, 79 low-income and middle-income countries, 2000--2024.}\label{tab:s_characteristics}\\
\toprule
\textbf{Region} & \textbf{Births} & \textbf{U5M/1000} & \textbf{Male (\%)} & \textbf{Multiple (\%)} & \textbf{Birth order} & \textbf{Interval (mo)} & \textbf{Mother age} & \textbf{No educ. (\%)} & \textbf{Urban (\%)} & \textbf{Married (\%)} \\
\midrule
\endfirsthead
\multicolumn{11}{l}{\textit{Table~\ref*{tab:s_characteristics} (continued)}}\\
\toprule
\textbf{Region} & \textbf{Births} & \textbf{U5M/1000} & \textbf{Male (\%)} & \textbf{Multiple (\%)} & \textbf{Birth order} & \textbf{Interval (mo)} & \textbf{Mother age} & \textbf{No educ. (\%)} & \textbf{Urban (\%)} & \textbf{Married (\%)} \\
\midrule
\endhead
\midrule
\multicolumn{11}{r}{\textit{Continued on next page}}\\
\endfoot
\bottomrule
\endlastfoot
ECA & 148092 & 44·8 & 52·1 & 1·8 & 2·06 & 36·4 & 24·4 & 0·7 & 40·8 & 91·9 \\
LAC & 881895 & 66·4 & 51·0 & 1·6 & 2·62 & 37·3 & 23·6 & 13·9 & 57·8 & 80·8 \\
MENA & 553812 & 54·6 & 51·6 & 2·8 & 2·78 & 31·5 & 25·2 & 24·6 & 59·2 & 93·7 \\
SSA & 2951223 & 135·3 & 51·0 & 3·1 & 3·08 & 34·0 & 24·1 & 49·9 & 29·7 & 85·8 \\
SSEA & 3649556 & 71·3 & 52·3 & 1·4 & 2·36 & 34·6 & 23·5 & 42·6 & 30·4 & 93·2 \\
All & 8184578 & 92·2 & 51·6 & 2·1 & 2·67 & 34·4 & 23·9 & 40·2 & 35·2 & 89·2 \\
\end{longtable}
}

{\scriptsize
\setlength{\tabcolsep}{3pt}
\begin{longtable}{lrrrr}
\caption{Under-5 mortality by study geographic region and survey decade, exact cohort. Latin America and the Caribbean contributed no surveys to 2020--2024. Intervals are country-cluster percentile bootstraps (500 resamples) over the countries surveyed in each period, so they reflect which countries happened to be surveyed as well as sampling within them; this is why they are wide and can be asymmetric. Data from 215 Demographic and Health Surveys and UNICEF Multiple Indicator Cluster Surveys, 79 low-income and middle-income countries, 2000--2024.}\label{tab:s_trends}\\
\toprule
\textbf{Region} & \textbf{Decade} & \textbf{Births} & \textbf{Deaths} & \textbf{U5M/1000} \\
\midrule
\endfirsthead
\multicolumn{5}{l}{\textit{Table~\ref*{tab:s_trends} (continued)}}\\
\toprule
\textbf{Region} & \textbf{Decade} & \textbf{Births} & \textbf{Deaths} & \textbf{U5M/1000} \\
\midrule
\endhead
\midrule
\multicolumn{5}{r}{\textit{Continued on next page}}\\
\endfoot
\bottomrule
\endlastfoot
ECA & 2000-2009 & 55982 & 2865 & 50·4 \\
ECA & 2010-2019 & 69977 & 2963 & 43·8 \\
ECA & 2020-2024 & 22133 & 725 & 33·5 \\
LAC & 2000-2009 & 506229 & 40955 & 77·9 \\
LAC & 2010-2019 & 375666 & 20288 & 50·9 \\
MENA & 2000-2009 & 259421 & 20547 & 75·2 \\
MENA & 2010-2019 & 233839 & 9689 & 41·6 \\
MENA & 2020-2024 & 60552 & 1016 & 17·2 \\
SSA & 2000-2009 & 850731 & 147989 & 176·8 \\
SSA & 2010-2019 & 1551465 & 202333 & 131·1 \\
SSA & 2020-2024 & 549027 & 45580 & 83·1 \\
SSEA & 2000-2009 & 647817 & 67496 & 108·7 \\
SSEA & 2010-2019 & 2827052 & 181440 & 64·2 \\
SSEA & 2020-2024 & 174687 & 8465 & 45·5 \\
All & 2000-2009 & 2320180 & 279852 & 121·7 \\
All & 2010-2019 & 5057999 & 416713 & 82·4 \\
All & 2020-2024 & 806399 & 55786 & 68·6 \\
\end{longtable}
}

{\scriptsize
\setlength{\tabcolsep}{3pt}
\begin{longtable}{lrrrr}
\caption{Adjusted odds ratios for all model terms, pooled primary surface, with country-clustered 95\% confidence intervals. Data from 215 Demographic and Health Surveys and UNICEF Multiple Indicator Cluster Surveys, 79 low-income and middle-income countries, 2000--2024.}\label{tab:s_aor_full}\\
\toprule
\textbf{Model term} & \textbf{aOR} & \textbf{95\% CI lower} & \textbf{95\% CI upper} & \textbf{Coefficient} \\
\midrule
\endfirsthead
\multicolumn{5}{l}{\textit{Table~\ref*{tab:s_aor_full} (continued)}}\\
\toprule
\textbf{Model term} & \textbf{aOR} & \textbf{95\% CI lower} & \textbf{95\% CI upper} & \textbf{Coefficient} \\
\midrule
\endhead
\midrule
\multicolumn{5}{r}{\textit{Continued on next page}}\\
\endfoot
\bottomrule
\endlastfoot
sex\_cat\_Male & 1·136 & 1·098 & 1·175 & 0·1273 \\
sex\_cat\_Missing & 0·988 & 0·194 & 5·042 & -0·0122 \\
birth\_type\_Multiple & 4·453 & 3·8 & 5·219 & 1·4936 \\
bo\_cat\_2nd-3rd & 0·803 & 0·743 & 0·868 & -0·2197 \\
bo\_cat\_4th-5th & 0·927 & 0·876 & 0·98 & -0·0759 \\
bo\_cat\_6th+ & 1·076 & 0·997 & 1·161 & 0·0735 \\
bi\_model\_cat\_$<$24 mo & 1·86 & 1·758 & 1·969 & 0·6208 \\
bi\_model\_cat\_48+ mo & 0·634 & 0·596 & 0·675 & -0·4552 \\
bi\_model\_cat\_Missing non-first & 1·816 & 1·726 & 1·911 & 0·5965 \\
ma\_cat\_$<$20 & 1·354 & 1·329 & 1·378 & 0·3027 \\
ma\_cat\_35+ & 1·043 & 1·01 & 1·078 & 0·0425 \\
ma\_cat\_Missing & 2·018 & 1·709 & 2·383 & 0·7022 \\
edu\_cat\_Primary & 0·869 & 0·835 & 0·903 & -0·1408 \\
edu\_cat\_Secondary & 0·673 & 0·652 & 0·695 & -0·3955 \\
edu\_cat\_Higher & 0·518 & 0·483 & 0·555 & -0·658 \\
edu\_cat\_Missing & 0·922 & 0·555 & 1·534 & -0·0807 \\
marital\_cat\_Married & 0·969 & 0·945 & 0·993 & -0·0318 \\
marital\_cat\_Missing & 0·959 & 0·202 & 4·544 & -0·042 \\
urban\_cat\_Urban & 0·947 & 0·922 & 0·973 & -0·0545 \\
urban\_cat\_Missing & 1·069 & 0·947 & 1·207 & 0·0667 \\
wq\_cat\_Q2 & 0·88 & 0·834 & 0·93 & -0·1273 \\
wq\_cat\_Q3 & 0·773 & 0·708 & 0·844 & -0·2578 \\
wq\_cat\_Q4 & 0·68 & 0·61 & 0·757 & -0·3862 \\
wq\_cat\_Q5 & 0·543 & 0·49 & 0·602 & -0·6103 \\
\end{longtable}
}

\begin{landscape}
{\tiny
\setlength{\tabcolsep}{2pt}
\begin{longtable}{L{1.5cm}L{3.3cm}R{1.15cm}R{1.35cm}R{1.35cm}R{1.35cm}R{1.35cm}R{1.35cm}R{1.35cm}R{1.3cm}R{1.5cm}}
\caption{Adjusted odds ratios refitted independently within each study geographic region. Cluster-robust intervals are anti-conservative where clusters are few, so the number of contributing country clusters is given for each region. Data from 215 Demographic and Health Surveys and UNICEF Multiple Indicator Cluster Surveys, 79 low-income and middle-income countries, 2000--2024.}\label{tab:s_aor_regional}\\
\toprule
\textbf{Region} & \textbf{Model term} & \textbf{aOR} & \textbf{95\% CI lower} & \textbf{95\% CI upper} & \textbf{CR1 CI lower} & \textbf{CR1 CI upper} & \textbf{Wild CI lower} & \textbf{Wild CI upper} & \textbf{Country clusters} & \textbf{Births} \\
\midrule
\endfirsthead
\multicolumn{11}{l}{\textit{Table~\ref*{tab:s_aor_regional} (continued)}}\\
\toprule
\textbf{Region} & \textbf{Model term} & \textbf{aOR} & \textbf{95\% CI lower} & \textbf{95\% CI upper} & \textbf{CR1 CI lower} & \textbf{CR1 CI upper} & \textbf{Wild CI lower} & \textbf{Wild CI upper} & \textbf{Country clusters} & \textbf{Births} \\
\midrule
\endhead
\midrule
\multicolumn{11}{r}{\textit{Continued on next page}}\\
\endfoot
\bottomrule
\endlastfoot
SSA & sex\_cat\_Male & 1·158 & 1·138 & 1·178 & 1·137 & 1·179 & 1·138 & 1·177 & 38 & 2763736 \\
SSA & sex\_cat\_Missing & 0·974 & 0·098 & 9·714 & 0·088 & 10·84 & 0·282 & 3·362 & 38 & 2763736 \\
SSA & birth\_type\_Multiple & 3·67 & 3·47 & 3·882 & 3·461 & 3·892 & 3·468 & 3·884 & 38 & 2763736 \\
SSA & bo\_cat\_2nd-3rd & 0·859 & 0·832 & 0·887 & 0·831 & 0·889 & 0·833 & 0·887 & 38 & 2763736 \\
SSA & bo\_cat\_4th-5th & 0·949 & 0·901 & 1·0 & 0·899 & 1·002 & 0·901 & 0·999 & 38 & 2763736 \\
SSA & bo\_cat\_6th+ & 1·11 & 1·017 & 1·211 & 1·013 & 1·216 & 1·02 & 1·207 & 38 & 2763736 \\
SSA & bi\_model\_cat\_$<$24 mo & 1·747 & 1·676 & 1·82 & 1·673 & 1·824 & 1·676 & 1·821 & 38 & 2763736 \\
SSA & bi\_model\_cat\_48+ mo & 0·622 & 0·582 & 0·664 & 0·58 & 0·666 & 0·582 & 0·664 & 38 & 2763736 \\
SSA & bi\_model\_cat\_Missing non-first & 1·711 & 1·626 & 1·8 & 1·623 & 1·805 & 1·627 & 1·8 & 38 & 2763736 \\
SSA & ma\_cat\_$<$20 & 1·357 & 1·325 & 1·39 & 1·324 & 1·391 & 1·326 & 1·389 & 38 & 2763736 \\
SSA & ma\_cat\_35+ & 1·003 & 0·975 & 1·032 & 0·973 & 1·033 & 0·974 & 1·032 & 38 & 2763736 \\
SSA & ma\_cat\_Missing & 2·553 & 1·709 & 3·814 & 1·677 & 3·888 & 1·727 & 3·774 & 38 & 2763736 \\
SSA & edu\_cat\_Primary & 0·868 & 0·803 & 0·939 & 0·8 & 0·943 & 0·809 & 0·932 & 38 & 2763736 \\
SSA & edu\_cat\_Secondary & 0·706 & 0·652 & 0·764 & 0·65 & 0·767 & 0·657 & 0·759 & 38 & 2763736 \\
SSA & edu\_cat\_Higher & 0·522 & 0·463 & 0·588 & 0·461 & 0·591 & 0·468 & 0·582 & 38 & 2763736 \\
SSA & edu\_cat\_Missing & 0·574 & 0·254 & 1·295 & 0·245 & 1·347 & 0·283 & 1·164 & 38 & 2763736 \\
SSA & marital\_cat\_Married & 0·944 & 0·909 & 0·981 & 0·907 & 0·983 & 0·913 & 0·977 & 38 & 2763736 \\
SSA & marital\_cat\_Missing & 0·821 & 0·144 & 4·67 & 0·133 & 5·073 & 0·278 & 2·425 & 38 & 2763736 \\
SSA & urban\_cat\_Urban & 0·924 & 0·884 & 0·967 & 0·882 & 0·969 & 0·883 & 0·967 & 38 & 2763736 \\
SSA & wq\_cat\_Q2 & 0·942 & 0·918 & 0·966 & 0·917 & 0·967 & 0·918 & 0·966 & 38 & 2763736 \\
SSA & wq\_cat\_Q3 & 0·846 & 0·792 & 0·904 & 0·789 & 0·906 & 0·796 & 0·898 & 38 & 2763736 \\
SSA & wq\_cat\_Q4 & 0·768 & 0·704 & 0·838 & 0·701 & 0·842 & 0·711 & 0·83 & 38 & 2763736 \\
SSA & wq\_cat\_Q5 & 0·611 & 0·569 & 0·656 & 0·567 & 0·658 & 0·57 & 0·654 & 38 & 2763736 \\
SSEA & sex\_cat\_Male & 1·1 & 1·048 & 1·154 & 1·041 & 1·161 & 1·059 & 1·142 & 16 & 3558111 \\
SSEA & sex\_cat\_Missing & 0·973 & 0·105 & 9·036 & 0·08 & 11·89 & 0·302 & 3·128 & 16 & 3558111 \\
SSEA & birth\_type\_Multiple & 6·294 & 5·634 & 7·032 & 5·558 & 7·129 & 5·658 & 7·003 & 16 & 3558111 \\
SSEA & bo\_cat\_2nd-3rd & 0·727 & 0·673 & 0·785 & 0·666 & 0·793 & 0·68 & 0·777 & 16 & 3558111 \\
SSEA & bo\_cat\_4th-5th & 0·88 & 0·811 & 0·953 & 0·803 & 0·963 & 0·816 & 0·948 & 16 & 3558111 \\
SSEA & bo\_cat\_6th+ & 1·076 & 0·972 & 1·191 & 0·96 & 1·206 & 0·977 & 1·185 & 16 & 3558111 \\
SSEA & bi\_model\_cat\_$<$24 mo & 2·025 & 1·943 & 2·11 & 1·933 & 2·12 & 1·949 & 2·104 & 16 & 3558111 \\
SSEA & bi\_model\_cat\_48+ mo & 0·62 & 0·549 & 0·7 & 0·541 & 0·711 & 0·558 & 0·689 & 16 & 3558111 \\
SSEA & bi\_model\_cat\_Missing non-first & 1·694 & 1·601 & 1·792 & 1·59 & 1·805 & 1·602 & 1·791 & 16 & 3558111 \\
SSEA & ma\_cat\_$<$20 & 1·334 & 1·303 & 1·367 & 1·299 & 1·371 & 1·303 & 1·366 & 16 & 3558111 \\
SSEA & ma\_cat\_35+ & 1·117 & 1·046 & 1·194 & 1·038 & 1·203 & 1·047 & 1·192 & 16 & 3558111 \\
SSEA & ma\_cat\_Missing & 1·781 & 1·581 & 2·007 & 1·558 & 2·037 & 1·601 & 1·982 & 16 & 3558111 \\
SSEA & edu\_cat\_Primary & 0·868 & 0·854 & 0·882 & 0·852 & 0·884 & 0·854 & 0·882 & 16 & 3558111 \\
SSEA & edu\_cat\_Secondary & 0·674 & 0·648 & 0·702 & 0·645 & 0·705 & 0·649 & 0·7 & 16 & 3558111 \\
SSEA & edu\_cat\_Higher & 0·521 & 0·494 & 0·549 & 0·491 & 0·552 & 0·495 & 0·548 & 16 & 3558111 \\
SSEA & edu\_cat\_Missing & 1·54 & 0·6 & 3·951 & 0·534 & 4·437 & 0·675 & 3·511 & 16 & 3558111 \\
SSEA & marital\_cat\_Married & 1·013 & 0·977 & 1·05 & 0·973 & 1·055 & 0·98 & 1·048 & 16 & 3558111 \\
SSEA & marital\_cat\_Missing & 0·922 & 0·28 & 3·038 & 0·242 & 3·518 & 0·323 & 2·631 & 16 & 3558111 \\
SSEA & urban\_cat\_Urban & 0·947 & 0·932 & 0·962 & 0·93 & 0·964 & 0·932 & 0·961 & 16 & 3558111 \\
SSEA & urban\_cat\_Missing & 1·061 & 1·031 & 1·093 & 1·027 & 1·097 & 1·033 & 1·091 & 16 & 3558111 \\
SSEA & wq\_cat\_Q2 & 0·812 & 0·79 & 0·835 & 0·788 & 0·838 & 0·791 & 0·834 & 16 & 3558111 \\
SSEA & wq\_cat\_Q3 & 0·687 & 0·642 & 0·736 & 0·637 & 0·742 & 0·65 & 0·726 & 16 & 3558111 \\
SSEA & wq\_cat\_Q4 & 0·582 & 0·537 & 0·629 & 0·532 & 0·635 & 0·543 & 0·623 & 16 & 3558111 \\
SSEA & wq\_cat\_Q5 & 0·468 & 0·429 & 0·511 & 0·425 & 0·516 & 0·435 & 0·504 & 16 & 3558111 \\
LAC & sex\_cat\_Male & 1·171 & 1·137 & 1·207 & 1·127 & 1·217 & 1·14 & 1·203 & 8 & 724314 \\
LAC & birth\_type\_Multiple & 4·807 & 4·33 & 5·336 & 4·201 & 5·5 & 4·356 & 5·304 & 8 & 724314 \\
LAC & bo\_cat\_2nd-3rd & 0·862 & 0·818 & 0·909 & 0·806 & 0·923 & 0·82 & 0·907 & 8 & 724314 \\
LAC & bo\_cat\_4th-5th & 1·01 & 0·936 & 1·09 & 0·916 & 1·115 & 0·944 & 1·081 & 8 & 724314 \\
LAC & bo\_cat\_6th+ & 1·095 & 0·947 & 1·267 & 0·908 & 1·322 & 0·954 & 1·258 & 8 & 724314 \\
LAC & bi\_model\_cat\_$<$24 mo & 1·831 & 1·714 & 1·956 & 1·681 & 1·994 & 1·714 & 1·957 & 8 & 724314 \\
LAC & bi\_model\_cat\_48+ mo & 0·786 & 0·7 & 0·882 & 0·676 & 0·912 & 0·699 & 0·883 & 8 & 724314 \\
LAC & bi\_model\_cat\_Missing non-first & 2·041 & 1·695 & 2·457 & 1·607 & 2·593 & 1·739 & 2·395 & 8 & 724314 \\
LAC & ma\_cat\_$<$20 & 1·357 & 1·288 & 1·429 & 1·268 & 1·451 & 1·288 & 1·429 & 8 & 724314 \\
LAC & ma\_cat\_35+ & 1·057 & 0·935 & 1·195 & 0·902 & 1·238 & 0·939 & 1·189 & 8 & 724314 \\
LAC & ma\_cat\_Missing & 2·091 & 1·488 & 2·939 & 1·348 & 3·243 & 1·581 & 2·765 & 8 & 724314 \\
LAC & edu\_cat\_Primary & 0·835 & 0·8 & 0·871 & 0·79 & 0·881 & 0·8 & 0·871 & 8 & 724314 \\
LAC & edu\_cat\_Secondary & 0·607 & 0·565 & 0·652 & 0·554 & 0·665 & 0·571 & 0·646 & 8 & 724314 \\
LAC & edu\_cat\_Higher & 0·502 & 0·384 & 0·656 & 0·356 & 0·709 & 0·386 & 0·653 & 8 & 724314 \\
LAC & marital\_cat\_Married & 0·996 & 0·959 & 1·035 & 0·948 & 1·047 & 0·96 & 1·033 & 8 & 724314 \\
LAC & urban\_cat\_Urban & 1·04 & 0·959 & 1·128 & 0·937 & 1·155 & 0·97 & 1·115 & 8 & 724314 \\
LAC & wq\_cat\_Q2 & 0·887 & 0·852 & 0·923 & 0·842 & 0·934 & 0·853 & 0·921 & 8 & 724314 \\
LAC & wq\_cat\_Q3 & 0·764 & 0·716 & 0·816 & 0·702 & 0·832 & 0·719 & 0·812 & 8 & 724314 \\
LAC & wq\_cat\_Q4 & 0·637 & 0·56 & 0·726 & 0·539 & 0·753 & 0·564 & 0·72 & 8 & 724314 \\
LAC & wq\_cat\_Q5 & 0·485 & 0·408 & 0·577 & 0·387 & 0·607 & 0·412 & 0·572 & 8 & 724314 \\
ECA & sex\_cat\_Male & 1·275 & 1·199 & 1·355 & 1·178 & 1·379 & 1·203 & 1·35 & 8 & 138532 \\
ECA & birth\_type\_Multiple & 5·437 & 4·713 & 6·271 & 4·522 & 6·536 & 4·76 & 6·21 & 8 & 138532 \\
ECA & bo\_cat\_2nd-3rd & 0·885 & 0·794 & 0·987 & 0·769 & 1·019 & 0·795 & 0·986 & 8 & 138532 \\
ECA & bo\_cat\_4th-5th & 1·266 & 1·084 & 1·48 & 1·036 & 1·549 & 1·1 & 1·458 & 8 & 138532 \\
ECA & bo\_cat\_6th+ & 1·854 & 1·537 & 2·237 & 1·455 & 2·362 & 1·576 & 2·182 & 8 & 138532 \\
ECA & bi\_model\_cat\_$<$24 mo & 1·743 & 1·609 & 1·887 & 1·572 & 1·931 & 1·615 & 1·88 & 8 & 138532 \\
ECA & bi\_model\_cat\_48+ mo & 0·84 & 0·71 & 0·995 & 0·676 & 1·045 & 0·714 & 0·99 & 8 & 138532 \\
ECA & bi\_model\_cat\_Missing non-first & 1·401 & 0·715 & 2·745 & 0·588 & 3·336 & 0·763 & 2·571 & 8 & 138532 \\
ECA & ma\_cat\_$<$20 & 1·27 & 1·203 & 1·341 & 1·184 & 1·362 & 1·207 & 1·337 & 8 & 138532 \\
ECA & ma\_cat\_35+ & 1·243 & 0·967 & 1·599 & 0·899 & 1·72 & 0·997 & 1·551 & 8 & 138532 \\
ECA & ma\_cat\_Missing & 0·7 & 0·165 & 2·969 & 0·108 & 4·514 & 0·239 & 2·052 & 8 & 138532 \\
ECA & edu\_cat\_Primary & 0·693 & 0·49 & 0·979 & 0·444 & 1·082 & 0·508 & 0·945 & 8 & 138532 \\
ECA & edu\_cat\_Secondary & 0·527 & 0·493 & 0·563 & 0·484 & 0·574 & 0·495 & 0·562 & 8 & 138532 \\
ECA & edu\_cat\_Higher & 0·471 & 0·409 & 0·543 & 0·393 & 0·565 & 0·416 & 0·534 & 8 & 138532 \\
ECA & marital\_cat\_Married & 0·865 & 0·745 & 1·005 & 0·713 & 1·05 & 0·751 & 0·997 & 8 & 138532 \\
ECA & urban\_cat\_Urban & 0·966 & 0·894 & 1·043 & 0·874 & 1·067 & 0·896 & 1·041 & 8 & 138532 \\
ECA & wq\_cat\_Q2 & 0·813 & 0·731 & 0·904 & 0·709 & 0·932 & 0·732 & 0·902 & 8 & 138532 \\
ECA & wq\_cat\_Q3 & 0·851 & 0·802 & 0·904 & 0·788 & 0·919 & 0·806 & 0·899 & 8 & 138532 \\
ECA & wq\_cat\_Q4 & 0·682 & 0·637 & 0·731 & 0·624 & 0·746 & 0·64 & 0·727 & 8 & 138532 \\
ECA & wq\_cat\_Q5 & 0·571 & 0·516 & 0·633 & 0·501 & 0·652 & 0·519 & 0·628 & 8 & 138532 \\
MENA & sex\_cat\_Male & 1·133 & 1·066 & 1·205 & 1·043 & 1·232 & 1·076 & 1·194 & 7 & 467639 \\
MENA & birth\_type\_Multiple & 5·65 & 5·111 & 6·247 & 4·935 & 6·469 & 5·162 & 6·185 & 7 & 467639 \\
MENA & bo\_cat\_2nd-3rd & 0·656 & 0·591 & 0·728 & 0·57 & 0·755 & 0·589 & 0·731 & 7 & 467639 \\
MENA & bo\_cat\_4th-5th & 0·769 & 0·631 & 0·937 & 0·589 & 1·003 & 0·637 & 0·929 & 7 & 467639 \\
MENA & bo\_cat\_6th+ & 0·853 & 0·679 & 1·07 & 0·627 & 1·158 & 0·675 & 1·076 & 7 & 467639 \\
MENA & bi\_model\_cat\_$<$24 mo & 2·271 & 1·906 & 2·707 & 1·793 & 2·878 & 1·919 & 2·689 & 7 & 467639 \\
MENA & bi\_model\_cat\_48+ mo & 0·727 & 0·591 & 0·895 & 0·55 & 0·962 & 0·616 & 0·858 & 7 & 467639 \\
MENA & bi\_model\_cat\_Missing non-first & 1·672 & 1·319 & 2·12 & 1·214 & 2·303 & 1·37 & 2·042 & 7 & 467639 \\
MENA & ma\_cat\_$<$20 & 1·377 & 1·3 & 1·46 & 1·274 & 1·489 & 1·31 & 1·448 & 7 & 467639 \\
MENA & ma\_cat\_35+ & 1·283 & 1·052 & 1·566 & 0·981 & 1·678 & 1·075 & 1·532 & 7 & 467639 \\
MENA & ma\_cat\_Missing & 0·879 & 0·095 & 8·113 & 0·044 & 17·604 & 0·253 & 3·054 & 7 & 467639 \\
MENA & edu\_cat\_Primary & 0·968 & 0·906 & 1·033 & 0·886 & 1·057 & 0·908 & 1·031 & 7 & 467639 \\
MENA & edu\_cat\_Secondary & 0·763 & 0·694 & 0·839 & 0·671 & 0·867 & 0·7 & 0·831 & 7 & 467639 \\
MENA & edu\_cat\_Higher & 0·633 & 0·521 & 0·768 & 0·487 & 0·822 & 0·531 & 0·754 & 7 & 467639 \\
MENA & edu\_cat\_Missing & 1·443 & 0·2 & 10·423 & 0·1 & 20·766 & 0·479 & 4·346 & 7 & 467639 \\
MENA & marital\_cat\_Married & 0·985 & 0·939 & 1·034 & 0·923 & 1·052 & 0·948 & 1·023 & 7 & 467639 \\
MENA & marital\_cat\_Missing & 1·366 & 0·063 & 29·54 & 0·022 & 86·225 & 0·14 & 13·369 & 7 & 467639 \\
MENA & urban\_cat\_Urban & 0·957 & 0·906 & 1·011 & 0·889 & 1·031 & 0·911 & 1·006 & 7 & 467639 \\
MENA & urban\_cat\_Missing & 0·814 & 0·784 & 0·846 & 0·774 & 0·857 & 0·785 & 0·845 & 7 & 467639 \\
MENA & wq\_cat\_Q2 & 0·838 & 0·8 & 0·877 & 0·788 & 0·892 & 0·801 & 0·876 & 7 & 467639 \\
MENA & wq\_cat\_Q3 & 0·73 & 0·677 & 0·788 & 0·66 & 0·809 & 0·685 & 0·779 & 7 & 467639 \\
MENA & wq\_cat\_Q4 & 0·631 & 0·557 & 0·714 & 0·534 & 0·745 & 0·56 & 0·711 & 7 & 467639 \\
MENA & wq\_cat\_Q5 & 0·517 & 0·44 & 0·608 & 0·416 & 0·643 & 0·447 & 0·599 & 7 & 467639 \\
\end{longtable}
}
\end{landscape}
\noindent\begin{minipage}{\linewidth}\footnotesize\begin{description}
\item Three interval types are shown for each regional estimate: the ordinary cluster-robust (CR0) interval, the CR1 finite-sample correction evaluated against $t_{G-1}$ critical values, and an enumerated score wild cluster bootstrap. The CR1 scale factor, the $t_{G-1}$ critical value and the number of wild bootstrap draws are properties of a region rather than of a model term, so they are given here once per region instead of repeated on every row: sub-Saharan Africa 1$\cdot$013, 2$\cdot$026, 9999 draws (sampled); South and Southeast Asia 1$\cdot$033, 2$\cdot$131, 65,536 (enumerated); Latin America and the Caribbean 1$\cdot$069, 2$\cdot$365, 256 (enumerated); Europe and Central Asia 1$\cdot$069, 2$\cdot$365, 256 (enumerated); Middle East and North Africa 1$\cdot$080, 2$\cdot$447, 128 (enumerated). Secondary education remains protective in every region under all three interval types.
\end{description}\end{minipage}\par\vspace{1ex}

{\scriptsize
\setlength{\tabcolsep}{3pt}
\begin{longtable}{lrrrrr}
\caption{Population attributable fractions under the policy-eligible counterfactuals: discrete-time survival (primary) and exact-binary G-computation (sensitivity). Data from 215 Demographic and Health Surveys and UNICEF Multiple Indicator Cluster Surveys, 79 low-income and middle-income countries, 2000--2024.}\label{tab:s_pafs}\\
\toprule
\textbf{Model} & \textbf{Scenario} & \textbf{Births} & \textbf{PAF (\%)} & \textbf{Risk difference /1000} & \textbf{Risk ratio} \\
\midrule
\endfirsthead
\multicolumn{6}{l}{\textit{Table~\ref*{tab:s_pafs} (continued)}}\\
\toprule
\textbf{Model} & \textbf{Scenario} & \textbf{Births} & \textbf{PAF (\%)} & \textbf{Risk difference /1000} & \textbf{Risk ratio} \\
\midrule
\endhead
\midrule
\multicolumn{6}{r}{\textit{Continued on next page}}\\
\endfoot
\bottomrule
\endlastfoot
Exact-binary ($\geq$60-mo cohort) & Education & 7652332 & 21·37 (19·00--22·87) & 19·04 (15·54--24·14) & 0·79 (0·77--0·81) \\
Exact-binary ($\geq$60-mo cohort) & Spacing & 7652332 & 13·36 (11·99--14·75) & 11·90 (10·69--13·94) & 0·87 (0·85--0·88) \\
Exact-binary ($\geq$60-mo cohort) & Joint & 7652332 & 32·20 (29·78--33·64) & 28·69 (24·48--35·47) & 0·68 (0·66--0·70) \\
Discrete-time survival (full history) & Education & 9960571 & 20·11 (17·34--21·78) & 16·71 (13·80--20·47) & 0·799 (0·782--0·827) \\
Discrete-time survival (full history) & Spacing & 9960571 & 12·84 (11·55--14·05) & 10·67 (9·49--12·34) & 0·872 (0·860--0·885) \\
Discrete-time survival (full history) & Joint & 9960571 & 30·47 (27·47--32·11) & 25·32 (21·77--30·26) & 0·695 (0·679--0·725) \\
\end{longtable}
}

{\scriptsize
\setlength{\tabcolsep}{3pt}
\begin{longtable}{L{4.3cm}L{4.1cm}R{2.3cm}R{1.9cm}R{1.9cm}}
\caption{Reconciliation of the avertable burden across the survival and exact-binary estimands, including the UN IGME annualisation basis and the SDG 3$\cdot$2 scoreboard under each. Data from 215 Demographic and Health Surveys and UNICEF Multiple Indicator Cluster Surveys, 79 low-income and middle-income countries, 2000--2024.}\label{tab:s_burden_reconciled}\\
\toprule
\textbf{Quantity} & \textbf{Estimand} & \textbf{Value} & \textbf{95\% CI lower} & \textbf{95\% CI upper} \\
\midrule
\endfirsthead
\multicolumn{5}{l}{\textit{Table~\ref*{tab:s_burden_reconciled} (continued)}}\\
\toprule
\textbf{Quantity} & \textbf{Estimand} & \textbf{Value} & \textbf{95\% CI lower} & \textbf{95\% CI upper} \\
\midrule
\endhead
\midrule
\multicolumn{5}{r}{\textit{Continued on next page}}\\
\endfoot
\bottomrule
\endlastfoot
Joint PAF (global) & survival (PRIMARY) & 30·47 & 27·47 & 32·11 \\
Joint PAF (global) & exact-binary (sensitivity) & 32·2 & 29·78 & 33·64 \\
Avertable deaths per year (UN IGME 2024) & survival (PRIMARY) & 1305079·0 & 1176555·0 & 1374974·0 \\
Avertable deaths per year (UN IGME 2024) & exact-binary, flat & 1378835·0 & 1275448·0 & 1440741·0 \\
Avertable deaths per year (UN IGME 2024) & survival, per-country decomposition & 1339789·0 &  &  \\
Avertable deaths per year (UN IGME 2024) & exact-binary, per-country decomposition (sensitivity) & 1405179·0 &  &  \\
Avertable deaths (cohort-anchored) & survival (PRIMARY) & 206933·0 &  &  \\
Avertable deaths (cohort-anchored) & exact-binary (sensitivity) & 218627·0 &  &  \\
SDG 3·2 countries reaching $<$=25/1,000 & factual (observed) & 23·0 &  &  \\
SDG 3·2 countries reaching $<$=25/1,000 & counterfactual, survival (GEOGRAPHIC BASIS) & 34·0 &  &  \\
SDG 3·2 countries reaching $<$=25/1,000 & counterfactual, exact-binary (sensitivity) & 34·0 &  &  \\
Joint PAF (global, 2018-2024 exposure mix) & survival (PRIMARY, contemporary) & 25·11 & 22·35 & 27·3 \\
Avertable deaths per year (UN IGME 2024, contemporary) & survival (PRIMARY, contemporary) & 1075380·0 & 957178·0 & 1169171·0 \\
Joint PAF (global, 2018-2024 exposure mix) & exact-binary (sensitivity, contemporary) & 26·39 & 23·98 & 28·23 \\
\end{longtable}
}
\noindent\begin{minipage}{\linewidth}\footnotesize\begin{description}
\item The survival estimand is the manuscript's primary headline; the exact-binary g-computation is the sensitivity analysis, and the two global joint fractions agree within about 2 percentage points. Annualised figures apply the relevant joint fraction to the 4,282,677 UN IGME 2024 under-5 deaths across the 77 crosswalked countries. The geographic distribution of avertable burden (which countries and regions) and the SDG 3$\cdot$2 scenario also come from the survival surface, each country at its own observed exposures (eMethods); the exact-binary per-country decomposition is shown as the sensitivity row. Cohort-anchored counts are relative to the 679,059 deaths recorded in the complete-wealth cohort. The SDG 3$\cdot$2 count is the same, 34 of 77, under either estimand.
\end{description}\end{minipage}\par\vspace{1ex}

{\scriptsize
\setlength{\tabcolsep}{3pt}
\begin{longtable}{L{5.0cm}R{2.2cm}R{2.7cm}R{2.2cm}R{2.1cm}}
\caption{Estimand-shift decomposition: the conventional pooled approach applied to the same cohort, corrected one step at a time to the primary specification. Data from 215 Demographic and Health Surveys and UNICEF Multiple Indicator Cluster Surveys, 79 low-income and middle-income countries, 2000--2024.}\label{tab:s_waterfall}\\
\toprule
\textbf{Step} & \textbf{Joint PAF (\%)} & \textbf{Change from previous step} & \textbf{Education PAF (\%)} & \textbf{Spacing PAF (\%)} \\
\midrule
\endfirsthead
\multicolumn{5}{l}{\textit{Table~\ref*{tab:s_waterfall} (continued)}}\\
\toprule
\textbf{Step} & \textbf{Joint PAF (\%)} & \textbf{Change from previous step} & \textbf{Education PAF (\%)} & \textbf{Spacing PAF (\%)} \\
\midrule
\endhead
\midrule
\multicolumn{5}{r}{\textit{Continued on next page}}\\
\endfoot
\bottomrule
\endlastfoot
Legacy baseline (whole-population shift) & 47·63 &  & 33·52 & 20·0 \\
+ policy-eligible counterfactual & 42·33 & -5·3 & 33·9 & 12·33 \\
+ exact $>$=60-mo outcome cohort & 44·04 & 1·71 & 35·64 & 12·51 \\
+ explicit-missing exposure states & 44·22 & 0·19 & 35·82 & 12·55 \\
+ survey weights & 44·74 & 0·52 & 36·42 & 12·53 \\
+ country/survey fixed effects & 33·11 & -11·64 & 22·33 & 13·42 \\
+ complete-wealth \& wave FE (primary) & 32·2 & -0·91 & 21·38 & 13·36 \\
\end{longtable}
}

{\scriptsize
\setlength{\tabcolsep}{3pt}
\begin{longtable}{lrrrrr}
\caption{Recent-exposure-prevalence attributable fractions, re-standardised to the 2018--2024 birth cohort's education and birth-interval distribution. Education and interval are observed for these births regardless of mortality censoring. Exposure prevalences and the recent-cohort size are identical across scenarios and are given in the note rather than repeated per row. Data from 215 Demographic and Health Surveys and UNICEF Multiple Indicator Cluster Surveys, 79 low-income and middle-income countries, 2000--2024.}\label{tab:s_recentdecade}\\
\toprule
\textbf{Counterfactual} & \textbf{Pooled PAF (\%)} & \textbf{Recent-prevalence PAF (\%)} & \textbf{95\% CI lower} & \textbf{95\% CI upper} & \textbf{Difference} \\
\midrule
\endfirsthead
\multicolumn{6}{l}{\textit{Table~\ref*{tab:s_recentdecade} (continued)}}\\
\toprule
\textbf{Counterfactual} & \textbf{Pooled PAF (\%)} & \textbf{Recent-prevalence PAF (\%)} & \textbf{95\% CI lower} & \textbf{95\% CI upper} & \textbf{Difference} \\
\midrule
\endhead
\midrule
\multicolumn{6}{r}{\textit{Continued on next page}}\\
\endfoot
\bottomrule
\endlastfoot
education & 21·38 & 18·0 & 15·92 & 20·12 & -3·38 \\
spacing & 13·36 & 10·0 & 8·2 & 11·13 & -3·36 \\
joint & 32·2 & 26·39 & 24·38 & 28·21 & -5·81 \\
\end{longtable}
}
\noindent\begin{minipage}{\linewidth}\footnotesize\begin{description}
\item Re-standardisation reweights the fitted surface to the joint education by birth-interval exposure distribution of 394,271 births in 2018--2024; no recent-birth exposure cell lies outside the cohort's support, so the estimand is a reweighting and never an extrapolation. Below-secondary maternal education falls from 67\textperiodcentered 9\% to 49\textperiodcentered 3\% and short (under 24-month) intervals from 21\textperiodcentered 6\% to 14\textperiodcentered 5\% between the pooled and recent cohorts. The pooled column reproduces the published attributable fractions exactly, as an internal check.
\end{description}\end{minipage}\par\vspace{1ex}

{\scriptsize
\setlength{\tabcolsep}{3pt}
\begin{longtable}{lr}
\caption{Education attributable fraction with and without adjustment for household wealth, which lies partly downstream of maternal schooling. Data from 215 Demographic and Health Surveys and UNICEF Multiple Indicator Cluster Surveys, 79 low-income and middle-income countries, 2000--2024.}\label{tab:s_mediation}\\
\toprule
\textbf{Estimand} & \textbf{PAF (\%)} \\
\midrule
\endfirsthead
\multicolumn{2}{l}{\textit{Table~\ref*{tab:s_mediation} (continued)}}\\
\toprule
\textbf{Estimand} & \textbf{PAF (\%)} \\
\midrule
\endhead
\midrule
\multicolumn{2}{r}{\textit{Continued on next page}}\\
\endfoot
\bottomrule
\endlastfoot
education\_PAF\_wealth\_adjusted (primary) & 21·38 \\
education\_PAF\_total\_effect (no wealth mediator) & 28·51 \\
mediated\_by\_wealth (difference) & 7·13 \\
\end{longtable}
}

{\scriptsize
\setlength{\tabcolsep}{3pt}
\begin{longtable}{lrrrrr}
\caption{Population attributable fractions by study geographic region, from the primary discrete-time survival surface with each region's countries at their own observed exposures; intervals are country-cluster refit bootstrap percentiles (1000 replicates). Data from 215 Demographic and Health Surveys and UNICEF Multiple Indicator Cluster Surveys, 79 low-income and middle-income countries, 2000--2024.}\label{tab:s_regional_paf}\\
\toprule
\textbf{Region} & \textbf{Scenario} & \textbf{Countries} & \textbf{PAF (\%)} & \textbf{95\% CI lower} & \textbf{95\% CI upper} \\
\midrule
\endfirsthead
\multicolumn{6}{l}{\textit{Table~\ref*{tab:s_regional_paf} (continued)}}\\
\toprule
\textbf{Region} & \textbf{Scenario} & \textbf{Countries} & \textbf{PAF (\%)} & \textbf{95\% CI lower} & \textbf{95\% CI upper} \\
\midrule
\endhead
\midrule
\multicolumn{6}{r}{\textit{Continued on next page}}\\
\endfoot
\bottomrule
\endlastfoot
ECA & education & 8 & 2·25 & 0·41 & 6·11 \\
ECA & joint & 8 & 15·76 & 12·29 & 17·94 \\
ECA & spacing & 8 & 13·8 & 9·72 & 15·59 \\
LAC & education & 8 & 16·48 & 13·19 & 19·7 \\
LAC & joint & 8 & 27·67 & 23·89 & 31·17 \\
LAC & spacing & 8 & 13·49 & 11·96 & 15·33 \\
MENA & education & 7 & 12·25 & 2·41 & 19·74 \\
MENA & joint & 7 & 27·21 & 21·4 & 31·63 \\
MENA & spacing & 7 & 16·82 & 13·48 & 20·54 \\
SSA & education & 38 & 21·62 & 18·31 & 23·75 \\
SSA & joint & 38 & 31·49 & 28·02 & 33·72 \\
SSA & spacing & 38 & 12·32 & 11·14 & 13·45 \\
SSEA & education & 16 & 19·61 & 16·0 & 21·3 \\
SSEA & joint & 16 & 30·08 & 25·48 & 32·46 \\
SSEA & spacing & 16 & 13·12 & 10·7 & 15·27 \\
\end{longtable}
}

\begin{landscape}
{\scriptsize
\setlength{\tabcolsep}{3pt}
\begin{longtable}{lrrrrr}
\caption{Avertable under-5 deaths per year by country, applying each country's joint attributable fraction (primary discrete-time survival surface, at the country's own observed exposures) to its UN IGME 2024 estimated under-5 deaths. Data from 215 Demographic and Health Surveys and UNICEF Multiple Indicator Cluster Surveys, 79 low-income and middle-income countries, 2000--2024.}\label{tab:s_igme}\\
\toprule
\textbf{Code} & \textbf{ISO3} & \textbf{Region} & \textbf{Joint PAF (\%)} & \textbf{IGME U5 deaths 2024} & \textbf{Avertable per year} \\
\midrule
\endfirsthead
\multicolumn{6}{l}{\textit{Table~\ref*{tab:s_igme} (continued)}}\\
\toprule
\textbf{Code} & \textbf{ISO3} & \textbf{Region} & \textbf{Joint PAF (\%)} & \textbf{IGME U5 deaths 2024} & \textbf{Avertable per year} \\
\midrule
\endhead
\midrule
\multicolumn{6}{r}{\textit{Continued on next page}}\\
\endfoot
\bottomrule
\endlastfoot
NG & NGA & SSA & 32·19 & 855676 & 275442 \\
IA & IND & SSEA & 30·41 & 615030 & 187031 \\
PK & PAK & SSEA & 39·1 & 381586 & 149200 \\
CD & COD & SSA & 28·02 & 385039 & 107888 \\
ET & ETH & SSA & 36·65 & 181228 & 66420 \\
NI & NER & SSA & 37·02 & 118445 & 43848 \\
AF & AFG & SSEA & 41·73 & 77768 & 32453 \\
TD & TCD & SSA & 37·42 & 78958 & 29546 \\
BD & BGD & SSEA & 27·06 & 105414 & 28525 \\
SDN & SDN & SSA & 26·62 & 101879 & 27120 \\
UG & UGA & SSA & 31·89 & 82589 & 26338 \\
TZ & TZA & SSA & 29·65 & 86317 & 25593 \\
ML & MLI & SSA & 35·65 & 68264 & 24336 \\
CI & CIV & SSA & 32·48 & 63784 & 20717 \\
AO & AGO & SSA & 29·62 & 67003 & 19846 \\
MD & MDG & SSA & 31·4 & 61923 & 19444 \\
CM & CMR & SSA & 30·22 & 61508 & 18588 \\
ID & IDN & SSEA & 23·14 & 79142 & 18313 \\
BF & BFA & SSA & 33·85 & 54009 & 18282 \\
EG & EGY & MENA & 30·78 & 53943 & 16604 \\
GN & GIN & SSA & 32·5 & 44394 & 14428 \\
BJ & BEN & SSA & 33·9 & 35304 & 11968 \\
PH & PHL & SSEA & 23·77 & 48685 & 11572 \\
YE & YEM & MENA & 21·65 & 52477 & 11361 \\
MW & MWI & SSA & 28·44 & 32177 & 9151 \\
MM & MMR & SSEA & 26·79 & 33151 & 8881 \\
ZM & ZMB & SSA & 25·41 & 32949 & 8372 \\
GH & GHA & SSA & 24·95 & 31720 & 7914 \\
SL & SLE & SSA & 32·4 & 23171 & 7507 \\
BU & BDI & SSA & 33·92 & 21573 & 7318 \\
CAF & CAF & SSA & 33·19 & 20555 & 6822 \\
SN & SEN & SSA & 34·55 & 19308 & 6671 \\
ZW & ZWE & SSA & 18·15 & 31802 & 5772 \\
TG & TGO & SSA & 30·26 & 16109 & 4875 \\
NP & NPL & SSEA & 33·11 & 14257 & 4720 \\
RW & RWA & SSA & 30·74 & 14910 & 4583 \\
ZA & ZAF & SSA & 10·86 & 41435 & 4500 \\
LB & LBR & SSA & 30·47 & 14534 & 4429 \\
HT & HTI & LAC & 31·45 & 13583 & 4272 \\
DZA & DZA & MENA & 21·38 & 19422 & 4152 \\
MA & MAR & MENA & 37·21 & 9859 & 3669 \\
PG & PNG & SSEA & 30·71 & 10037 & 3082 \\
GU & GTM & LAC & 32·18 & 7745 & 2492 \\
MR & MRT & SSA & 35·96 & 6361 & 2287 \\
KH & KHM & SSEA & 29·24 & 6629 & 1938 \\
CO & COL & LAC & 23·47 & 8107 & 1903 \\
DR & DOM & LAC & 27·97 & 6181 & 1729 \\
PE & PER & LAC & 24·08 & 6955 & 1675 \\
LAO & LAO & SSEA & 29·45 & 4762 & 1402 \\
CG & COG & SSA & 19·02 & 7367 & 1401 \\
PSE & PSE & MENA & 23·21 & 5544 & 1287 \\
TJ & TJK & ECA & 16·38 & 7590 & 1243 \\
BO & BOL & LAC & 30·26 & 4080 & 1235 \\
UZB & UZB & ECA & 9·35 & 12452 & 1164 \\
GM & GMB & SSA & 31·4 & 3451 & 1084 \\
HN & HND & LAC & 30·55 & 3489 & 1066 \\
GNB & GNB & SSA & 24·21 & 4312 & 1044 \\
JO & JOR & MENA & 23·03 & 3048 & 702 \\
LS & LSO & SSA & 19·25 & 3308 & 637 \\
NM & NAM & SSA & 20·51 & 3038 & 623 \\
TL & TLS & SSEA & 33·02 & 1449 & 478 \\
TUN & TUN & MENA & 22·21 & 2027 & 450 \\
GA & GAB & SSA & 19·66 & 2235 & 439 \\
AZ & AZE & ECA & 17·95 & 2272 & 408 \\
KM & COM & SSA & 37·57 & 945 & 355 \\
SZ & SWZ & SSA & 24·64 & 1323 & 326 \\
KY & KGZ & ECA & 12·75 & 2532 & 323 \\
UA & UKR & ECA & 5·91 & 1672 & 99 \\
MNG & MNG & SSEA & 10·83 & 872 & 94 \\
GY & GUY & LAC & 21·62 & 419 & 91 \\
AL & ALB & ECA & 22·52 & 264 & 59 \\
AM & ARM & ECA & 15·71 & 339 & 53 \\
MB & MDA & ECA & 9·2 & 538 & 49 \\
VUT & VUT & SSEA & 21·39 & 154 & 33 \\
KIR & KIR & SSEA & 18·1 & 181 & 33 \\
ST & STP & SSA & 26·77 & 88 & 24 \\
MV & MDV & SSEA & 32·22 & 31 & 10 \\
\end{longtable}
}
\end{landscape}

\begin{landscape}
{\scriptsize
\setlength{\tabcolsep}{3pt}
\begin{longtable}{lrrrrr}
\caption{SDG 3$\cdot$2 scoreboard: factual and counterfactual under-5 mortality rate by country against the 25 per 1000 target, the counterfactual applying each country's joint fraction from the primary discrete-time survival surface. Data from 215 Demographic and Health Surveys and UNICEF Multiple Indicator Cluster Surveys, 79 low-income and middle-income countries, 2000--2024.}\label{tab:s_sdg}\\
\toprule
\textbf{Code} & \textbf{ISO3} & \textbf{U5MR 2024} & \textbf{U5MR counterfactual} & \textbf{Meets SDG (factual)} & \textbf{Meets SDG (counterfactual)} \\
\midrule
\endfirsthead
\multicolumn{6}{l}{\textit{Table~\ref*{tab:s_sdg} (continued)}}\\
\toprule
\textbf{Code} & \textbf{ISO3} & \textbf{U5MR 2024} & \textbf{U5MR counterfactual} & \textbf{Meets SDG (factual)} & \textbf{Meets SDG (counterfactual)} \\
\midrule
\endhead
\midrule
\multicolumn{6}{r}{\textit{Continued on next page}}\\
\endfoot
\bottomrule
\endlastfoot
AF & AFG & 53·0 & 30·9 & 0 & 0 \\
PK & PAK & 56·0 & 34·1 & 0 & 0 \\
KM & COM & 39·0 & 24·3 & 0 & 1 \\
TD & TCD & 97·3 & 60·9 & 0 & 0 \\
MA & MAR & 15·7 & 9·9 & 1 & 1 \\
NI & NER & 110·7 & 69·7 & 0 & 0 \\
ET & ETH & 44·5 & 28·2 & 0 & 0 \\
MR & MRT & 36·9 & 23·6 & 0 & 1 \\
ML & MLI & 73·0 & 47·0 & 0 & 0 \\
SN & SEN & 36·5 & 23·9 & 0 & 1 \\
BU & BDI & 47·1 & 31·1 & 0 & 0 \\
BJ & BEN & 74·7 & 49·4 & 0 & 0 \\
BF & BFA & 74·9 & 49·5 & 0 & 0 \\
CAF & CAF & 89·7 & 59·9 & 0 & 0 \\
NP & NPL & 25·1 & 16·8 & 0 & 1 \\
TL & TLS & 47·6 & 31·9 & 0 & 0 \\
GN & GIN & 92·1 & 62·2 & 0 & 0 \\
CI & CIV & 64·5 & 43·5 & 0 & 0 \\
SL & SLE & 90·5 & 61·2 & 0 & 0 \\
MV & MDV & 5·4 & 3·7 & 1 & 1 \\
NG & NGA & 115·6 & 78·4 & 0 & 0 \\
GU & GTM & 20·5 & 13·9 & 1 & 1 \\
UG & UGA & 48·7 & 33·2 & 0 & 0 \\
HT & HTI & 52·8 & 36·2 & 0 & 0 \\
MD & MDG & 62·4 & 42·8 & 0 & 0 \\
GM & GMB & 42·4 & 29·1 & 0 & 0 \\
EG & EGY & 22·4 & 15·5 & 1 & 1 \\
RW & RWA & 37·7 & 26·1 & 0 & 0 \\
PG & PNG & 39·4 & 27·3 & 0 & 0 \\
HN & HND & 15·0 & 10·4 & 1 & 1 \\
LB & LBR & 86·4 & 60·1 & 0 & 0 \\
IA & IND & 26·6 & 18·5 & 0 & 1 \\
TG & TGO & 56·1 & 39·1 & 0 & 0 \\
BO & BOL & 15·7 & 10·9 & 1 & 1 \\
CM & CMR & 64·8 & 45·2 & 0 & 0 \\
TZ & TZA & 37·0 & 26·0 & 0 & 0 \\
AO & AGO & 49·0 & 34·5 & 0 & 0 \\
LAO & LAO & 29·4 & 20·7 & 0 & 1 \\
KH & KHM & 18·4 & 13·0 & 1 & 1 \\
MW & MWI & 48·8 & 34·9 & 0 & 0 \\
CD & COD & 89·7 & 64·6 & 0 & 0 \\
DR & DOM & 30·6 & 22·1 & 0 & 1 \\
BD & BGD & 30·5 & 22·2 & 0 & 1 \\
MM & MMR & 36·9 & 27·0 & 0 & 0 \\
ST & STP & 13·6 & 9·9 & 1 & 1 \\
SDN & SDN & 61·6 & 45·2 & 0 & 0 \\
ZM & ZMB & 48·4 & 36·1 & 0 & 0 \\
GH & GHA & 35·9 & 26·9 & 0 & 0 \\
SZ & SWZ & 45·1 & 34·0 & 0 & 0 \\
GNB & GNB & 67·3 & 51·0 & 0 & 0 \\
PE & PER & 12·9 & 9·8 & 1 & 1 \\
PH & PHL & 26·5 & 20·2 & 0 & 1 \\
CO & COL & 11·5 & 8·8 & 1 & 1 \\
PSE & PSE & 37·9 & 29·1 & 0 & 0 \\
ID & IDN & 17·7 & 13·6 & 1 & 1 \\
JO & JOR & 12·9 & 10·0 & 1 & 1 \\
AL & ALB & 9·2 & 7·1 & 1 & 1 \\
TUN & TUN & 12·1 & 9·4 & 1 & 1 \\
YE & YEM & 38·1 & 29·9 & 0 & 0 \\
GY & GUY & 25·2 & 19·8 & 0 & 1 \\
VUT & VUT & 17·1 & 13·5 & 1 & 1 \\
DZA & DZA & 21·6 & 17·0 & 1 & 1 \\
NM & NAM & 39·5 & 31·4 & 0 & 0 \\
GA & GAB & 32·6 & 26·2 & 0 & 0 \\
LS & LSO & 60·0 & 48·4 & 0 & 0 \\
CG & COG & 39·1 & 31·7 & 0 & 0 \\
ZW & ZWE & 64·7 & 52·9 & 0 & 0 \\
KIR & KIR & 53·1 & 43·5 & 0 & 0 \\
AZ & AZE & 17·9 & 14·7 & 1 & 1 \\
TJ & TJK & 28·1 & 23·5 & 0 & 1 \\
AM & ARM & 9·6 & 8·1 & 1 & 1 \\
KY & KGZ & 16·8 & 14·6 & 1 & 1 \\
ZA & ZAF & 35·1 & 31·3 & 0 & 0 \\
MNG & MNG & 13·4 & 12·0 & 1 & 1 \\
UZB & UZB & 13·4 & 12·1 & 1 & 1 \\
MB & MDA & 16·5 & 14·9 & 1 & 1 \\
UA & UKR & 7·9 & 7·4 & 1 & 1 \\
\end{longtable}
}
\end{landscape}

{\scriptsize
\setlength{\tabcolsep}{3pt}
\begin{longtable}{lrrrr}
\caption{Wagstaff decomposition of the wealth-related concentration index of under-5 mortality. Contributions sum exactly to the total index; the residual is the unexplained remainder and carries no interval. Data from 215 Demographic and Health Surveys and UNICEF Multiple Indicator Cluster Surveys, 79 low-income and middle-income countries, 2000--2024.}\label{tab:s_decomp}\\
\toprule
\textbf{Determinant} & \textbf{Contribution} & \textbf{Share (\%)} & \textbf{Share CI lower} & \textbf{Share CI upper} \\
\midrule
\endfirsthead
\multicolumn{5}{l}{\textit{Table~\ref*{tab:s_decomp} (continued)}}\\
\toprule
\textbf{Determinant} & \textbf{Contribution} & \textbf{Share (\%)} & \textbf{Share CI lower} & \textbf{Share CI upper} \\
\midrule
\endhead
\midrule
\multicolumn{5}{r}{\textit{Continued on next page}}\\
\endfoot
\bottomrule
\endlastfoot
Education & -0·0619178862729407 & 46·11616953683529 & 39·82651521306376 & 53·0921950890566 \\
Residence & -0·0310199681749977 & 23·10353594887813 & 17·80884847181877 & 34·178820921616804 \\
Residual & -0·0253200762229187 & 18·858281476769413 &  &  \\
Birth interval & -0·0101342868816698 & 7·5479723243436 & 6·1715845766657 & 10·294221523884616 \\
Birth order & -0·0043497118713424 & 3·2396462826747654 & 1·0377377375789434 & 4·459933455050847 \\
Maternal age & -0·0029616252079221 & 2·205805437075945 & 1·354809016135628 & 3·0204801126731025 \\
Child sex & 0·0001368864266277 & -0·1019524088698316 & -0·1737165895735945 & 0·0784739331672333 \\
Marital status & 0·0001459158836357 & -0·1086775087606001 & -0·4530913460731038 & 0·2389518303242562 \\
Decade trend & 0·0003478326894075 & -0·2590642581767809 & -0·6449086844543399 & 0·1905071604850251 \\
Birth type & 0·0008078952495472 & -0·6017168307699168 & -0·8471849057686892 & -0·2663566692102462 \\
\end{longtable}
}

{\scriptsize
\setlength{\tabcolsep}{3pt}
\begin{longtable}{L{4.8cm}L{1.8cm}R{1.45cm}R{1.65cm}R{1.65cm}R{1.55cm}R{1.35cm}}
\caption{Sensitivity of the attributable fractions to design choices. Each row is a refit of the same surface with exactly one choice changed, so rows are comparable to the primary and to each other. Data from 215 Demographic and Health Surveys and UNICEF Multiple Indicator Cluster Surveys, 79 low-income and middle-income countries, 2000--2024.}\label{tab:s_sensitivity}\\
\toprule
\textbf{Specification} & \textbf{Counterfactual} & \textbf{PAF (\%)} & \textbf{95\% CI lower} & \textbf{95\% CI upper} & \textbf{Births} & \textbf{Countries} \\
\midrule
\endfirsthead
\multicolumn{7}{l}{\textit{Table~\ref*{tab:s_sensitivity} (continued)}}\\
\toprule
\textbf{Specification} & \textbf{Counterfactual} & \textbf{PAF (\%)} & \textbf{95\% CI lower} & \textbf{95\% CI upper} & \textbf{Births} & \textbf{Countries} \\
\midrule
\endhead
\midrule
\multicolumn{7}{r}{\textit{Continued on next page}}\\
\endfoot
\bottomrule
\endlastfoot
Primary specification & education & 21·38 & 20·24 & 22·27 & 7652332 & 77 \\
Primary specification & joint & 32·2 & 30·94 & 33·15 & 7652332 & 77 \\
Primary specification & spacing & 13·36 & 12·65 & 13·94 & 7652332 & 77 \\
Survey weights removed & education & 20·77 & 19·71 & 21·69 & 7659170 & 77 \\
Survey weights removed & joint & 31·69 & 30·52 & 32·64 & 7659170 & 77 \\
Survey weights removed & spacing & 13·39 & 12·7 & 13·97 & 7659170 & 77 \\
Country fixed effects (not country-survey) & education & 20·98 & 19·88 & 21·85 & 7652332 & 77 \\
Country fixed effects (not country-survey) & joint & 31·82 & 30·58 & 32·74 & 7652332 & 77 \\
Country fixed effects (not country-survey) & spacing & 13·33 & 12·63 & 13·91 & 7652332 & 77 \\
Missing wealth as an explicit category & education & 22·66 & 21·49 & 23·55 & 8184578 & 79 \\
Missing wealth as an explicit category & joint & 33·43 & 32·2 & 34·37 & 8184578 & 79 \\
Missing wealth as an explicit category & spacing & 13·45 & 12·83 & 14·06 & 8184578 & 79 \\
Missing wealth imputed to poorest quintile & education & 22·67 & 21·5 & 23·56 & 8184578 & 79 \\
Missing wealth imputed to poorest quintile & joint & 33·43 & 32·2 & 34·37 & 8184578 & 79 \\
Missing wealth imputed to poorest quintile & spacing & 13·45 & 12·83 & 14·06 & 8184578 & 79 \\
Missing wealth imputed to richest quintile & education & 22·68 & 21·51 & 23·57 & 8184578 & 79 \\
Missing wealth imputed to richest quintile & joint & 33·44 & 32·21 & 34·38 & 8184578 & 79 \\
Missing wealth imputed to richest quintile & spacing & 13·45 & 12·83 & 14·06 & 8184578 & 79 \\
DHS surveys only (MICS excluded) & education & 21·68 & 20·57 & 22·62 & 7329759 & 66 \\
DHS surveys only (MICS excluded) & joint & 32·44 & 31·15 & 33·44 & 7329759 & 66 \\
DHS surveys only (MICS excluded) & spacing & 13·32 & 12·53 & 13·94 & 7329759 & 66 \\
Countries weighted by UN IGME live births & education & 21·42 & 19·71 & 22·76 & 7652332 & 77 \\
Countries weighted by UN IGME live births & joint & 32·82 & 30·79 & 34·8 & 7652332 & 77 \\
Countries weighted by UN IGME live births & spacing & 14·07 & 12·91 & 15·38 & 7652332 & 77 \\
Complete-case on all exposures & education & 21·64 & 20·56 & 22·54 & 7570587 & 76 \\
Complete-case on all exposures & joint & 32·46 & 31·23 & 33·45 & 7570587 & 76 \\
Complete-case on all exposures & spacing & 13·39 & 12·61 & 14·02 & 7570587 & 76 \\
\end{longtable}
}
\noindent\begin{minipage}{\linewidth}\footnotesize\begin{description}
\item Survey weighting, the fixed-effect level, and the handling of missing wealth are the design choices most likely to be questioned. Missing wealth is complete-case in the primary analysis; the two imputation rows bound it by assigning every missing record first to the poorest and then to the richest quintile, and the explicit-category row retains missingness as its own level. The DHS-only row drops all 16 MICS waves. Confidence intervals are uncapped country-cluster percentile bootstraps over 1000 resamples, computed identically for every specification.
\end{description}\end{minipage}\par\vspace{1ex}

{\scriptsize
\setlength{\tabcolsep}{3pt}
\begin{longtable}{L{1.9cm}L{5.0cm}R{1.5cm}R{1.5cm}R{1.4cm}R{1.4cm}R{1.5cm}}
\caption{Ablation grid: how far the joint attributable fraction depends on the adjustment set and on the counterfactual definition. The preceding table varies fit-level design choices; this one varies what the model controlled for and how ambitious the imagined policy was. Data from 215 Demographic and Health Surveys and UNICEF Multiple Indicator Cluster Surveys, 79 low-income and middle-income countries, 2000--2024.}\label{tab:s_ablation}\\
\toprule
\textbf{Axis} & \textbf{Specification} & \textbf{Births} & \textbf{Education PAF (\%)} & \textbf{Joint PAF (\%)} & \textbf{Spacing PAF (\%)} & \textbf{$\Delta$ joint (pp)} \\
\midrule
\endfirsthead
\multicolumn{7}{l}{\textit{Table~\ref*{tab:s_ablation} (continued)}}\\
\toprule
\textbf{Axis} & \textbf{Specification} & \textbf{Births} & \textbf{Education PAF (\%)} & \textbf{Joint PAF (\%)} & \textbf{Spacing PAF (\%)} & \textbf{$\Delta$ joint (pp)} \\
\midrule
\endhead
\midrule
\multicolumn{7}{r}{\textit{Continued on next page}}\\
\endfoot
\bottomrule
\endlastfoot
adjustment set & Child block dropped (sex, multiple birth, birth order) & 7652332 & 21·9 & 31·9 & 12·41 & -0·3 \\
adjustment set & Marital status dropped & 7652332 & 21·33 & 32·16 & 13·36 & -0·04 \\
adjustment set & Urban/rural residence dropped & 7652332 & 21·52 & 32·33 & 13·36 & 0·13 \\
adjustment set & Maternal age block dropped & 7652332 & 22·28 & 33·26 & 13·7 & 1·06 \\
adjustment set & Birth-period block dropped & 7652332 & 26·13 & 36·5 & 13·58 & 4·3 \\
adjustment set & Household wealth dropped (education fraction becomes total-effect) & 7652332 & 28·51 & 38·45 & 13·41 & 6·25 \\
counterfactual definition & Education: no schooling raised to primary only & 7652332 & 6·09 & 18·74 & 13·36 & -13·46 \\
counterfactual definition & Spacing: only intervals $<$12 mo shifted & 7652332 & 21·38 & 22·47 & 1·35 & -9·73 \\
counterfactual definition & Spacing: only intervals $<$18 mo shifted & 7652332 & 21·38 & 26·01 & 5·72 & -6·19 \\
counterfactual definition & Primary definition (to secondary; intervals $<$24 mo to 24-47 mo) & 7652332 & 21·38 & 32·2 & 13·36 & 0·0 \\
counterfactual definition & Spacing: intervals $<$24 mo raised to 48+ mo & 7652332 & 21·38 & 37·31 & 19·86 & 5·11 \\
counterfactual definition & Education: below higher raised to higher & 7652332 & 37·37 & 46·23 & 13·36 & 14·03 \\
\end{longtable}
}
\noindent\begin{minipage}{\linewidth}\footnotesize\begin{description}
\item Adjustment-set rows refit the surface with one covariate block removed; the shifted exposures themselves are never dropped, because the counterfactual is defined as a move between their levels. Dropping household wealth reproduces the wealth-unadjusted education fraction of 28$\cdot$51\% reported in eTable~\ref{tab:s_mediation}, by an independent route. Contract rows hold the fitted surface fixed and vary only the additive logit shift, so they need no refit. The joint fraction moves further with the ambition of the imagined policy ($-$13$\cdot$5 to $+$14$\cdot$0 percentage points) than with the adjustment set ($-$0$\cdot$3 to $+$6$\cdot$3), and most of the latter is the wealth and birth-period blocks, which sit on the pathway from schooling to survival rather than confounding it. Point estimates only: these are comparative design quantities, and the primary row's interval is in Table 2 of the manuscript. Re-binning the 24-month interval threshold is not included; that constant is shared by the model's category definitions and the counterfactual, so varying it is a separate analysis rather than an ablation of this one.
\end{description}\end{minipage}\par\vspace{1ex}

{\scriptsize
\setlength{\tabcolsep}{3pt}
\begin{longtable}{lrrrrr}
\caption{E-values for the primary adjusted odds ratios: the minimum strength of association, on the risk-ratio scale, that an unmeasured confounder would need with both the exposure and under-5 mortality to explain away the observed association. Data from 215 Demographic and Health Surveys and UNICEF Multiple Indicator Cluster Surveys, 79 low-income and middle-income countries, 2000--2024.}\label{tab:s_evalues}\\
\toprule
\textbf{Model term} & \textbf{aOR} & \textbf{95\% CI lower} & \textbf{95\% CI upper} & \textbf{E-value (point)} & \textbf{E-value (CI limit)} \\
\midrule
\endfirsthead
\multicolumn{6}{l}{\textit{Table~\ref*{tab:s_evalues} (continued)}}\\
\toprule
\textbf{Model term} & \textbf{aOR} & \textbf{95\% CI lower} & \textbf{95\% CI upper} & \textbf{E-value (point)} & \textbf{E-value (CI limit)} \\
\midrule
\endhead
\midrule
\multicolumn{6}{r}{\textit{Continued on next page}}\\
\endfoot
\bottomrule
\endlastfoot
birth\_type\_Multiple & 4·453 & 3·8 & 5·219 & 8·37 & 7·06 \\
bi\_model\_cat\_$<$24 mo & 1·86 & 1·758 & 1·969 & 3·12 & 2·91 \\
bi\_model\_cat\_48+ mo & 0·634 & 0·596 & 0·675 & 2·53 & 2·33 \\
ma\_cat\_$<$20 & 1·354 & 1·329 & 1·378 & 2·05 & 1·99 \\
edu\_cat\_Secondary & 0·673 & 0·652 & 0·695 & 2·34 & 2·23 \\
edu\_cat\_Higher & 0·518 & 0·483 & 0·555 & 3·27 & 3·0 \\
urban\_cat\_Urban & 0·947 & 0·922 & 0·973 & 1·3 & 1·2 \\
wq\_cat\_Q5 & 0·543 & 0·49 & 0·602 & 3·09 & 2·71 \\
\end{longtable}
}
\noindent\begin{minipage}{\linewidth}\footnotesize\begin{description}
\item Odds ratios are used as risk-ratio approximations, which is conservative for an outcome of this rarity. The CI-limit E-value applies to whichever confidence limit lies closer to the null. Larger values indicate an association more resistant to unmeasured confounding.
\end{description}\end{minipage}\par\vspace{1ex}

{\scriptsize
\setlength{\tabcolsep}{3pt}
\begin{longtable}{L{5.0cm}R{1.8cm}R{1.8cm}R{1.8cm}L{4.8cm}}
\caption{Propagating UN IGME's own uncertainty into the avertable-burden headline. The reported 1$\cdot$08 million avertable deaths per year previously carried only the joint PAF's bootstrap interval, treating the UN IGME 2024 death counts it is multiplied by as known exactly; UN IGME instead publishes a 90\% uncertainty interval for those counts, which is combined here under two explicit regimes. Data from 215 Demographic and Health Surveys and UNICEF Multiple Indicator Cluster Surveys, 79 low-income and middle-income countries, 2000--2024.}\label{tab:s_igme_uncertainty}\\
\toprule
\textbf{Quantity} & \textbf{Value} & \textbf{Lower} & \textbf{Upper} & \textbf{Basis} \\
\midrule
\endfirsthead
\multicolumn{5}{l}{\textit{Table~\ref*{tab:s_igme_uncertainty} (continued)}}\\
\toprule
\textbf{Quantity} & \textbf{Value} & \textbf{Lower} & \textbf{Upper} & \textbf{Basis} \\
\midrule
\endhead
\midrule
\multicolumn{5}{r}{\textit{Continued on next page}}\\
\endfoot
\bottomrule
\endlastfoot
Contemporary joint PAF (survival primary) & 25·11 & 22·72 & 27·58 & bootstrap (B=1000), PAF uncertainty only \\
UN IGME 2024 under-5 deaths, 77 crosswalked countries & 4282677·0 & 3412475·0 & 5457917·0 & UN IGME published 90\% uncertainty interval, summed across countries \\
Avertable deaths/year, PAF uncertainty only (as previously reported) & 1075380·0 & 973024·0 & 1181162·0 & PAF bootstrap CI x fixed IGME point estimate \\
Avertable deaths/year, PAF + IGME uncertainty, independent regime & 1075380·0 & 798289·0 & 1352471·0 & relative SEs combined in quadrature (Gaussian approx, 90\% level) \\
Avertable deaths/year, PAF + IGME uncertainty, comonotonic regime & 1075380·0 & 775314·0 & 1505294·0 & explicit worst case: both bounds hit simultaneously, not a probability interval \\
\end{longtable}
}
\noindent\begin{minipage}{\linewidth}\footnotesize\begin{description}
\item Point estimates are unchanged throughout; only the reported interval widens. Independent assumes the joint PAF's bootstrap uncertainty and UN IGME's death-count uncertainty are uncorrelated and combines their relative standard errors in quadrature at the 90\% level, matching UN IGME's own interval convention. Comonotonic is an explicit worst case, not a probability statement: both quantities at their bound simultaneously. Under either regime the interval remains compatible with the reported point estimate.
\end{description}\end{minipage}\par\vspace{1ex}

\begin{landscape}
{\tiny
\setlength{\tabcolsep}{2pt}
\begin{longtable}{L{2.5cm}L{1.7cm}L{1.3cm}C{0.8cm}L{0.95cm}L{1.1cm}L{2.15cm}C{0.9cm}R{0.95cm}R{0.95cm}R{0.95cm}}
\caption{Measurement provenance and timing of every harmonised model variable. Data from 215 Demographic and Health Surveys and UNICEF Multiple Indicator Cluster Surveys, 79 low-income and middle-income countries, 2000--2024.}\label{tab:s_provenance}\\
\toprule
\textbf{Variable} & \textbf{Label} & \textbf{Timing} & \textbf{Known at birth} & \textbf{DHS source} & \textbf{MICS source} & \textbf{Harmonisation} & \textbf{In model} & \textbf{Miss. (\%)} & \textbf{Miss. DHS (\%)} & \textbf{Miss. MICS (\%)} \\
\midrule
\endfirsthead
\multicolumn{11}{l}{\textit{Table~\ref*{tab:s_provenance} (continued)}}\\
\toprule
\textbf{Variable} & \textbf{Label} & \textbf{Timing} & \textbf{Known at birth} & \textbf{DHS source} & \textbf{MICS source} & \textbf{Harmonisation} & \textbf{In model} & \textbf{Miss. (\%)} & \textbf{Miss. DHS (\%)} & \textbf{Miss. MICS (\%)} \\
\midrule
\endhead
\midrule
\multicolumn{11}{r}{\textit{Continued on next page}}\\
\endfoot
\bottomrule
\endlastfoot
child\_male & Child sex & At birth & 1 & b4 & BH3 & Male=1, female=0; DHS b4 and MICS BH3 recoded to a common indicator, MICS non-response set missing. & 1 & 0·0 & 0·0 & 0·0 \\
multiple\_birth & Multiple birth & At birth & 1 & b0 & BH2 & Any multiple birth=1, singleton=0. & 1 & 0·0 & 0·0 & 0·0 \\
birth\_order & Birth order & At birth & 1 & bord & brthord & Integer order. MICS truncates at 4 or more, coarsening the parity contrast for the 11 MICS-only countries. & 1 & 0·0 & 0·0 & 0·0 \\
birth\_interval\_months & Preceding birth interval & At birth & 1 & b11 & birthint (MICS6/7 ordinal) / raw months (MICS5) & Months since the preceding birth; undefined for first births, which are modelled as their own state rather than missing. MICS6/7 ordinal categories mapped to category midpoints. & 1 & 32·02 & 32·02 & 31·94 \\
maternal\_age\_at\_birth & Maternal age at birth & Derived at birth & 1 & v012 and b3 (via century-month codes) & magebrt (ordinal, midpoint-mapped) & Age at interview minus years since the birth, clamped to 10-55. Refers to the birth, but is reconstructed from an interview-reported age. & 1 & 0·01 & 0·01 & 0·0 \\
edu\_level & Maternal education & At interview & 0 & v106 & welevel & Highest level attended (none/primary/secondary/higher); post-secondary sub-categories collapsed to higher. Recorded at interview: schooling completed after the index birth is counted, so this is a proxy for education at the birth. & 1 & 0·6 & 0·62 & 0·0 \\
currently\_married & Current marital status & At interview & 0 & v501 & MSTATUS & Married or cohabiting=1. Explicitly a *current* status; union formation and dissolution after the birth are not distinguishable. & 1 & 0·0 & 0·0 & 0·01 \\
wealth\_quintile & Household wealth quintile & At interview & 0 & v190 & windex5 & Survey-specific asset-index quintile, so quintiles are relative within each survey and measured at interview, not at the birth. & 1 & 6·51 & 6·78 & 0·0 \\
urban & Urban residence & At interview & 0 & v025 & HH6 & Urban=1, rural=0, at the interview household. Migration between the birth and the interview is not observed. & 1 & 0·16 & 0·0 & 4·17 \\
hh\_members & Household size & At interview & 0 & v136 & not harmonised & Present in the DHS extract but absent from the harmonised analysis file, so it is NOT a model feature and is listed here only for completeness. & 0 &  &  &  \\
\end{longtable}
}
\end{landscape}
\noindent\begin{minipage}{\linewidth}\footnotesize\begin{description}
\item Timing is the field on which the labelling of this analysis turns. Five model variables are fixed at or before the index birth; maternal age at birth is reconstructed from century-month codes and refers to the birth. Four (maternal education, current marital status, household wealth quintile, and urban residence) are recorded at the survey interview and are used as proxies for their value at the birth, because DHS and MICS do not record them for each earlier birth. Household size appears for completeness: it is present in the DHS extract but not in the harmonised analysis file, and is not a model feature. Missingness for the preceding birth interval is dominated by first births, for which the interval is undefined by design and modelled as its own state rather than as missing data. ``Miss.'' columns give the percentage of the analysis cohort with the variable missing, overall and within each survey programme; ``In model'' and ``Known at birth'' are 1/0 indicators.
\end{description}\end{minipage}\par\vspace{1ex}

{\scriptsize
\setlength{\tabcolsep}{3pt}
\begin{longtable}{L{2.6cm}R{2.4cm}R{2.9cm}R{2.1cm}R{2.1cm}R{2.0cm}}
\caption{Contemporary attributable fractions: the survival surface re-standardised to the joint exposure distribution of 2018--2024 births. Exposure prevalences, cohort sizes and bootstrap settings are identical across scenarios and are given in the note rather than repeated per row. Data from 215 Demographic and Health Surveys and UNICEF Multiple Indicator Cluster Surveys, 79 low-income and middle-income countries, 2000--2024.}\label{tab:s_recentdecade_survival}\\
\toprule
\textbf{Counterfactual} & \textbf{PAF, pooled exposures (\%)} & \textbf{PAF, 2018--24 exposures (\%)} & \textbf{95\% CI lower} & \textbf{95\% CI upper} & \textbf{Change} \\
\midrule
\endfirsthead
\multicolumn{6}{l}{\textit{Table~\ref*{tab:s_recentdecade_survival} (continued)}}\\
\toprule
\textbf{Counterfactual} & \textbf{PAF, pooled exposures (\%)} & \textbf{PAF, 2018--24 exposures (\%)} & \textbf{95\% CI lower} & \textbf{95\% CI upper} & \textbf{Change} \\
\midrule
\endhead
\midrule
\multicolumn{6}{r}{\textit{Continued on next page}}\\
\endfoot
\bottomrule
\endlastfoot
education & 20·11 & 16·87 & 14·52 & 19·4 & -3·25 \\
spacing & 12·84 & 9·87 & 8·15 & 10·93 & -2·97 \\
joint & 30·47 & 25·11 & 22·72 & 27·58 & -5·36 \\
\end{longtable}
}
\noindent\begin{minipage}{\linewidth}\footnotesize\begin{description}
\item Only exposure prevalence changes: the monthly-hazard model is the published primary surface, and its standardisation population is importance-weighted so that the joint education-by-spacing cell distribution matches that of 2018--2024 births. No association is refitted, and no recent-birth weight falls in an exposure cell the cohort does not support. The pooled column reproduces the published survival PAFs exactly, which is the check that the re-standardisation is doing only what it claims.
\item Every row is the discrete-time survival (primary) estimand and shares the same standardisation inputs, which are therefore reported once here instead of per row: 9,960,571 analysis births across 77 countries, of which 394,291 were born in 2018--2024; below-secondary maternal education falls from 65\textperiodcentered 3\% of births at pooled exposures to 49\textperiodcentered 3\% at 2018--2024 exposures, and short (under 24-month) preceding intervals from 20\textperiodcentered 2\% to 14\textperiodcentered 5\%. Intervals are uncapped country-cluster percentile bootstraps over 1000 resamples, and 0\textperiodcentered 0\% of the recent-birth reweighting falls in exposure cells the cohort does not support.
\end{description}\end{minipage}\par\vspace{1ex}

\clearpage
\section{Extended Figures}

\begin{figure}[!htbp]
\centering
\includegraphics[width=0.95\textwidth]{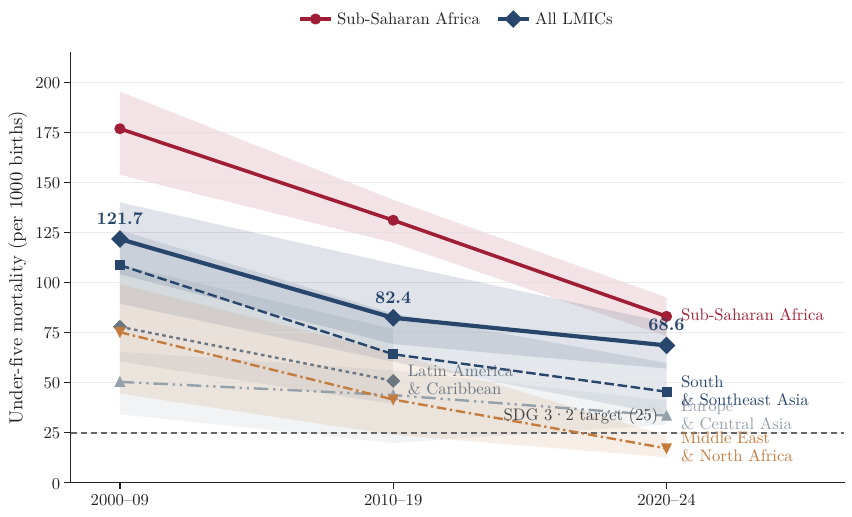}
\caption{Under-5 mortality among birth histories recorded in each survey period, by study geographic region, exact $\geq$60-month follow-up cohort. These are estimates from birth histories collected in surveys fielded in each period, not synthetic-cohort period rates, and are not comparable with UN IGME period estimates: a survey fielded in 2020--2024 reports births from many preceding years. Shaded ribbons are 95\% confidence intervals from 500 country-cluster bootstrap replications and the dashed line marks the SDG 3\textperiodcentered 2 target of 25 per 1000. Latin America and the Caribbean contributed no surveys to 2020--2024 and is labelled at its last observed decade. The number of contributing countries falls from 53 in the first period to 28 in the last, so part of the apparent decline reflects changing country composition; the tabulated values are in eTable~\ref{tab:s_trends}. Data from 215 Demographic and Health Surveys and UNICEF Multiple Indicator Cluster Surveys, 79 low-income and middle-income countries, 2000--2024.}\label{fig:ef_burden_decline}
\end{figure}

\begin{figure}[!htbp]
\centering
\includegraphics[width=0.95\textwidth]{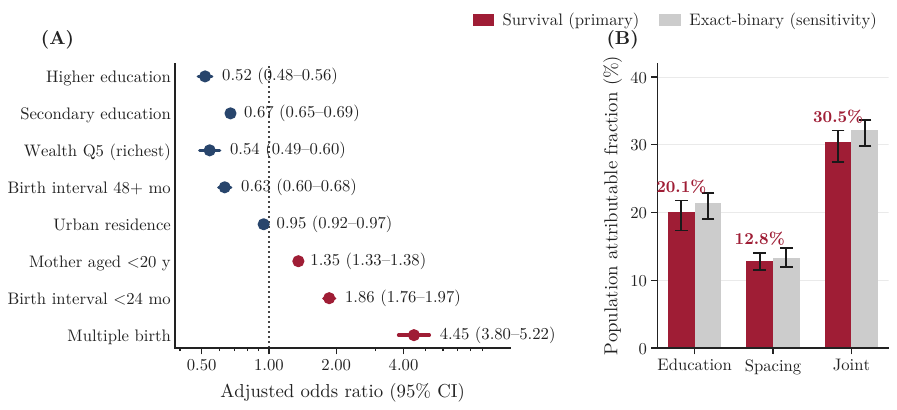}
\caption{Adjusted odds ratios for the baseline determinants of under-5 mortality (panel A) and pooled population attributable fractions under the policy-eligible counterfactuals (panel B). Panel A plots the same pooled estimates tabulated in Table~\ref{tab:t1_determinants} and is provided for readers who prefer the graphical form; points are maroon where the 95\% CI excludes the null and the odds ratio exceeds 1, navy where it excludes the null and the odds ratio is below 1. Confidence intervals use a country-clustered robust (sandwich) variance estimator over the 77 contributing countries. Panel B shows the primary discrete-time survival estimand against the exact-binary sensitivity analysis, both at pooled 2000--2024 exposures. Data from 215 Demographic and Health Surveys and UNICEF Multiple Indicator Cluster Surveys, 79 low-income and middle-income countries, 2000--2024.}\label{fig:ef_determinants}
\end{figure}

\begin{figure}[!htbp]
\centering
\includegraphics[width=0.95\textwidth]{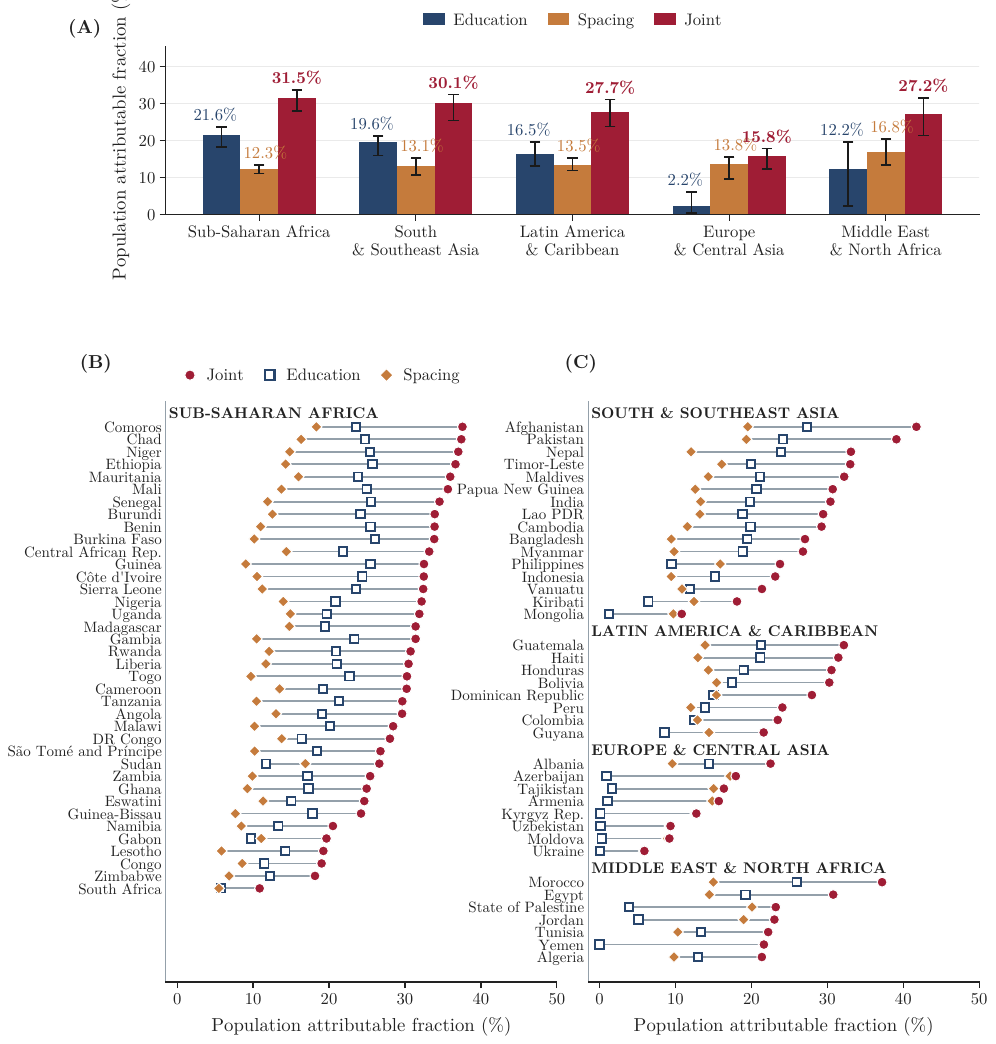}
\caption{Regional and country-resolved population attributable fractions under the policy-eligible counterfactuals. Panel A gives the regional fractions, which in the main text appear as the separately estimated regional subtotal rows of Table~\ref{tab:t2_master_country}; panels B and C resolve the education, spacing, and joint fractions to each of the 77 countries with complete-wealth estimates, grouped by study geographic region, as a visual companion to the tabulated country values in Table~\ref{tab:t2_master_country}. Every value is from the primary discrete-time survival surface, each country (and region) at its own observed exposure distribution, the basis of Figure~\ref{fig:paf}; regional whiskers are country-cluster refit bootstrap intervals. Nicaragua and Viet Nam appear in the survey inventory but have no complete-wealth PAF estimate. Data from 215 Demographic and Health Surveys and UNICEF Multiple Indicator Cluster Surveys, 79 low-income and middle-income countries, 2000--2024.}\label{fig:ef_country_paf}
\end{figure}

\begin{figure}[!htbp]
\centering
\includegraphics[width=0.95\textwidth]{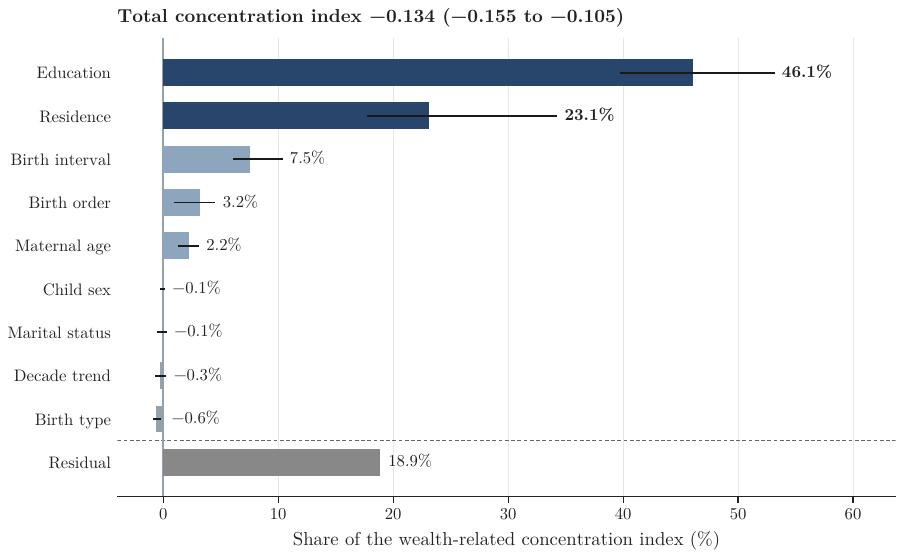}
\caption{Decomposition of wealth-related inequality in under-5 mortality. Wagstaff-type decomposition of the wealth-related concentration index on the exact $\geq$60-month follow-up cohort, with wealth as the ranking variable and excluded from the predictors. Bars give each determinant's share of the total index and whiskers are 95\% country-cluster bootstrap intervals. The residual, shown in grey below the rule, is the part of the gradient the decomposition does not explain and is not a determinant contribution. Four factors carry shares below 1\% in the opposite direction; they are retained for completeness. The outcome is binary with a mean risk of 8\textperiodcentered 9\% on the complete-wealth cohort, so the standard index cannot attain $\pm$1: the Wagstaff-normalised index is $-$0\textperiodcentered 147 ($-$0\textperiodcentered 168 to $-$0\textperiodcentered 117) and the Erreygers-corrected index $-$0\textperiodcentered 048 ($-$0\textperiodcentered 059 to $-$0\textperiodcentered 040), so the conclusion does not depend on the normalisation. These are descriptive contributions to a measured gradient, not causal shares. Per-country indices are in Table~\ref{tab:t3_master_equity}. Data from 215 Demographic and Health Surveys and UNICEF Multiple Indicator Cluster Surveys, 79 low-income and middle-income countries, 2000--2024.}\label{fig:ef_inequality}
\end{figure}

\begin{figure}[!htbp]
\centering
\includegraphics[width=0.98\textwidth]{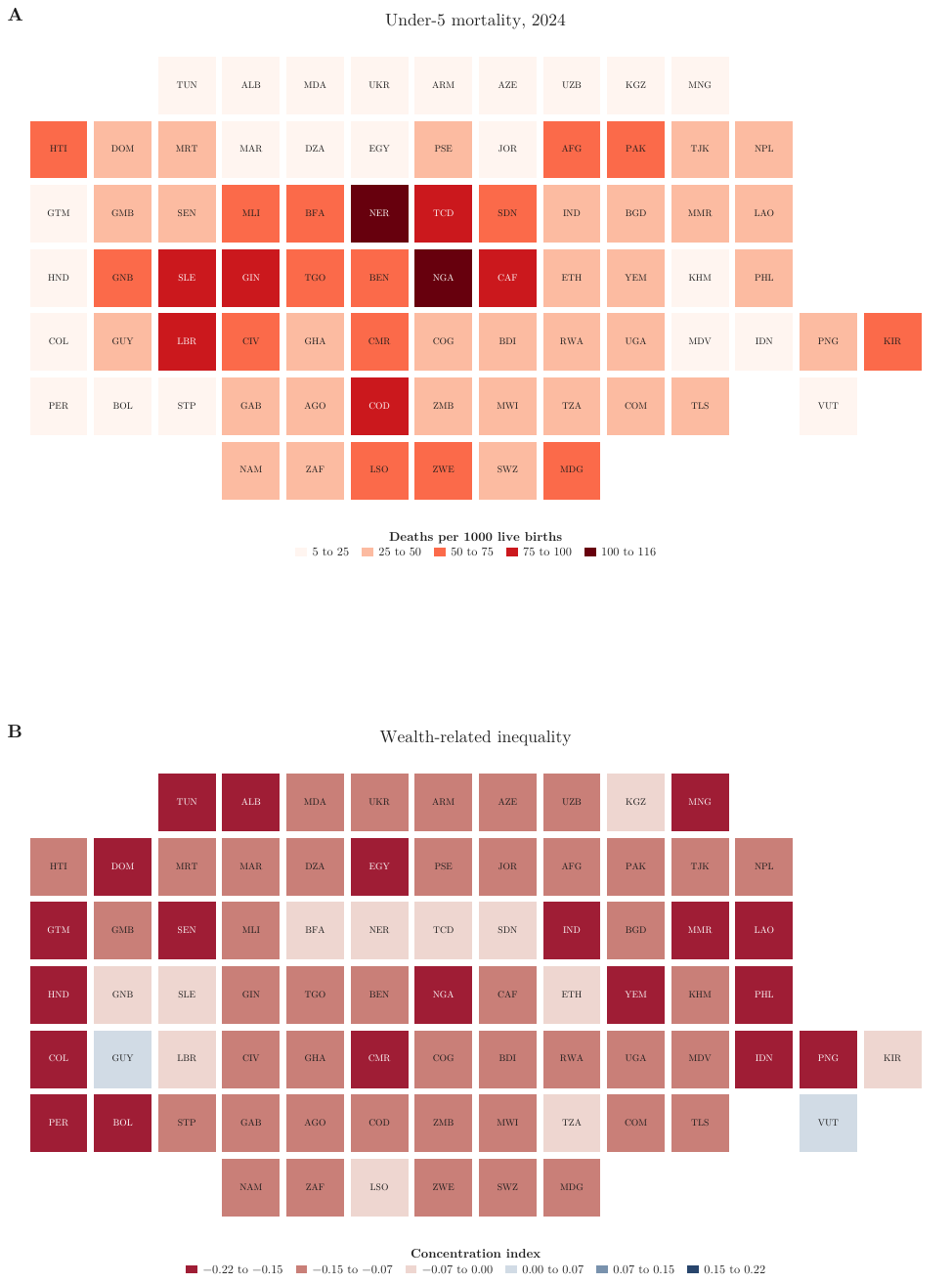}
\caption{Under-5 mortality and wealth-related inequality for every studied country, as a tile grid. Each square is one of the 77 countries with a complete-wealth estimate, labelled with its ISO3 code and coloured on the same class boundaries used throughout. \textbf{(A)} Estimated under-5 mortality in 2024 per 1000 live births, classified at the SDG 3\textperiodcentered 2 target of 25 and its multiples. \textbf{(B)} The wealth-related concentration index on a diverging scale centred at zero; deeper red is a steeper concentration of mortality among poorer households, and the countries on the blue side are those where mortality is instead concentrated among richer households. Squares are placed to approximate each country's position, by minimising total displacement from its true centroid, but the layout is schematic: positions are approximate, areas are equal by construction, and neither should be read as geography. Equal areas are the point of the display. On a conventional map the smallest countries here, among them Comoros, Maldives and S\~{a}o Tom\'{e} and Pr\'{i}ncipe, render below one square point and cannot be labelled at all, and Kiribati, whose islands straddle the antimeridian, cannot be framed with the rest. Data from 215 DHS and UNICEF MICS surveys, 79 countries, 2000--2024.}
\label{fig:worldmaps}
\end{figure}

\begin{landscape}
\begin{figure}[p]
\centering
\includegraphics[width=\linewidth]{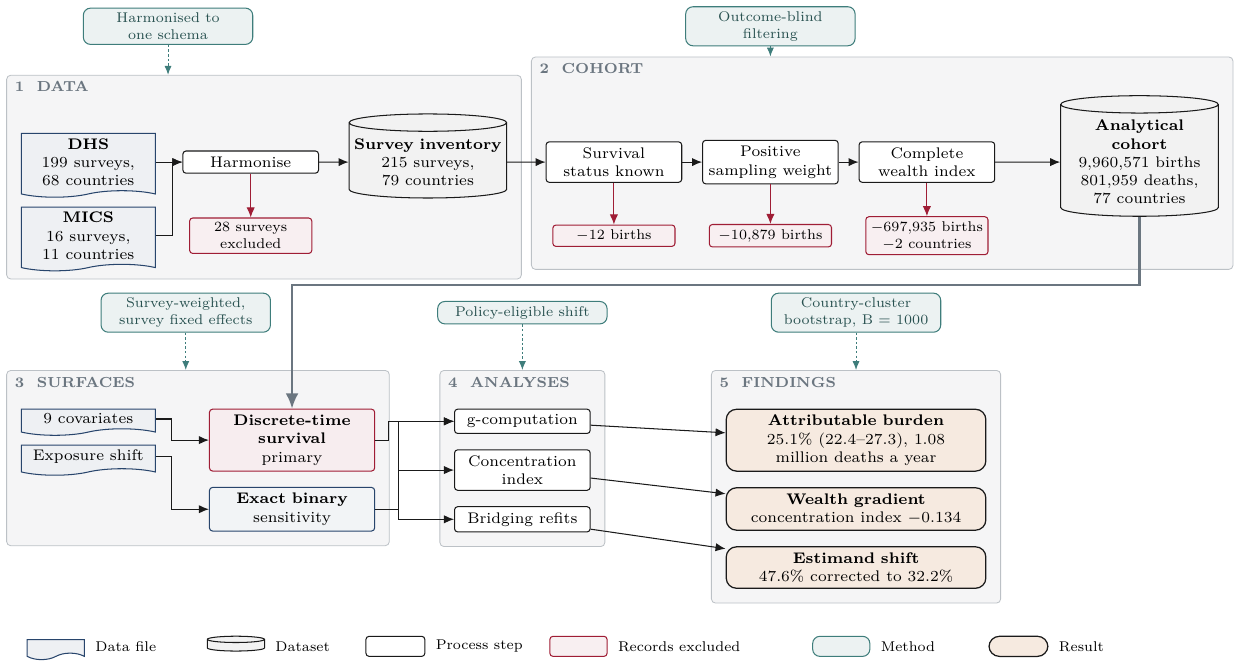}
\caption{Study design: from two survey programmes to three estimands. Shapes denote type: wavy-edged tiles are data inputs, cylinders assembled datasets, plain boxes processing steps, maroon boxes the records leaving the cohort, green chips the method applied in that phase, and rounded tiles the results. \textbf{(1)} Demographic and Health Surveys (DHS) and UNICEF Multiple Indicator Cluster Surveys (MICS) are harmonised to one schema, MICS admitted only for countries DHS never reached, so no country supplies data from both. \textbf{(2)} Three filters build the analytical cohort; none is applied to the outcome, so the restrictions cannot select on death. \textbf{(3)} Two surfaces are fitted to that cohort, differing in how the five-year rule is met: the primary discrete-time survival model censors, the exact-binary model restricts to births with at least 60 months of observed follow-up. \textbf{(4)} The attributable-burden analysis runs on both surfaces; the inequality and estimand-shift analyses run on the exact-binary cohort only. \textbf{(5)} All three results are conditional counterfactual quantities, contingent on fully achieving the stated shifts, not projected programme effects; each is reproduced from the tables cited in the Results. Data from 215 Demographic and Health Surveys and UNICEF Multiple Indicator Cluster Surveys, 79 low-income and middle-income countries, 2000--2024.}\label{fig:ef_design}
\end{figure}
\end{landscape}

\clearpage
\section*{Evidence registry}
The file \texttt{evidence\_registry.csv} accompanying this appendix maps every numerical claim in the manuscript to its source file and the script that produced it, to facilitate independent verification.

\clearpage
\section*{Master country tables}
Per-country results for all 77 countries with estimable counterfactuals: attributable fractions with their intervals and avertable deaths, then wealth-related inequality. The main text reports the pooled estimates and the 15 highest-burden countries.

\begin{landscape}
\begingroup\scriptsize
\setlength{\tabcolsep}{2pt}\renewcommand{\arraystretch}{1.10}
\setlength\LTleft{\fill}\setlength\LTright{\fill}
\setlength{\LTcapwidth}{\linewidth}

\endgroup
\end{landscape}

\begin{landscape}
\begingroup\scriptsize
\setlength{\tabcolsep}{2pt}\renewcommand{\arraystretch}{1.10}
\setlength\LTleft{\fill}\setlength\LTright{\fill}
\setlength{\LTcapwidth}{\linewidth}
\begin{longtable}{@{}>{\raggedright\arraybackslash}p{3.2cm}>{\raggedleft\arraybackslash}p{1.9cm}>{\raggedleft\arraybackslash}p{1.9cm}>{\raggedleft\arraybackslash}p{1.9cm}>{\raggedleft\arraybackslash}p{1.8cm}>{\raggedleft\arraybackslash}p{4.1cm}>{\raggedleft\arraybackslash}p{1.8cm}>{\raggedleft\arraybackslash}p{1.8cm}>{\raggedleft\arraybackslash}p{1.8cm}>{\raggedleft\arraybackslash}p{1.9cm}@{}}
\caption{Wealth-related inequality in under-5 mortality, all 77 countries with
estimable counterfactuals, grouped by study geographic region and ordered within
region from the steepest pro-poor gradient to the shallowest.}\label{tab:t3_master_equity}\\
\toprule
Country & \shortstack[r]{Births\\analysed} & \shortstack[r]{U5M/1000\\poorest (Q1)} & \shortstack[r]{U5M/1000\\richest (Q5)} & \shortstack[r]{Ratio\\Q1:Q5} & \shortstack[r]{Concentration index\\(95\% CI)} & \shortstack[r]{Index\\2000s} & \shortstack[r]{Index\\2010s} & \shortstack[r]{Index\\2020s} & \shortstack[r]{SII per\\1000} \\
\midrule
\endfirsthead
\multicolumn{10}{@{}l}{\textit{(continued)}}\\
\toprule
Country & \shortstack[r]{Births\\analysed} & \shortstack[r]{U5M/1000\\poorest (Q1)} & \shortstack[r]{U5M/1000\\richest (Q5)} & \shortstack[r]{Ratio\\Q1:Q5} & \shortstack[r]{Concentration index\\(95\% CI)} & \shortstack[r]{Index\\2000s} & \shortstack[r]{Index\\2010s} & \shortstack[r]{Index\\2020s} & \shortstack[r]{SII per\\1000} \\
\midrule
\endhead
\midrule
\multicolumn{10}{r}{\textit{continued on next page}}\\
\endfoot
\bottomrule
\multicolumn{10}{@{}p{24.0cm}@{}}{\footnotesize
Survey-weighted under-5 mortality per 1000 births in the poorest (Q1) and richest
(Q5) within-survey household-wealth quintile, their ratio (values $>$1 indicate
higher mortality among the poorest), and the wealth concentration index. The index
runs from $-$1 (mortality entirely among the poorest) through 0 (no wealth
gradient) to $+$1; negative values denote the expected pro-poor pattern. Mortality
was concentrated among poorer households in 75 of 77 countries, and in 73
the upper confidence bound also lay below zero.
Because the outcome is binary with a pooled mean risk of 8\textperiodcentered 9\%,
the standard index cannot attain $\pm$1; the pooled Wagstaff-normalised and
Erreygers-corrected values are reported in eFigure~\ref{fig:ef_inequality}.
The index uses the same grouped (midpoint) fractional wealth rank as the pooled
Wagstaff decomposition, so country and pooled values are directly comparable.
Country 95\% CIs are nonparametric percentile bootstraps (300 within-country record
resamples) and are not constrained to be symmetric about the point estimate.
Decade columns give the index among births recorded in surveys fielded in that
decade and are blank where a country contributed no survey to it; they are not
period rates. SII is the slope index of inequality, the modelled absolute
difference in under-5 mortality per 1000 between the top and bottom of the wealth
rank, so negative values again denote higher mortality among the poorest.
Estimates are complete-case on the wealth index. Study geographic regions are
analytic groupings defined for this study, not the WHO regional classification.
Q1\,=\,poorest wealth quintile. Q5\,=\,richest wealth quintile.
U5M\,=\,under-5 mortality. CI\,=\,confidence interval. SII\,=\,slope index of
inequality. Data from 215 Demographic and Health Surveys and UNICEF Multiple Indicator Cluster Surveys, 79 low-income and middle-income countries, 2000--2024.}\\
\endlastfoot
\multicolumn{10}{@{}l}{\textbf{Sub-Saharan Africa}}\\
Nigeria & 351{,}875 & 219\textperiodcentered 5 & 72\textperiodcentered 6 & 3\textperiodcentered 03 & $-$0\textperiodcentered 189 ($-$0\textperiodcentered 193, $-$0\textperiodcentered 184) & $-$0\textperiodcentered 165 & $-$0\textperiodcentered 200 & $-$0\textperiodcentered 190 & $-$188\textperiodcentered 2 \\
Senegal & 183{,}820 & 135\textperiodcentered 1 & 53\textperiodcentered 2 & 2\textperiodcentered 54 & $-$0\textperiodcentered 161 ($-$0\textperiodcentered 171, $-$0\textperiodcentered 151) & $-$0\textperiodcentered 182 & $-$0\textperiodcentered 157 & $-$0\textperiodcentered 147 & $-$99\textperiodcentered 3 \\
Cameroon & 76{,}209 & 180\textperiodcentered 6 & 71\textperiodcentered 4 & 2\textperiodcentered 53 & $-$0\textperiodcentered 159 ($-$0\textperiodcentered 173, $-$0\textperiodcentered 149) & $-$0\textperiodcentered 153 & $-$0\textperiodcentered 161 & .. & $-$130\textperiodcentered 4 \\
Togo & 19{,}285 & 149\textperiodcentered 4 & 61\textperiodcentered 5 & 2\textperiodcentered 43 & $-$0\textperiodcentered 140 ($-$0\textperiodcentered 162, $-$0\textperiodcentered 118) & .. & $-$0\textperiodcentered 140 & .. & $-$99\textperiodcentered 6 \\
Madagascar & 86{,}721 & 129\textperiodcentered 6 & 62\textperiodcentered 6 & 2\textperiodcentered 07 & $-$0\textperiodcentered 133 ($-$0\textperiodcentered 149, $-$0\textperiodcentered 119) & $-$0\textperiodcentered 144 & .. & $-$0\textperiodcentered 107 & $-$82\textperiodcentered 9 \\
Comoros & 8{,}347 & 68\textperiodcentered 3 & 27\textperiodcentered 4 & 2\textperiodcentered 49 & $-$0\textperiodcentered 131 ($-$0\textperiodcentered 179, $-$0\textperiodcentered 080) & .. & $-$0\textperiodcentered 131 & .. & $-$45\textperiodcentered 8 \\
\end{longtable}
\endgroup
\end{landscape}

\clearpage
\section*{Sample flow and reporting quality}

\begin{figure}[htbp]
\centering
%
\caption{Sample flow from the harmonised surveys to the two analytic cohorts. The binary cohort requires at least 60 months between birth and interview; the survival analysis uses each birth's full observed history and so retains censored births. Both models are complete-case on household wealth, which removes the 22 survey rounds without a household wealth index along with individual births lacking wealth data, so both draw on 193 surveys in 77 countries. Counts are unweighted. Data from 215 Demographic and Health Surveys and UNICEF Multiple Indicator Cluster Surveys, 79 low-income and middle-income countries, 2000--2024.}\label{fig:ef_flow}
\end{figure}

\begin{figure}[htbp]
\centering
\includegraphics[width=\textwidth]{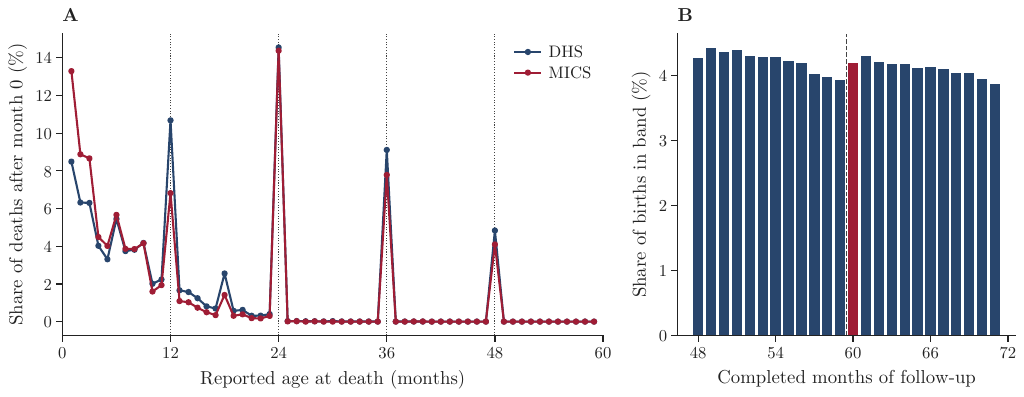}
\caption{Reporting quality around the exact follow-up rule. (A) Reported age at death in months among deaths after the first month, as a share of those deaths, by survey programme; dotted lines mark whole years. In these birth histories ages at death from 24 months are recorded in whole years, so no deaths are reported at 25--35 or 37--47 months, and ages below 24 months heap on 12 months: deaths reported at 12 months were 5·5 times the mean of those at 11 and 13 months. Month 0, which holds 39·5\% of deaths, is omitted. (B) Births by completed months of follow-up across the 60-month eligibility boundary (shaded bar). Births with exactly 60 months number 1·02 times the mean of those with 59 and 61, so there is no sign of birth dates displaced across the boundary. Counts are unweighted, complete-wealth cohort. Data from 215 Demographic and Health Surveys and UNICEF Multiple Indicator Cluster Surveys, 79 low-income and middle-income countries, 2000--2024.}\label{fig:ef_heaping}
\end{figure}

\clearpage
\section*{Model extensions and order-robust decomposition}
Built by \texttt{src/figures\_journal/sens2026\_tables.py} from the runs of
\texttt{sens2026\_survival.py}, \texttt{sens2026\_binary.py} and
\texttt{sens2026\_shapley.py} (output/phase4/sensitivity\_2026-09/).

\begingroup\footnotesize
\setlength{\tabcolsep}{4pt}\renewcommand{\arraystretch}{1.15}
\begin{longtable}{@{}>{\raggedright\arraybackslash}p{5.2cm}>{\raggedleft\arraybackslash}p{2.6cm}>{\raggedleft\arraybackslash}p{2.6cm}>{\raggedleft\arraybackslash}p{2.6cm}>{\raggedleft\arraybackslash}p{2.6cm}@{}}
\caption{The joint counterfactual under model extensions: a bootstrap that refits the
surface for the contemporary estimand, an education $\times$ spacing interaction, and
age-band effect modification. Population attributable fractions (\%, 95\% CI).}
\label{tab:s_extensions}\\
\toprule
Model & Joint, 2000--2024 & Joint, 2018--2024 & Education, 2018--2024 & Spacing, 2018--2024 \\
\midrule
\endfirsthead
\toprule
Model & Joint, 2000--2024 & Joint, 2018--2024 & Education, 2018--2024 & Spacing, 2018--2024 \\
\midrule
\endhead
\multicolumn{5}{@{}l}{\textbf{Discrete-time survival surface (primary)}}\\
\hspace{1em}Earlier draft (contemporary surface held fixed) & 30\textperiodcentered 5 (27\textperiodcentered 5 to 32\textperiodcentered 1) & 25\textperiodcentered 1 (22\textperiodcentered 7 to 27\textperiodcentered 6) & 16\textperiodcentered 9 (14\textperiodcentered 5 to 19\textperiodcentered 4) & 9\textperiodcentered 9 (8\textperiodcentered 2 to 10\textperiodcentered 9) \\
\hspace{1em}Main effects, refitted in every replicate (reported) & 30\textperiodcentered 5 (27\textperiodcentered 5 to 32\textperiodcentered 1) & 25\textperiodcentered 1 (22\textperiodcentered 4 to 27\textperiodcentered 3) & 16\textperiodcentered 9 (14\textperiodcentered 2 to 19\textperiodcentered 5) & 9\textperiodcentered 9 (8\textperiodcentered 0 to 11\textperiodcentered 1) \\
\hspace{1em}Education $\times$ spacing interaction & 30\textperiodcentered 7 (27\textperiodcentered 8 to 32\textperiodcentered 4) & 23\textperiodcentered 9 (20\textperiodcentered 5 to 26\textperiodcentered 3) & 15\textperiodcentered 6 (12\textperiodcentered 9 to 18\textperiodcentered 4) & 9\textperiodcentered 9 (8\textperiodcentered 0 to 11\textperiodcentered 1) \\
\hspace{1em}Age-band effect modification (point estimate) & 31\textperiodcentered 6 & 26\textperiodcentered 1 & 18\textperiodcentered 0 & 9\textperiodcentered 8 \\
\multicolumn{5}{@{}l}{\textbf{Exact-binary surface (sensitivity)}}\\
\hspace{1em}Earlier draft (contemporary surface held fixed) & 32\textperiodcentered 2 (29\textperiodcentered 8 to 33\textperiodcentered 6) & 26\textperiodcentered 4 (24\textperiodcentered 4 to 28\textperiodcentered 2) & 18\textperiodcentered 0 (15\textperiodcentered 9 to 20\textperiodcentered 1) & 10\textperiodcentered 0 (8\textperiodcentered 2 to 11\textperiodcentered 1) \\
\hspace{1em}Main effects, refitted in every replicate (reported) & 32\textperiodcentered 2 (29\textperiodcentered 4 to 33\textperiodcentered 6) & 26\textperiodcentered 4 (24\textperiodcentered 0 to 28\textperiodcentered 2) & 18\textperiodcentered 0 (15\textperiodcentered 6 to 20\textperiodcentered 7) & 10\textperiodcentered 0 (8\textperiodcentered 0 to 11\textperiodcentered 5) \\
\hspace{1em}Education $\times$ spacing interaction & 32\textperiodcentered 5 (29\textperiodcentered 7 to 34\textperiodcentered 1) & 25\textperiodcentered 1 (21\textperiodcentered 9 to 27\textperiodcentered 3) & 16\textperiodcentered 5 (14\textperiodcentered 0 to 19\textperiodcentered 3) & 10\textperiodcentered 0 (8\textperiodcentered 0 to 11\textperiodcentered 4) \\
\bottomrule
\multicolumn{5}{@{}p{16.0cm}@{}}{\scriptsize
Columns give the joint fraction at long-window (2000--2024) and contemporary (2018--2024)
exposures and the single-lever fractions at contemporary exposures. The \emph{refitted}
rows are the intervals the manuscript reports: they recompute the contemporary estimand,
including its importance weights, inside a bootstrap that refits the surface in every
replicate (1,000 replicates), so they include coefficient uncertainty. The
\emph{earlier draft} rows show the contemporary intervals of earlier drafts, which
resampled countries while holding the fitted surface fixed; their long-window intervals
already refitted the model and are unchanged. The interaction model replaces the separate education and spacing terms with
one combined term, so the joint counterfactual is not additive on the logit scale by
construction. The age-band model lets the education and spacing effects differ in the first
month, months 1--11, and months 12--59; it is a point estimate. Twice the gain in survey-weighted log-likelihood over the main-effects survival model, a measure of fit rather than a test statistic for these weighted pseudo-likelihoods, was 2,376 for the interaction (12 extra parameters) and 18,651 for the age-band model (14 extra parameters).
CI\,=\,confidence interval. Data from 215 Demographic and Health Surveys and UNICEF Multiple Indicator Cluster Surveys, 79 low-income and middle-income countries, 2000--2024.}\\
\end{longtable}
\endgroup

\clearpage
\begingroup\footnotesize
\setlength{\tabcolsep}{5pt}\renewcommand{\arraystretch}{1.15}
\begin{longtable}{@{}>{\raggedright\arraybackslash}p{6.4cm}>{\raggedleft\arraybackslash}p{2.4cm}>{\raggedleft\arraybackslash}p{3.2cm}>{\raggedleft\arraybackslash}p{2.8cm}@{}}
\caption{Order-robust decomposition of the estimand shift: each modelling choice's
Shapley value, its contribution averaged over every ordering of the six corrections
(percentage points of the joint population attributable fraction).}
\label{tab:s_shapley}\\
\toprule
Correction & Shapley value & Range over orderings & In the fixed order \\
\midrule
\endfirsthead
\toprule
Correction & Shapley value & Range over orderings & In the fixed order \\
\midrule
\endhead
Policy-eligible rather than whole-population shift & $-$1\textperiodcentered 9 & $-$8\textperiodcentered 3 to 2\textperiodcentered 8 & $-$5\textperiodcentered 3 \\
Exact $\geq$60-month cohort rather than imputed follow-up & 1\textperiodcentered 8 & 1\textperiodcentered 6 to 2\textperiodcentered 0 & 1\textperiodcentered 7 \\
Explicit missing-exposure categories & $-$4\textperiodcentered 3 & $-$10\textperiodcentered 7 to 0\textperiodcentered 3 & 0\textperiodcentered 2 \\
Survey weights & 0\textperiodcentered 5 & 0\textperiodcentered 4 to 0\textperiodcentered 7 & 0\textperiodcentered 5 \\
Survey fixed effects (country and survey adjustment) & $-$10\textperiodcentered 4 & $-$11\textperiodcentered 5 to $-$8\textperiodcentered 5 & $-$11\textperiodcentered 3 \\
Complete-case wealth rather than a missing-wealth category & $-$1\textperiodcentered 1 & $-$1\textperiodcentered 4 to $-$0\textperiodcentered 9 & $-$1\textperiodcentered 2 \\
\midrule
\textit{Total shift} & $-$15\textperiodcentered 4 & & $-$15\textperiodcentered 4 \\
\bottomrule
\multicolumn{4}{@{}p{15.4cm}@{}}{\scriptsize
Coalition values are the joint fraction on the exact-binary surface for every combination of
the five corrections that need a refit (32 full-data surfaces), each evaluated under both
counterfactual definitions. The empty coalition is the conventional pooled approach
(47\textperiodcentered 6\%) and the full one the primary exact-binary surface
(32\textperiodcentered 2\%). Shapley values sum to the total shift. The range gives
the smallest and largest contribution a correction makes over all orderings. The fixed-order
column uses the order of Figure~2 but defines the adjustment step as survey fixed effects,
so it differs slightly from the figure, whose penultimate step adds country fixed effects
first. Point estimates; a bootstrap over 32 full-data surfaces was not feasible.
Data from 215 Demographic and Health Surveys and UNICEF Multiple Indicator Cluster Surveys, 79 low-income and middle-income countries, 2000--2024.}\\
\end{longtable}
\endgroup

\clearpage
\section*{Survey rounds without a wealth index}
Built by \texttt{src/figures\_journal/journal\_tables.py} from \texttt{src/descriptive/excluded\_wealth\_surveys.py}.

\begingroup\footnotesize
\setlength{\tabcolsep}{4pt}\renewcommand{\arraystretch}{1.1}
\begin{longtable}{@{}>{\raggedright\arraybackslash}p{4.6cm}lrlrrr@{}}
\caption{Survey rounds excluded from both models because they carry no household wealth
index, with their exact-cohort births and under-5 mortality, against the retained rounds.}
\label{tab:s_excluded}\\
\toprule
Country & Region & Survey year & Programme & Births (exact cohort) & Deaths & U5M per 1000 \\
\midrule
\endfirsthead
\toprule
Country & Region & Survey year & Programme & Births (exact cohort) & Deaths & U5M per 1000 \\
\midrule
\endhead
Armenia & ECA & 2000 & DHS & 9{,}560 & 596 & 61\textperiodcentered 2 \\
Colombia & LAC & 2000 & DHS & 16{,}597 & 733 & 44\textperiodcentered 4 \\
Dominican Republic & LAC & 2002 & DHS & 42{,}305 & 2{,}786 & 63\textperiodcentered 2 \\
Haiti & LAC & 2000 & DHS & 19{,}752 & 3{,}287 & 171\textperiodcentered 6 \\
Nicaragua & LAC & 2001 & DHS & 27{,}171 & 2{,}135 & 78\textperiodcentered 1 \\
Peru & LAC & 2000 & DHS & 51{,}756 & 5{,}471 & 95\textperiodcentered 8 \\
Egypt & MENA & 2000 & DHS & 43{,}313 & 5{,}356 & 124\textperiodcentered 1 \\
Egypt & MENA & 2003 & DHS & 23{,}637 & 2{,}522 & 97\textperiodcentered 6 \\
Jordan & MENA & 2002 & DHS & 19{,}223 & 838 & 39\textperiodcentered 3 \\
Benin & SSA & 2001 & DHS & 14{,}049 & 2{,}640 & 188\textperiodcentered 3 \\
Ethiopia & SSA & 2000 & DHS & 33{,}301 & 7{,}218 & 217\textperiodcentered 4 \\
Gabon & SSA & 2000 & DHS & 12{,}473 & 1{,}232 & 100\textperiodcentered 2 \\
Mali & SSA & 2001 & DHS & 35{,}310 & 9{,}479 & 266\textperiodcentered 8 \\
Malawi & SSA & 2000 & DHS & 28{,}494 & 6{,}523 & 238\textperiodcentered 7 \\
Namibia & SSA & 2000 & DHS & 10{,}957 & 753 & 65\textperiodcentered 8 \\
Rwanda & SSA & 2000 & DHS & 19{,}680 & 3{,}635 & 186\textperiodcentered 1 \\
Uganda & SSA & 2001 & DHS & 16{,}295 & 2{,}675 & 169\textperiodcentered 8 \\
Zambia & SSA & 2002 & DHS & 16{,}928 & 2{,}812 & 162\textperiodcentered 7 \\
Bangladesh & SSEA & 2000 & DHS & 25{,}093 & 3{,}980 & 161\textperiodcentered 7 \\
Cambodia & SSEA & 2000 & DHS & 32{,}156 & 4{,}345 & 130\textperiodcentered 2 \\
Nepal & SSEA & 2000 & DHS & 22{,}024 & 3{,}641 & 160\textperiodcentered 8 \\
Vietnam & SSEA & 2002 & DHS & 12{,}172 & 635 & 52\textperiodcentered 3 \\
\midrule
\textit{All 22 excluded rounds} &  & 2000--2003 &  & 532{,}246 &  & 136\textperiodcentered 3 \\
\textit{All 193 retained rounds} &  & 2002--2024 &  & 7{,}652{,}332 &  & 89\textperiodcentered 1 \\
\textit{Retained rounds fielded 2000--2004} &  & 2002--2004 &  & 344{,}187 &  & 137\textperiodcentered 5 \\
\bottomrule
\multicolumn{7}{@{}p{15.5cm}@{}}{\scriptsize
A round is excluded when none of its births has a wealth quintile. All 22 are DHS rounds
fielded in 2000--2003 whose harmonised files carry no wealth index; they hold
532{,}246 of the 8{,}184{,}578 exact-cohort births (6\textperiodcentered 5\%) and every
round from Nicaragua and Viet Nam, which therefore have no estimate. Their survey-weighted
under-5 mortality is higher than that of all retained births but matches that of retained
rounds fielded in the same years, so the difference reflects the period rather than
selection on mortality. Retaining them, with missing wealth as an explicit category, is
one of the sensitivity analyses in eTable~\ref{tab:s_sensitivity}. Weights are
normalised to mean one within each survey. U5M\,=\,under-5 mortality. Data from 215 Demographic and Health Surveys and UNICEF Multiple Indicator Cluster Surveys, 79 low-income and middle-income countries, 2000--2024.}\\
\end{longtable}
\endgroup